\documentclass[11pt]{article}
\usepackage[utf8]{inputenc}
\usepackage{authblk}

\usepackage{amsfonts,amsmath,amssymb,mathtools,amsthm}
\usepackage{graphicx}
\usepackage{stmaryrd}
\usepackage{thmtools}
\DeclareGraphicsExtensions{.eps}
\usepackage{float}

\usepackage{xcolor}
\definecolor{linkcolour}{rgb}{0.15,0.15,0.55}
\definecolor{urlcolour}{rgb}{0.15,0.15,0.55}
\definecolor{citecolour}{rgb}{0.15,0.15,0.55}

\usepackage[linktoc=all,backref=page]{hyperref}
	\hypersetup{
		colorlinks = true,
		linkcolor = linkcolour,
		urlcolor = citecolour,
		citecolor = citecolour,
		linktoc = all,
		hypertexnames = false,
		unicode = true,
		bookmarksnumbered = false,
		pdfmenubar = true,
		pdftoolbar = true}

\usepackage
	[top=1.5cm,
	bottom=1.5cm,
	left=1.7cm,
	right=1.7cm,
	a4paper]
	{geometry}
		\usepackage[margin=2cm]{caption}
\renewcommand{\theequation}{\thesection.\arabic{equation}}

\newcommand\encadremath[1]{\vbox{\hrule\hbox{\vrule\kern8pt
\vbox{\kern8pt \hbox{$\displaystyle #1$}\kern8pt}
\kern8pt\vrule}\hrule}}
\def\enca#1{\vbox{\hrule\hbox{
\vrule\kern8pt\vbox{\kern8pt \hbox{$\displaystyle #1$}
\kern8pt} \kern8pt\vrule}\hrule}}

\newcommand\framefig[1]{
\begin{figure}[bth]
\hrule\hbox{\vrule\kern8pt
\vbox{\kern8pt \vbox{
\begin{center}
{#1}
\end{center}
}\kern8pt}
\kern8pt\vrule}\hrule
\end{figure}
}

\newcommand\figureframex[3]{
\begin{figure}[bth]
\hrule\hbox{\vrule\kern8pt
\vbox{\kern8pt \vbox{
\begin{center}
{\mbox{\epsfxsize=#1.truecm\epsfbox{#2}}}
\end{center}
\caption{#3}
}\kern8pt}
\kern8pt\vrule}\hrule
\end{figure}
}
\newcommand\figureframey[3]{
\begin{figure}[bth]
\hrule\hbox{\vrule\kern8pt
\vbox{\kern8pt \vbox{
\begin{center}
{\mbox{\epsfysize=#1.truecm\epsfbox{#2}}}
\end{center}
\caption{#3}
}\kern8pt}
\kern8pt\vrule}\hrule
\end{figure}
}
 \makeatother

 \usepackage{mathdots}
 \usepackage{mathrsfs}
 \usepackage{xcolor}
 \usepackage{amsfonts,amsmath,amssymb,mathtools,amsthm}
 \usepackage{graphicx}
 \usepackage{stmaryrd}
 \usepackage{thmtools}
 \DeclareGraphicsExtensions{.eps}

\renewcommand{\thesection}{\arabic{section}}
\renewcommand{\theequation}{\arabic{section}-\arabic{equation}}
\makeatletter
\@addtoreset{equation}{section}
\makeatother
\newtheorem{theorem}{Theorem}[section]

\newtheorem{proposition}{Proposition}[section]
\newtheorem{lemma}{Lemma}[section]
\newtheorem{corollary}{Corollary}[section]

\theoremstyle{definition}
\newtheorem{remark}{Remark}[section]
\newtheorem{definition}{Definition}[section]

\def\br{\begin{remark}\rm\small}
\def\er{\end{remark}}
\def\bt{\begin{theorem}}
\def\et{\end{theorem}}
\def\bd{\begin{definition}}
\def\ed{\end{definition}}
\def\bp{\begin{proposition}}
\def\ep{\end{proposition}}
\def\bl{\begin{lemma}}
\def\el{\end{lemma}}
\def\bc{\begin{corollary}}
\def\ec{\end{corollary}}
\def\beaq{\begin{eqnarray}}
\def\eeaq{\end{eqnarray}}

\theoremstyle{definition}

\newcommand{\be}{\begin{equation}}
\newcommand{\ee}{\end{equation}}
\newcommand{\beq}{\begin{equation}}
\newcommand{\eeq}{\end{equation}}
\newcommand{\bea}{\begin{eqnarray}}
\newcommand{\eea}{\end{eqnarray}}
\newcommand{\beqq}{\begin{equation*}}
\newcommand{\eeqq}{\end{equation*}}
\newcommand{\beaa}{\begin{eqnarray*}}
\newcommand{\eeaa}{\end{eqnarray*}}

\newcommand{\Tr}{{\operatorname {Tr}}}

\newcommand{\e}{{\rm e}}

\newcommand{\W}{{\cal W}}

\renewcommand{\W}{{\mathfrak W}}

\newcommand\blfootnote[1]{%
  \begingroup
  \renewcommand\thefootnote{}\footnote{#1}%
  \addtocounter{footnote}{-1}%
  \endgroup
}

\title{\bf{Degenerate Painlev\'e Hierarchies through Isomonodromic Deformations}}

\author{
Mohamad Alameddine\footnote{Section de math\'{e}matiques, Universit\'{e} de Gen\`{e}ve, Rue du Conseil-G\'{e}n\'{e}ral 7--9, 1205 Gen\`{e}ve, Switzerland.}}

\date{\vspace{-2ex}}

\begin{document}

\maketitle

\textbf{Abstract}: We construct explicit Hamiltonian representations of degenerate
Painlev\'e hierarchies through isomonodromic deformations of rational
$\mathfrak{gl}_2(\mathbb{C})$-connections on the Riemann sphere
with a ramified irregular pole of arbitrary order at infinity and
unramified finite poles. After eliminating the scalar and affine
deformation directions, we obtain a Hamiltonian system with $g$
essential deformation parameters and $g$ canonical pairs, where
$g$ is the genus of the generic spectral curve. We derive explicit
Lax pairs and express all $g$ Hamiltonians as linear combinations
of Laurent coefficients of a single rational function reconstructed
by interpolation at the apparent singularities. The construction
recovers degenerate Painlev\'e~V, Painlev\'e~III of type~$D_7$
and the folded Flaschka--Newell system for Painlev\'e~II.
We also apply the construction to a genus-two Garnier system and extend it to two ramified poles, recovering Painlev\'e~III of type~$D_8$.

\blfootnote{\textit{Email Address:} \textsf{mohamad.alameddine@unige.ch}
}

\tableofcontents

\section{Introduction}\label{SecIntro}

\paragraph{Motivation and construction:} The idea of isomonodromic deformations of linear differential equations dates back to B. Riemann in 1857, and the case of regular singularities was completely solved by L. Schlesinger \cite{schlesinger1912klasse} and R. Fuchs \cite{fuchs1907lineare}. Nowadays, this problem is known as the Fuchsian case and the resulting equations are known as the Schlesinger equations. The Schlesinger equations describe how the residues of a nonresonant Fuchsian system on \(\mathbb{P}^{1}\) vary as its poles move with fixed monodromy \cite{schlesinger1912klasse}. In rank two, fixing three of four poles at \(0,1,\infty\) leaves one deformation parameter and leads to the sixth Painlev\'e equation. These examples illustrate the connections between character varieties, moduli spaces of meromorphic connections, and symplectic geometry \cite{BoalchThesis}.  These deformations became an active field of research when the sixth Painlev\'{e} equation was derived from a Fuchsian system and the link with the other Painlev\'{e} equations and the Painlev\'{e} property inspired extensive research \cite{Fuchs,Gambier,Painleve,Picard}.
Garnier extended the four-pole construction to several deformation variables, obtaining the systems that now bear his name \cite{Garnier1912}. The topic was then pursued by K. Okamoto \cite{okamoto1979deformation,Okamoto1986Iso,Okamoto1986}, who studied Garnier systems in scalar form or Schlesinger systems in matrix form. Ultimately, it was Garnier who extended the results to all other Painlev\'{e} equations, obtaining them as completely integrable systems. The Hamiltonian formulation of the Painlev\'{e} equations was achieved by A. J. Malmquist \cite{Malmquist1922}, while the relations with isomonodromic deformations of linear ordinary differential equations with irregular singularities were given in \cite{Okamoto1980}. The irregular case, which involves deformations of meromorphic connections defined on the trivial vector bundle of arbitrary rank over the Riemann sphere with an arbitrary pole structure, remains an active field of study. In particular, interest in the general case was revived by the Japanese school of Jimbo, Miwa and Ueno (JMU) \cite{JimboMiwa,JimboMiwaUeno}, who considered arbitrary unramified pole structures on bundles of arbitrary rank and built a vast family of nonlinear differential equations arising from isomonodromic deformations and defined the corresponding tau functions. Additional moving poles give the multi-time Garnier systems (see, for instance, \cite{FromGaussToPainleve}). At an irregular pole, the coefficients of the formal exponential factors also provide deformation parameters, and the global monodromy data include Stokes matrices in these cases. There are many perspectives on the topic placing it at the intersection of differential algebraic geometry, Hamiltonian integrable systems, and nonlinear analysis. 

\medskip

In \cite{marchal2024hamiltonianrepresentationisomonodromicdeformations}, Marchal, Orantin and the author constructed explicit Hamiltonian representations for rank-two rational connections with unramified poles of arbitrary orders and regular semisimple leading polar coefficients covering the generic Painlev\'e hierarchies. Marchal and the author subsequently treated polynomial connections with a ramified irregular pole at infinity, obtaining the Painlev\'e I hierarchy \cite{MarchalP1Hierarchy}. The extension required various constraints and substantial adaptation to the nilpotent case due to the fractional powers of the formal type of the connection near the pole. The present work allows prescribed unramified finite poles together with the ramified pole at infinity. Komyo’s Hamiltonian description in apparent-singularity coordinates also applies to ramified poles \cite{Komyo2024}. Here we give explicit formulas for the Lax matrices and for the Hamiltonians of all essential deformation directions in this mixed polar configuration. More precisely, Komyo \cite{Komyo2024} obtains the irregular-time Hamiltonians from local formal diagonalizations, while for a ramified pole at infinity and unramified finite poles we show that, after removing the scalar and affine deformation directions, all \(g\) essential Hamiltonians can be read off directly from the Laurent coefficients of a single rational function reconstructed by interpolation at the apparent singularities. This offers a generalization of \cite{MarchalP1Hierarchy} on the nilpotent side and allows for an arbitrary divisor containing generic finite poles along with the ramified pole at infinity. This mixed polar structure already occurs in the one-time families associated with degenerate Painlev\'e V and Painlev\'e III of type \(D_7\) in \cite{AIF_2009__59_7_2611_0}, and we will recover these examples here. 

\medskip

At infinity, the two formal exponential factors become single-valued on a local double cover, and a circuit around the pole exchanges them. The irregular Riemann--Hilbert correspondence records this exchange, the Stokes factors and the global monodromy in a twisted Stokes local system. Its isomorphism class defines a point of the twisted wild character variety of Boalch and Yamakawa. Fixing the local formal monodromy classes, with twisted conjugacy at infinity, selects a symplectic leaf on the smooth locus \cite{BoalchYamakawa}. Our contribution is to describe explicitly how a connection representing a given point of this leaf varies when its poles and irregular times move. After removing the scalar deformations and fixing the origin and scale of the spectral coordinate, \(g\) essential times remain, where \(g\) is the genus of the generic spectral curve of the connection matrix. A single rational interpolation at the \(g\) apparent singularities determines the accessory coefficients and hence the Hamiltonian \(H_T\) for each essential time \(T\). The horizontal lift \(\partial_T+X_{H_T}\) then gives the variation of the normalized Darboux coordinates for which the wild monodromy class remains fixed under local identification of the Betti fibres. For the ramified Garnier system of type \(\tfrac52+2\), this construction gives both independent time evolutions of the same monodromy problem. 

\medskip

We start from the local formal data of the connection. \autoref{prop:local-formal-diagonalization} gives the formal normal forms at the finite poles \(X_s\) and on the double cover \(z^2=\lambda\) at infinity. The logarithmic exponents are fixed, while the coefficients of the irregular types and the positions \(X_s\) constitute the base of deformation parameters. At infinity the even powers of \(z\) contribute to the scalar part of the formal type, while the odd powers distinguish the two branches. To describe a connection with these data, we choose the representative \(\widetilde L\) normalized at infinity (\autoref{representative}). On the open set where the zeros \(q_i\) of \(\widetilde L_{1,2}\) are simple and avoid the prescribed poles, they are the apparent singularities of the scalar equation. Together with \(p_i=\widetilde L_{1,1}(q_i)\), they give \(g=r_\infty+\sum_{s=1}^n r_s-3\) Darboux pairs on the fixed-time fibre (\autoref{apparentsingulaties} and \autoref{remarkonapparent}). In the oper gauge, \autoref{ExplicitLoper} expresses the spatial matrix \(L\) in terms of the formal data, these pairs, and a rational function \(J\) whose coefficients are the accessory parameters. A deformation direction \(\mathcal L_\alpha\) specifies the variations of the irregular times and pole positions. With the scalar normalization fixed, the local formal expansions determine the first row of its auxiliary matrix \(A_\alpha\) by rational interpolation, and the companion form of \(L\) determines the second row (\autoref{AuxiliaryMatrixProp}). We then expand the compatibility equation
\[
  \mathcal L_\alpha[L]=\partial_\lambda A_\alpha+[A_\alpha,L]
\]
at the apparent singularities, with \(\mathcal L_\alpha\) acting through its isomonodromic lift. The resulting interpolation conditions determine \(J\) uniquely, with one additional condition when \(r_\infty=2\). The same expansion gives the evolutions of \(q_i\) and \(p_i\). This ultimately leads to \autoref{ThmHam} identifying the Hamiltonian \(\mathrm{Ham}^{(\alpha)}\) generating these evolutions for every deformation direction.

\medskip

We reduce the deformation base in two steps. We first remove the scalar part \(P_1/2\), where \(P_1=\operatorname{Tr}\widetilde L\), and then fix the affine spectral coordinate \(\zeta=a\lambda+b\). The resulting fibrewise canonical coordinates are
\[
  \check q_i=aq_i+b,\qquad
  \check p_i=a^{-1}\bigl(p_i-\tfrac12 P_1(q_i)\bigr).
\]
\autoref{red:prop-trace} and \autoref{red:prop-trivial} show that these coordinates are constant along the isomonodromic lifts of the trace and affine normalization directions. Writing \(\boldsymbol c\) for the trace coordinates and \(\boldsymbol\eta=(\eta_1,\ldots,\eta_g)\) for the essential times, the projection \(\pi:(\boldsymbol c,a,b,\boldsymbol\eta)\mapsto\boldsymbol\eta\) gives the local splitting of the space of deformations 
\[
  T\mathbb B=\mathcal F\oplus\mathcal H,\qquad
  \mathcal F=\ker d\pi,\qquad
  \mathcal H=\operatorname{span}\{\partial_{\eta_1},\ldots,\partial_{\eta_g}\}.
\]
Here the \(\eta\)-derivatives are taken at fixed \((\boldsymbol c,a,b)\). The quotient \(T\mathbb B/\mathcal F\) is intrinsic to the reduction, while the complement \(\mathcal H\) depends on the normalization. With \(n\) finite poles, \(\mathcal F\) has rank \(g+4-n\), so the deformation base has dimension \(g\) after reduction and each fibre retains its \(g\) canonical pairs. A key result of this reduction is \autoref{prop:characterization_normalization_directions},
which identifies the quotient $T\mathbb B/\mathcal F$ with
$\mathbb C^g$ through the residues of
$(A_{\boldsymbol\alpha})_{1,2}$ at the apparent singularities
and establishes both the maximality of the normalization
distribution and the generic independence of the $g$ essential
deformations on each symplectic fibre. \autoref{red:prop-ham-transform} accounts for the time dependence of the canonical transformation, and \autoref{reducedHamiltoniantheorem} gives the reduced Hamiltonians for the normalized pole positions, the finite irregular times and the irregular times at infinity.

\medskip

\autoref{PIIID_7} and \autoref{DegPV} illustrate how the surviving time depends on the finite polar structure. A single unramified double pole leaves the irregular time \(s=\tau_{1,1}\) and yields Painlev\'e III of type \(D_7\), a degeneration of Painlev\'e III of type \(D_6\). Two simple poles leave their normalized relative position \(T=Y_2\) and yield degenerate Painlev\'e V. In \autoref{FNPII}, we descend the Flaschka--Newell pair under \(\lambda=k^2\), and then identify the resulting Hamiltonian system with Painlev\'e II. For the first two examples, we compare our systems with the standard formulations in \cite{AIF_2009__59_7_2611_0}. \autoref{g252:section} raises the pole order at infinity in the \(D_7\) example from two to three. The resulting genus-two Garnier system of type \(\tfrac52+2\) has two essential times, the finite pole position \(Y_1\) and its irregular time \(\tau_{1,1}\). We give their Hamiltonians \(H_{Y_1}=\check H_{1,1}\) and \(H_{\tau_{1,1}}=\check H_{1,2}/\tau_{1,1}\). We verify the compatibility of the two Hamiltonian flows. We then identify the system with Kawakami’s formulation \cite{Kawakami2017RamifiedIII} by comparing the canonical one-forms, up to an exact differential, and both deformation matrices (this Garnier system has also been studied by Kawamuko \cite{Kawamuko2009}). Finally, \autoref{sec:d8-extension} treats the separate case in which both poles have order two and are ramified. We give the Darboux chart, the two formal types, and the oper and auxiliary matrices. \autoref{thm:d8-unreduced}  gives the Hamiltonian before reduction, and \autoref{thm:d8-reduced} identifies the single essential time \(t=\gamma_\infty\gamma_1\) and shows that elimination of the momentum \(\check p\) gives Painlev\'e III of type \(D_8\), a second degeneration of the Painlev\'e III equation of type \(D_6\).

\paragraph{Future perspective:} A further motivation comes from the folding of meromorphic connections. In joint work with O. Marchal \cite{alameddine2026symmetryreductionpainleveiv}, the author identified the Flaschka–Newell Painlev\'e II hierarchy with the restriction of the even Painlevé IV hierarchy to the invariant locus of a spectral involution. On this locus, the connection is equivariant and descends under the quotient of the spectral coordinate. The example in \autoref{FNPII} suggests asking which ramified rank-two connections can be obtained by such a descent. This motivates us to seek a general folding operation that realizes each ramified system by folding an invariant locus of a generic unramified connection. Such a construction could lead to a new class of equivariant Lax representations. A related question is how the descent acts on the Stokes matrices and on the global monodromy data of the associated Riemann–Hilbert problem. We leave this question for future work.

\paragraph{Acknowledgements:} The author was funded by the SNSF under the grant agreement PZ00P2\_223297 and by the DFG -- project ID 551478549.

\paragraph{Conflict of interest.} The author declares that there are no competing interests.

\paragraph{Declaration of Generative AI and AI-assisted Technologies in the Writing Process:} In the initial stages of this project, no generative AI was used. The techniques used in this work constitute a generalization of the work developed during the author's PhD. After establishing all the results in an earlier version of the manuscript, the author used generative AI to shorten some of the longer proofs (for instance, the generating function argument of \autoref{red:prop-ham-transform}). The author also used generative AI to check the examples in \autoref{sec:Examples}, particularly the comparisons with existing results. Generative AI was also used to assist with proofreading, identifying typographical errors, and improving the exposition. All mathematical content and scientific results are the author's own work.

\section{Space of Twisted Connections and Explicit Parameterization} \label{sec1}
This section is devoted to the definition of the space of connections and the construction of an explicit parameterization using a set of coordinates $(q_i,p_i)_{1 \leq i \leq g}$. The setup considered requires a special analysis combining the twisted case \cite{MarchalP1Hierarchy} and the generic case \cite{marchal2024hamiltonianrepresentationisomonodromicdeformations} since we will mix the two polar structures. We will then consider isomonodromic deformations and give a parameterization for the auxiliary matrix.

\subsection{The geometric setup and the apparent singularities}

The space of meromorphic $\mathfrak{gl}_2(\mathbb{C})$-connections has been studied from various perspectives. In the present article, we mainly follow the point of view of the Montr\'{e}al group \cite{HarnadHurtubise1997} together with insight from the work of P. Boalch and D. Yamakawa \cite{Boalch2001,BoalchYamakawa}. Let us first define the space of connections in a general context and then restrict to the case of interest.

\begin{definition}[Space of meromorphic connections]
Let $n \in \mathbb{N}$ be an integer and $\mathbf{X}:=\{X_i\}_{i=1}^n$ be the set of $n$ distinct points in the complex plane. Set $\mathcal{R} := \{\infty\}\cup\mathbf{X}$. For any $\mathbf{r}:=(r_\infty,r_1,\dots,r_n)\in \left(\mathbb{N}\setminus\{0\}\right)^{n+1}$, we define  
\small{\beq
F_{\mathcal{R},\mathbf{r}} := \left\{\hat{L}(\lambda) = \sum_{k=1}^{r_\infty-1} \hat{L}^{[\infty,k]} \lambda^{k-1} + \sum_{s=1}^n \sum_{k=0}^{r_s-1} \frac{\hat{L}^{[X_s,k]}}{(\lambda-X_s)^{k+1}}
\,\, \text{ with }\,\, \{\hat{L}^{[p,k]}\} \in \left(\mathfrak{gl}_2\right)^{r-1}\right\}/\text{GL}_2(\mathbb{C}) 
\eeq}
\normalsize{where} $p \in \mathcal{R}$ and $r = r_\infty + \underset{s=1}{\overset{n}{\sum}} r_s$. The reductive group $\text{GL}_2(\mathbb{C})$ acts simultaneously by conjugation on all coefficients $\{\hat{L}^{[p,k]}\}_{p,k}$. The corresponding meromorphic connection thus defines, using the usual analytic structure of $\mathbb{P}^1$, the trivialized meromorphic differential system 
\begin{align}
 \partial_\lambda \hat{\Psi}= \hat{L}(\lambda) \hat{\Psi} \,,
\end{align}
where $\hat{\Psi}$ is a fundamental matrix of horizontal sections of the meromorphic differential system.
\end{definition}
Some restrictions are possible at this stage in order to recover all the Painlev\'e hierarchies considered. However, we will keep the exposition for a general $n$ in order to treat a more general family of isomonodromic deformation equations. The space of connections $F_{\mathcal{R},\mathbf{r}}$ does not specify the type of pole at infinity. We distinguish two different setups: generic and twisted. The generic untwisted case where the leading coefficient $\hat{L}^{[\infty,r_\infty-1]}$ is semisimple was studied in \cite{marchal2024hamiltonianrepresentationisomonodromicdeformations}, where a complete construction of the associated Hamiltonian systems is provided.  Note that most of the construction extends to the larger untwisted case where
the leading coefficient $\hat{L}^{[\infty,r_\infty-1]}$ is diagonalizable (without requiring distinct eigenvalues) provided that the irregular parts can still be diagonalized by a local formal gauge without passing to a cover of $\mathbb{P}^1$. In this article, we consider the so-called ``twisted'' case at infinity. More specifically, we deal with the case where the leading coefficient $\hat{L}^{[\infty,r_\infty-1]}$ is assumed to be non-diagonalizable. In the literature, this case is also referred to as ``ramified'' at infinity since the irregular type of \autoref{prop:local-formal-diagonalization} involves fractional powers of the local coordinate. We stress nevertheless that in strict terms, one needs an additional assumption that we will specify in \autoref{representative}. 
\begin{definition}\label{firstdef} For $r_\infty\geq 2$, we consider the subset of $F_{\mathcal{R},\mathbf{r}}$ defined by 
\begin{align}
    \hat{F}_{\mathcal{R},\mathbf{r}} :=& \bigg\{\hat{L}(\lambda) = \sum_{k=1}^{r_\infty-1} \hat{L}^{[\infty,k]} \lambda^{k-1} + \sum_{s=1}^n \sum_{k=0}^{r_s-1} \frac{\hat{L}^{[X_s,k]}}{(\lambda-X_s)^{k+1}}
\quad \text{ with }\quad \{\hat{L}^{[p,k]}\} \in \left(\mathfrak{gl}_2\right)^{r-1} \nonumber \\ 
& \text{ and } \quad \hat{L}^{[\infty,r_\infty-1]} \quad \text{ is not diagonalizable } \bigg\}/\text{GL}_2(\mathbb{C}) \,.
\end{align}
We call this space the space of meromorphic connections with a twist at infinity. Throughout, we restrict to the open locus where the leading coefficient at $p \in \mathbf{X}$ is generic (having distinct eigenvalues and thus diagonalizable).
\end{definition}
$\hat{F}_{\mathcal{R},\mathbf{r}}$ can be endowed with a Poisson structure inherited from the Poisson structure of a corresponding loop algebra and this space has been intensively studied from the point of view of isospectral and isomonodromic deformations at different levels of generality. Following P. Boalch's work, this space is a Poisson space parameterizing isomorphism classes of meromorphic connections over the Riemann sphere admitting a prescribed polar divisor at $\mathcal{R}$ and whose local Turrittin--Levelt fundamental form at each pole is controlled by the irregular type and the exponent of formal monodromy (defined below). Deforming in an isomonodromic way implies that the moduli space becomes a flat Poisson fibre bundle over the base of deformation parameters (in our case, the irregular times and the finite pole positions). Finally, each fibre of this bundle is partitioned into symplectic leaves by prescribing conjugacy classes for the formal monodromy representation (i.e. fixing the monodromies). We emphasize the word ``formal'' since we will not consider the full monodromy data. The general theory for the untwisted or twisted cases has been described in \cite{Boalch2001,BoalchYamakawa}. We will use insights from the general theory in order to trivialize the fibration (leading to a trivialization of the symplectic structure). Our ultimate goal is an explicit coordinate parameterization that allows us to systematically obtain concrete expressions. The twisted nature of the problem manifested by an infinite ramified pole imposes the necessity of a double cover when trying to locally diagonalize the system. This is the Fabry--Hukuhara--Turrittin--Levelt theorem establishing formal classification of connections on a punctured formal disc using their block-diagonal normal form.

\begin{proposition}[Local formal diagonalization]\label{prop:local-formal-diagonalization} At every finite pole $p\in \mathbf X$, assume that the leading polar
coefficient has two distinct eigenvalues. If $r_p=1$, assume in addition that the difference of the two residue eigenvalues does not belong to $\mathbb Z$ (nonresonant). At infinity, set
\begin{align}
    m=r_\infty-2,\qquad \widehat L(\lambda)=A\lambda^m+B\lambda^{m-1} +O(\lambda^{m-2}),\qquad N=A-\frac12\operatorname{Tr}(A)I_2.
\end{align}
Assume that $A$ is non-diagonalizable and that
\begin{equation}
\label{eq:local-diag-genericity}
\gamma:=\operatorname{Tr}(NB)\neq0.
\end{equation}
For $r_\infty=2$, the coefficient $B$ is $\sum_{s=1}^n\widehat L^{[X_s,0]}$. Then the following formal normal forms exist.
\begin{enumerate}
\item At a finite pole $p$, put $z_p=\lambda-p$. There exists a gauge $G_p\in GL_2(\mathbb C[[z_p]])$ such that
\begin{equation}
\label{eq:local-diag-finite} G_p\widehat L G_p^{-1}\,d\lambda +(\partial_\lambda G_p)G_p^{-1}\,d\lambda =dQ_p+\Lambda_p\frac{dz_p}{z_p},
\end{equation}
where
\begin{align}
    Q_p(z_p)= -\sum_{k=1}^{r_p-1}\frac{1}{kz_p^k} \operatorname{diag}(t_{p^{(1)},k},t_{p^{(2)},k}),
\qquad \Lambda_p=\operatorname{diag}(t_{p^{(1)},0},t_{p^{(2)},0}).
\end{align}
The sum is empty when $r_p=1$.
\item At infinity, put $z=\lambda^{1/2}$ and $w=z^{-1}$. There exist a constant matrix $C_0\in GL_2(\mathbb C)$ and $H\in GL_2(\mathbb C[[z^{-1}]])$ such that the gauge
\begin{equation}
\label{eq:local-diag-shearing}
G_\infty(z)=H(z)S(z)C_0, \qquad S(z)=\operatorname{diag}(z,1),
\end{equation}
belongs to $GL_2(\mathbb C((w)))$ and satisfies
\begin{equation} \label{eq:local-diag-infinity} 
G_\infty\widehat L G_\infty^{-1} +(\partial_\lambda G_\infty)G_\infty^{-1} =\partial_\lambda Q_\infty(z) +\frac{\kappa_\infty}{\lambda}I_2,
\end{equation}
with
\begin{equation}
\label{eq:local-diag-irregular-type}
Q_\infty(z)= -\sum_{k=1}^{2r_\infty-2}\frac{t_{\infty,k}}{k} \operatorname{diag}\bigl(z^k,(-z)^k\bigr), \qquad t_{\infty,2r_\infty-3}^{\,2}=4\gamma\neq0.
\end{equation}
The logarithmic coefficient is determined by the finite formal exponents:
\begin{equation}
\label{eq:local-diag-logarithmic-coefficient}
\displaystyle
\kappa_\infty=
\frac14+\frac12\sum_{s=1}^n
\bigl(t_{X_s^{(1)},0}+t_{X_s^{(2)},0}\bigr).
\end{equation}
The matrix in \eqref{eq:local-diag-infinity} is the coefficient of $\partial_\lambda$. The coefficient of $\partial_z$ is obtained by multiplication by $2z$.
\end{enumerate}
Accordingly, local formal fundamental matrices of the original system can be chosen as
\begin{equation}
\label{eq:local-diag-fundamental-matrices}
\widehat\Psi_p=G_p^{-1}e^{Q_p}z_p^{\Lambda_p}, \qquad \widehat\Psi_\infty =C_0^{-1}S^{-1}H^{-1}e^{Q_\infty}\lambda^{\kappa_\infty}.
\end{equation}
Here $\lambda^{\kappa_\infty}$ denotes a scalar factor. The gauges and regular factors are formal. The coefficients with index $k\geq1$ define the irregular times. Together with the pole positions, they give local coordinates on the deformation base $\mathbb{B}$. The coefficients parameterizing the exponent of formal monodromy will be referred to as monodromies by abuse of language.
\end{proposition}
\begin{proof}
At a finite irregular pole, the distinct eigenvalues of the leading coefficient allow the off-diagonal terms to be removed recursively by a regular formal gauge. The remaining diagonal
holomorphic terms are removed by integrating formal power series. At a simple pole, the same construction uses the operators $jI-\operatorname{ad}(R_p)$, $j\geq1$, where $R_p$ is the residue; the nonresonance assumption makes them invertible. This gives \eqref{eq:local-diag-finite}. We now treat infinity and determine its logarithmic term. Since $N\neq0$ and $N^2=0$, a constant conjugation first puts
$N$ in lower Jordan form. Condition \eqref{eq:local-diag-genericity} then allows a further diagonal conjugation for which
\[
C_0\widehat L C_0^{-1}
=
\begin{pmatrix}a&0\\ \gamma&a\end{pmatrix}\lambda^m
+
\begin{pmatrix}b_{11}&1\\ b_{21}&b_{22}\end{pmatrix}
\lambda^{m-1}
+O(\lambda^{m-2}),
\qquad a=\tfrac12\operatorname{Tr}(A).
\]
Indeed, if the leading lower-left entry is $c$ and the
subleading upper-right entry is $b$, then
$\operatorname{Tr}(NB)=bc$; normalizing $b$ to $1$ makes the
leading lower-left entry equal to $\gamma$. Applying the shearing $S$ gives
\[
L^S
=S C_0\widehat L C_0^{-1}S^{-1}
+(\partial_\lambda S)S^{-1}
=
a z^{2m}I_2+
z^{2m-1}\begin{pmatrix}0&1\\ \gamma&0\end{pmatrix}
+O(z^{2m-2}).
\]
Choose $s$ with $s^2=\gamma$ and put
\[
T_0=
\begin{pmatrix}1&-s^{-1}\\1&s^{-1}\end{pmatrix}, \qquad \text{giving} \qquad
T_0\begin{pmatrix}0&1\\ \gamma&0\end{pmatrix}T_0^{-1}
=\operatorname{diag}(-s,s).
\]
After subtracting the scalar part and expressing the system with respect to $z$, the leading coefficient is $2z^{2m}\operatorname{diag}(-s,s)$. Its eigenvalues are distinct, even when $m=0$. The usual formal recursion therefore gives a regular formal gauge that diagonalizes the system. We next justify that the two logarithmic coefficients are equal. Set
\[
J=\operatorname{diag}(1,-1),
\qquad
P=\begin{pmatrix}0&1\\1&0\end{pmatrix}.
\]
The original matrix depends on $z$ through $z^2$, and
$S(-z)=-JS(z)$, so
\[
L^S(-z)=J L^S(z)J,
\qquad T_0JT_0^{-1}=P.
\]
Consequently, $\mathcal B=T_0L^ST_0^{-1}$ satisfies
$\mathcal B(-z)=P\mathcal B(z)P$.
The derivation
$\partial_\lambda=(2z)^{-1}\partial_z$ commutes with
$z\mapsto-z$. The formal off-diagonal reduction can be normalized by taking
the diagonal entries of its gauge $R=I_2+O(z^{-1})$ to be
identically $1$. Its off-diagonal coefficients are then
determined uniquely, order by order, by the nonzero leading
eigenvalue difference. Applying $z\mapsto-z$ and conjugating
by $P$ gives the same normalized recursion. Hence the
resulting diagonal matrix
$D=\operatorname{diag}(d_1,d_2)$ obeys
\[
D(-z)=P D(z)P,\qquad d_2(z)=d_1(-z).
\]
In particular, the coefficients of $z^{-2}=\lambda^{-1}$
in $d_1$ and $d_2$ coincide. All terms $z^{-j}$ with $j\geq3$ in the diagonal matrix can
be removed by a diagonal gauge in
$I_2+z^{-1}\operatorname{M}_2(\mathbb C[[z^{-1}]])$.
Their primitives with respect to $\lambda$ have strictly
negative powers of $z$. Choosing zero integration constants
preserves the preceding symmetry. The term $z^{-2}$ cannot be removed in this way, since its
primitive is $\log\lambda$.
Thus the normal form is
\[
D=\partial_\lambda Q_\infty+
\frac{\kappa_\infty}{\lambda}I_2,
\]
with $Q_\infty$ as in
\eqref{eq:local-diag-irregular-type}.
The leading odd coefficient satisfies
$t_{\infty,2r_\infty-3}=2s$, after the above ordering of the
eigenlines. Combining the regular gauges with $T_0$ gives
$H$ in \eqref{eq:local-diag-shearing}. What remains is $\kappa_\infty$. Set $\tau:=\sum_{s=1}^n \operatorname{Tr}\widehat L^{[X_s,0]}$. Expanding the finite polar parts at infinity gives
\[
\operatorname{Tr}\widehat L(\lambda)
=P_\infty(\lambda)+\frac{\tau}{\lambda}
+O(\lambda^{-2}),
\]
where $P_\infty$ is polynomial. On the other hand,
\[
\operatorname{Tr}D
=\operatorname{Tr}\widehat L+
\partial_\lambda\log\det G_\infty.
\]
Since $H$ has an invertible constant term,
\[
\det G_\infty=Cz(1+O(z^{-1})),\qquad C\neq0 \quad
 \Longrightarrow \quad
\partial_\lambda\log\det G_\infty
=\frac{1}{2\lambda}+O(\lambda^{-3/2}).
\]
Moreover,
\[
\operatorname{Tr}(\partial_\lambda Q_\infty)
=-\sum_{j=1}^{r_\infty-1}t_{\infty,2j}\lambda^{j-1}
\]
is polynomial. Comparing the coefficients of $\lambda^{-1}$
in the trace identity gives
\[
2\kappa_\infty=\tau+\frac12.
\]
Finally, taking the trace and then the residue at a finite
pole in \eqref{eq:local-diag-finite} gives
\[
\operatorname{Tr}\widehat L^{[p,0]}
=t_{p^{(1)},0}+t_{p^{(2)},0}.
\]
Indeed, $d\log\det G_p$ is holomorphic because $G_p$ is
regular and invertible, and $dQ_p$ has zero residue.
Substitution proves
\eqref{eq:local-diag-logarithmic-coefficient}.
\end{proof}

\begin{remark}[The logarithmic coefficient] The value of $\kappa_\infty$ above uses the shearing $S=\operatorname{diag}(z,1)$. It is constant along isomonodromic deformations with fixed finite formal exponents. In particular, if $\operatorname{Tr}\widehat L=0$, then $\kappa_\infty=1/4$; the same value holds when there are no finite poles. Multiplying the diagonalized solution by $z^\ell$, $\ell\in\mathbb Z$, changes the displayed common coefficient to $\kappa_\infty+\ell/2$. Thus its numerical value depends on the formal frame, while
its class modulo $\tfrac12\mathbb Z$ does not. In the traceless case, removing the common logarithmic term would require the factor $\lambda^{-1/4}=z^{-1/2}$, which is not meromorphic on the chosen double cover. One may move this factor into a prefactor on a further cover, but its branching must then be retained. The condition relating $\gamma$ to $t_{\infty,2r_\infty -3} \neq 0$ ensures the ramified splitting.
\end{remark}

\begin{remark}
    Generally speaking, one fixes two different irregular times at the pole at infinity corresponding to two different entries of the irregular type coefficients in analogy with the finite poles. However, note that the polynomial part of the trace map locally involves only even powers of the coordinate $z$ on the double cover. The symmetry of the formal type gives $t_{\infty^{(2)},k} = (-1)^kt_{\infty^{(1)},k}$. This is important for the choice of the normalization and representative of the orbit that we pick below. Similarly, for $r_\infty\geq3$, the determinant has the following expansion at infinity
    \begin{align}
        \det\widehat L(\lambda) = \frac{1}{4}t_{\infty,2r_\infty-2}^2\lambda^{2r_\infty-4}+ \frac{1}{2} \left(- \frac{1}{2}t_{\infty,2r_\infty-3}^2 +t_{\infty,2r_\infty-2}t_{\infty,2r_\infty-4} \right)\lambda^{2r_\infty-5}+O\left(\lambda^{2r_\infty-6}\right) \,.
    \end{align}
    We will use this information in fixing the normalization by exhausting the conjugation action of the reductive group. For $r_\infty =2$, we will provide the explicit choice that we make.
\end{remark}
Since our main objective is a trivialization of the symplectic structure, one needs to choose a representative of an orbit in the space $\hat{F}_{\mathcal{R},\mathbf{r}}$. We stress that the underlying symplectic structure is independent of this choice. In our case, we use the conjugation to fix a leading order admitting a lower triangular form (which is the general form of a non-diagonalizable matrix). We use the stabilizer of this action to fix one off-diagonal entry of the subleading order to $1$. We have the following definition.

\begin{definition}[Representative normalized at infinity] \label{representative}
Put $m=r_\infty-2$ and write the Laurent expansion 
\begin{align}
    \widehat{L} (\lambda) = A \lambda^m + B \lambda^{m-1} + \dots
\end{align}
Here, we have set
\begin{align} 
A=\widehat L^{[\infty,r_\infty-1]},
\qquad
B=
\begin{cases}
\widehat L^{[\infty,r_\infty-2]},&r_\infty\geq3,\\[2mm]
\displaystyle\sum_{s=1}^{n}\widehat L^{[X_s,0]},&r_\infty=2.
\end{cases}
\end{align}
Set
\begin{align}
    a=\frac12\operatorname{Tr}A,\qquad
b=\frac12\operatorname{Tr}B,\qquad
N=A-aI_2 \quad\text{with} \quad
N\neq0,\qquad N^2=0,\qquad
\gamma:=\operatorname{Tr}(NB)\neq0.
\end{align}
Each simultaneous-conjugacy class contains a unique representative \(\widetilde L\) whose first two Laurent coefficients satisfy 
\begin{align}
\widetilde L(\lambda)= \begin{pmatrix} a&0\\ \gamma&a \end{pmatrix}\lambda^m + \begin{pmatrix} b&1\\ \delta&b \end{pmatrix}\lambda^{m-1} +O(\lambda^{m-2}),
\end{align}
where $ \delta=b^2-\det B$. We call \(\widetilde L\) the representative normalized at infinity. The conjugating matrix is unique up to multiplication by a nonzero scalar. By using the conjugation of the reductive group, one has the identification of the space of \autoref{firstdef} with the following spaces depending on the order of the irregular pole at infinity
    \begin{itemize}
        \item If $r_\infty \geq 3$, one has 
\begin{align}
\label{NormalizationInfty1}
\hat{F}_{\mathcal{R},\mathbf{r}} \sim & \,\, \Big\{  \widetilde{L}(\lambda) = {\displaystyle \sum_{k=1}^{r_\infty-1}} \widetilde{L}^{[\infty,k]} \lambda^{k-1} + \sum_{s=1}^n \sum_{k=0}^{r_s-1} \frac{\widetilde{L}^{[X_s,k]}}{(\lambda-X_s)^{k+1}}
\quad \Big\vert  \quad \widetilde{L}^{[\infty,r_\infty-1]}=\begin{pmatrix} -\frac{1}{2}t_{\infty,2r_\infty-2} & 0\\ \frac{1}{4} (t_{\infty,2r_\infty-3})^2 & -\frac{1}{2}t_{\infty,2r_\infty-2}\end{pmatrix} \nonumber \\
& \quad   \text{ and } \quad  \widetilde{L}^{[\infty,r_\infty-2]} =\begin{pmatrix}-\frac{1}{2}t_{\infty,2r_\infty-4}&1\\ \delta_\infty&-\frac{1}{2}t_{\infty,2r_\infty-4} \end{pmatrix}, \quad  \delta_\infty \in \mathbb{C}
\Big\} 
\end{align}
\item If $r_\infty=2$, one has 
\begin{align}
    \label{NormalizationInfty2}
\hat{F}_{\mathcal{R},\mathbf{r}} \sim & \,\, \Big\{  \widetilde{L}(\lambda) = \displaystyle \widetilde{L}^{[\infty,1]} + \sum_{s=1}^n \sum_{k=0}^{r_s-1} \frac{\widetilde{L}^{[X_s,k]}}{(\lambda-X_s)^{k+1}} \quad \Big\vert  \quad \widetilde{L}^{[\infty,1]} = \begin{pmatrix} -\frac{1}{2}t_{\infty,2} & 0\\ \frac{1}{4} (t_{\infty,1})^2 & -\frac{1}{2}t_{\infty,2}\end{pmatrix} \nonumber \\
& \quad   \text{ and } \quad  \sum_{s=1}^n \widetilde{L}^{[X_s,0]} = \begin{pmatrix}
    \kappa_\infty  - \frac{1}{4}& 1  \\  \delta_0 &  \kappa_\infty - \frac{1}{4}
\end{pmatrix},  \quad  \delta_0 \in \mathbb{C} \Big\} 
\end{align}
    \end{itemize}
    We denote by $\widetilde{L}(\lambda)$ the representative of the orbit normalized at infinity. Note that the condition $\gamma \neq 0$ ensures ramified splitting. Nilpotency follows from the repeated eigenvalue and non-diagonalizability.
\end{definition}
The above normalization fixes the conjugation freedom up to scalar matrices and thus identifies the two spaces. By the results of the Montr\'eal school \cite{Adams1993,BertolaHarnadHurtubise2022}, the above space is a Poisson space. For a fixed divisor, it has dimension
\begin{align}
    \dim \hat{F}_{\mathcal{R},\mathbf{r}} =  4 r - 8.
\end{align}
We now allow the positions of the finite poles to vary and introduce
the deformation base. Denoting by $\mathbf{u}$ the collection of irregular times and finite pole positions, we define
\begin{equation}
\begin{aligned}
\mathbb{B}:=\Big\{&
\mathbf{u}=\Big(
(t_{\infty,k})_{1\leq k\leq 2r_\infty-2},
(t_{X_s^{(i)},k})_{
\substack{1\leq s\leq n\\
1\leq i\leq 2\\
1\leq k\leq r_s-1}},
(X_s)_{1\leq s\leq n}
\Big)
\in\mathbb{C}^{2r-n-2}
\ \Big|\ \\
& X_s\neq X_{s'}\quad\text{for }s\neq s',
\qquad t_{\infty,2r_\infty-3}\neq 0,\\
& t_{X_s^{(1)},r_s-1}
\neq t_{X_s^{(2)},r_s-1}
\quad\text{whenever }r_s\geq 2
\Big\}.
\end{aligned}
\label{eq:deformation_base}
\end{equation}
This is a Zariski-open subset of an affine space and hence a smooth
complex manifold of dimension
\[
\dim_{\mathbb{C}}\mathbb{B}
=2r_\infty-2+2\sum_{s=1}^n(r_s-1)+n
=2r-n-2=2g+4-n.
\]
The nonvanishing conditions ensure that the prescribed local
formal types retain their ramification and pole orders throughout
the deformation. The space of formal monodromy exponents is defined by
\[
\mathbb{B}_0:=
\left\{
\mathbf{t}_0=
(t_{X_s^{(i)},0})_{
\substack{1\leq s\leq n\\1\leq i\leq 2}}
\in\mathbb{C}^{2n}
\ \middle|\
t_{X_s^{(1)},0}-t_{X_s^{(2)},0}
\notin\mathbb{Z}
\quad\text{whenever }r_s=1
\right\}.
\]
The common logarithmic exponent at infinity is determined by
the finite formal exponents through \eqref{eq:local-diag-logarithmic-coefficient}.
We fix $\mathbf{t}_0\in\mathbb{B}_0$ throughout the
isomonodromic deformations. For fixed pole positions $\mathbf{X}$, the corresponding submanifold $\mathbb{B}_{\mathbf{X}}\subset\mathbb{B}$ has
dimension $2(r-n-1)$. Fixing the irregular times and the formal
monodromy exponents therefore yields a symplectic leaf of dimension
\begin{align}
\dim \hat{\mathcal{M}}_{\mathcal{R},\mathbf{r},\mathbf{t},\mathbf{t}_0} = 4r-8 - 2(r-n-1) - 2n = 2r -6 =  2g \qquad \text{ where }\qquad g:= r-3
\end{align}
is the generic genus of the spectral curve defined by the algebraic equation $\det(yI_2-\hat{L}(\lambda) ) = 0$. Symplectic leaves of the twisted wild character variety are obtained by fixing the appropriate formal-monodromy conjugacy classes. This is explicitly the formulation in Boalch–Yamakawa \cite{BoalchYamakawa}. For $r\geq4$, the generic genus is positive and the symplectic leaf has positive dimension. Our goal is to trivialize the symplectic structure using apparent singularities. We note first that taking an isomonodromic deformation vector means deforming the horizontal sections of the system via the vector fields of the tangent space $T_\mathbf{u}\mathbb{B}$. Encoding these deformations in an auxiliary connection provides the system
\begin{align}\label{CompatGeneralCase}
\partial_\lambda \widetilde{\Psi}(\lambda,\mathbf{t}) = \widetilde{L}(\lambda) \widetilde{\Psi}(\lambda,\mathbf{t})\,, \qquad 
\partial_t \widetilde{\Psi}(\lambda,\mathbf{t}) = \widetilde{A}_t(\lambda) \widetilde{\Psi}(\lambda,\mathbf{t}) \,,
\end{align} 
where $ \widetilde{A}_t(\lambda) $ is a rational function of $\lambda$ with poles dominated by the poles of $\widetilde{L}(\lambda)$. The above system is compatible (and the connection is thus flat) if the following equation holds
\beq
\partial_t \widetilde{L}(\lambda) -\partial_\lambda \widetilde{A}_t(\lambda)  + \left[\widetilde{L}(\lambda) , \widetilde{A}_t(\lambda) \right] = 0
\eeq
obtained from \eqref{CompatGeneralCase}. We refer to this equation as the zero-curvature equation. Its solution with respect to a well-defined set of coordinates ensures that these coordinates admit evolutions that are Hamiltonian, thus trivializing the symplectic structure on the tangent space. We are now ready to introduce the set of coordinates that we will use. 

\begin{definition}[Apparent singularities] \label{apparentsingulaties} Let \(\widetilde L(\lambda)\) be the representative normalized at infinity. Set $\mathcal D(\lambda)=\prod_{s=1}^{n}(\lambda-X_s)^{r_s}$.
The normalization at infinity implies
\[
\widetilde L_{1,2}(\lambda)
=\lambda^{r_\infty-3}\bigl(1+O(\lambda^{-1})\bigr).
\]
Consequently, $Q(\lambda):=\mathcal D(\lambda)\widetilde L_{1,2}(\lambda)$ is a monic polynomial of degree \(g\). We restrict to the open subset on which \(Q\) has \(g\) distinct roots, none coinciding with a prescribed finite pole:
\[
Q(\lambda)=\prod_{i=1}^{g}(\lambda-q_i),
\qquad
q_i\neq q_j\quad(i\neq j),
\qquad q_i\notin\{X_1,\ldots,X_n\}.
\]
The points \(q_i\) are called the ``apparent singularities'' associated with the first-component scalar reduction. Their dual coordinates are defined by
\begin{align} 
\displaystyle
p_i:=\widetilde L_{1,1}(q_i),
\quad i=1,\ldots,g, \qquad \text{with} \qquad \displaystyle
\widetilde L_{1,2}(\lambda)
=\frac{\prod_{i=1}^{g}(\lambda-q_i)}
       {\prod_{s=1}^{n}(\lambda-X_s)^{r_s}}.
\end{align} 
Each pair \((q_i,p_i)\) lies on the spectral curve
\[
\det\!\bigl(p_iI_2-\widetilde L(q_i)\bigr)=0.
\]
\end{definition}

\subsection{Oper gauge and parameterization}

We now use the coordinates that determine the $[1,2]$ entry. This choice agrees with the coordinates defined for the purely generic and twisted setups.
Let us now consider an orbit in $\hat{F}_{\mathcal{R},\mathbf{r}}$ and a representative $\widetilde{L}(\lambda)$ of this orbit normalized at infinity as above. Let $\widetilde{\Psi}(\lambda)$ be a fundamental matrix of horizontal sections of the linear system
\beq  \partial_\lambda \widetilde{\Psi}(\lambda)=\widetilde{L}(\lambda)\widetilde{\Psi}(\lambda).\eeq
The differential system $\partial_\lambda \widetilde{\Psi}(\lambda)=\widetilde{L}(\lambda)\widetilde{\Psi}(\lambda)$ may be rewritten as a scalar differential equation for $\widetilde{\Psi}_{1,1}$ that is equivalent to a companion-like matrix system. More precisely, defining 
\begin{align}
    \label{GaugeGexpr}  \Psi(\lambda)=G(\lambda) \widetilde{\Psi}(\lambda) \quad \text{with} \quad G(\lambda)=\begin{pmatrix} 1&0\\ \widetilde{L}_{1,1}& \widetilde{L}_{1,2}\end{pmatrix} ,
\end{align} we get that $\Psi$ is a solution of the companion-like system
\begin{align}
    \label{CompanionMatrix}\partial_\lambda \Psi(\lambda)=L(\lambda)\Psi(\lambda)\quad \text{with}\quad L(\lambda)=\begin{pmatrix}0&1\\ L_{2,1}&L_{2,2}\end{pmatrix},
\end{align} given by
\begin{align}
    \label{LInTermsOfTdL} L_{2,1}=-\det \widetilde{L}+\partial_\lambda\widetilde{L}_{1,1}-\widetilde{L}_{1,1}\frac{\partial_\lambda\widetilde{L}_{1,2}}{\widetilde{L}_{1,2}}, \qquad
L_{2,2}=\Tr\, \widetilde{L} +\frac{\partial_\lambda\widetilde{L}_{1,2}}{\widetilde{L}_{1,2}}.
\end{align} 
In particular, $\Psi$ and $\widetilde{\Psi}$ have the same first row. Writing $\Psi_{1,1}=\widetilde{\Psi}_{1,1}\overset{\text{def}}{=}\psi_1$ and $\Psi_{1,2}=\widetilde{\Psi}_{1,2}\overset{\text{def}}{=}\psi_2$, we obtain
\beq \Psi(\lambda)=\begin{pmatrix}\widetilde{\Psi}_{1,1}(\lambda)& \widetilde{\Psi}_{1,2}(\lambda)\\ \partial_\lambda \widetilde{\Psi}_{1,1}(\lambda)& \partial_\lambda \widetilde{\Psi}_{1,2}(\lambda) \end{pmatrix}=\begin{pmatrix}\psi_{1}(\lambda)& \psi_2(\lambda)\\ \partial_\lambda \psi_{1}(\lambda)& \partial_\lambda \psi_{2}(\lambda) \end{pmatrix}.\eeq
The companion-like system \eqref{CompanionMatrix} is equivalent to saying that $\psi_1$ and $\psi_2$ satisfy the linear ODE:
\beq \left(\left[\partial_{\lambda}\right]^2 -L_{2,2}(\lambda)\partial_\lambda -L_{2,1}(\lambda)\right)\psi_i=0,\eeq 
which is sometimes referred to as the ``quantum curve''. We are now set to obtain the explicit parameterization of the connection matrix. In terms of the Darboux coordinates $(q_i,p_i)_{1\leq i\leq g}$ and the irregular times $\mathbf{t}$, we can write the gauge transformation relating $\Psi$ and $\widetilde{\Psi}$ explicitly using the definition of the apparent singularities. We have the following result. 

\begin{proposition}[Parameterization of the companion matrix] \label{ExplicitLoper} In the oper gauge, the Lax matrix admits the following parameterization corresponding to our choice of the apparent singularities 
\begin{align}
    L(\lambda) = \begin{pmatrix}
        0 & 1 \\ L_{2,1} (\lambda) & L_{2,2} (\lambda)
    \end{pmatrix}.
\end{align}
For $r_\infty \geq 3$, or equivalently $m\geq 1$, the entries of the second row are given by
\begin{align}
L_{2,1}(\lambda)={}&
-\sum_{k=m-1}^{2m}\Pi_{\infty,k}\lambda^k
+\frac{\tau-1}{2}t_{\infty,2m+2}\lambda^{m-1} -\sum_s\sum_{j=r_s+1}^{2r_s} \nonumber
\frac{\Pi_{s,j}}{(\lambda-X_s)^j}\\
&+\sum_{k=0}^{m-2}H_{\infty,k}\lambda^k
+\sum_s\sum_{k=1}^{r_s}
\frac{H_{s,k}}{(\lambda-X_s)^k}
-\sum_i\frac{p_i}{\lambda-q_i}. \nonumber  \\
    L_{2,2} (\lambda)=& P_1(\lambda) +\sum_{i=1}^{g}\frac1{\lambda-q_i}-\sum_{s=1}^{n}\frac{r_s}{\lambda-X_s}, 
\end{align}
where, with $S_{s,k}=t_{X_s^{(1)},k}+t_{X_s^{(2)},k}$ for $0\leq k\leq r_s-1$, the rational function $P_1(\lambda)$ and the additional coefficients are defined by
\begin{align}
P_1(\lambda):=&\operatorname{Tr}\widetilde L(\lambda) = -\sum_{j=1}^{r_\infty-1}t_{\infty,2j}\lambda^{j-1}+ \sum_{s=1}^{n}\sum_{k=0}^{r_s-1} \frac{S_{s,k}}{(\lambda-X_s)^{k+1}},  \nonumber \\
  \Pi_{s,j} =& \sum_{\substack{a+b=j-2\\0\leq a,b\leq r_s-1}} t_{X_s^{(1)},a}\,t_{X_s^{(2)},b}\,, \qquad     \Pi_{\infty,k} = \frac14 \sum_{\substack{a+b=2k+4\\1\leq a,b\leq2m+2}} (-1)^b t_{\infty,a}t_{\infty,b}.
\end{align}
For $r_\infty=2$, we have 
\begin{align}
    L_{2,1}(\lambda)= -\frac14t_{\infty,2}^2 -\sum_s\sum_{j=r_s+1}^{2r_s} \frac{\Pi_{s,j}}{(\lambda-X_s)^j} +\sum_s\sum_{k=1}^{r_s} \frac{H_{s,k}}{(\lambda-X_s)^k} -\sum_i\frac{p_i}{\lambda-q_i}.
\end{align}
The coefficient of \(\lambda^{-1}\) in the expansion of $L_{2,1}$ at infinity is $\sum_s H_{s,1}-\sum_i p_i$. Consequently, we have the additional constraint
\begin{align}\label{eq:infinity-accessory-constraint}
    \sum_sH_{s,1}=\sum_i p_i+\chi\, \qquad \text{with} \qquad  \chi = \frac14t_{\infty,1}^2 +\frac{\tau-1}{2}t_{\infty,2}.
\end{align}
\end{proposition}
\begin{proof}
    Appendix~\ref{AppendixA} gives the proof using the local formal asymptotics of the horizontal sections.
\end{proof}
\begin{remark}[Apparent coordinates and the symplectic structure] \label{remarkonapparent}
Fix the pole positions and the local formal data, and assume
that the finite irregular poles have distinct leading eigenvalues,
the simple poles are nonresonant, and the ramification condition
$\gamma\neq0$ holds at infinity. We restrict to the open locus
where the apparent points $q_1,\ldots,q_g$ are pairwise distinct
and avoid the prescribed poles. The apparent-coordinate construction of Diarra--Loray
\cite{DiarraLoray2022} applies to this ramified rank-two setting,
after the elementary modification at infinity relating our
trivial-bundle presentation to their degree-one bundle model.
It identifies the corresponding open subset of the moduli space
with an open subset of the space of unordered apparent points
and dual parameters. An ordering of the apparent points may
therefore be chosen locally. The symplectic property, including ramified irregular poles, is established in \cite[Theorem~4.3]{Komyo2024}.
To compare conventions, put $D(\lambda)=\prod_{s=1}^{n}(\lambda-X_s)^{r_s}$. The transformation $ \Phi=\operatorname{diag}(1,-D(\lambda))\Psi$ puts our oper system into the Diarra--Loray companion
normalization. In the convention $(\partial_\lambda+\Omega)\Phi=0$, the residue of $\Omega_{2,1}$ at $q_i$ is
\[
\zeta_i
=\operatorname*{Res}_{\lambda=q_i}
\bigl(D(\lambda)L_{2,1}(\lambda)\bigr)
=-D(q_i)p_i.
\]
Consequently, on each fibre with fixed pole positions and
formal data, the natural symplectic form is
\[
\omega
=\sum_{i=1}^{g}
d\!\left(\frac{\zeta_i}{D(q_i)}\right)\wedge dq_i
=\sum_{i=1}^{g}dq_i\wedge dp_i.
\]
Thus $(q_i,p_i)_{i=1}^{g}$ are local Darboux coordinates on
the indicated open subset.
\end{remark}
The polynomial sum involving \(H_{\infty,k}\) is empty for \(m=1\). The number of undetermined coefficients for $r_\infty\geq 3$ is
\begin{align}
    (m-1)+\sum_s r_s=g.
\end{align}
This is consistent with the count for $r_\infty=2$ as well. We will see in the next sections that these coefficients enter into the trivialization of the symplectic structure. We are now ready to consider isomonodromic deformations and to parameterize the auxiliary matrices. 

\subsection{Isomonodromic deformations and the auxiliary matrix}

We first define an isomonodromic deformation vector on the base. This leads to the zero-curvature equation.
\begin{definition}[Isomonodromic deformation vector]\label{isodeformationvector}
Let \(\mathbb B\) denote the local deformation base with coordinates
$\mathbf u= \left( (t_{\infty,k})_{1\leq k\leq2r_\infty-2}, (t_{X_s^{(i)},k})_{\substack{1\leq s\leq n,\;1\leq i\leq2\\1\leq k\leq r_s-1}}, (X_s)_{1\leq s\leq n} \right)$, restricted to the locus where the pole positions are distinct, $t_{\infty,2r_\infty-3}\neq0$, and the leading coefficient at each finite irregular pole has distinct eigenvalues. A general deformation vector field on \(\mathbb B\) is a holomorphic vector field
\begin{align}
\mathcal L_{\boldsymbol\alpha}
=
\sum_{k=1}^{2r_\infty-2}
\alpha_{\infty,k}\,
\frac{\partial}{\partial t_{\infty,k}}+ \sum_{s=1}^{n}\sum_{i=1}^{2}\sum_{k=1}^{r_s-1} \alpha_{X_s^{(i)},k}\, \frac{\partial}{\partial t_{X_s^{(i)},k}}
+ \sum_{s=1}^{n} \alpha_{X_s}\, \frac{\partial}{\partial X_s}.
\end{align}
The coefficients of \(\boldsymbol \alpha\) may depend holomorphically on the base coordinates along with the monodromies. At a given point \(\mathbf u\), this expression defines an element of \(T_{\mathbf u}\mathbb B\).
\end{definition}

\begin{remark}
A vector field on the deformation base specifies how the times and pole positions vary. Its action on the phase-space coordinates \((q_i,p_i)\) is supplied by the isomonodromic connection. Its horizontal lift has the form
\begin{align}
\mathcal L_{\boldsymbol\alpha}^{iso} = \mathcal L_{\boldsymbol\alpha} +\sum_{i=1}^{g} \left( F_i^{(\boldsymbol\alpha)}\frac{\partial}{\partial q_i}
+ G_i^{(\boldsymbol\alpha)}\frac{\partial}{\partial p_i} \right),
\end{align}
where the functions $F_i^{(\boldsymbol\alpha)}$ and $G_i^{(\boldsymbol\alpha)}$ describe the evolution preserving the generalized monodromy data. In the normalized gauge, the associated auxiliary matrix satisfies $\mathcal L_{\boldsymbol\alpha}^{iso} [\widetilde\Psi] = \widetilde A_{\boldsymbol\alpha}\widetilde\Psi$, and compatibility with
$\partial_\lambda\widetilde\Psi=\widetilde L\widetilde\Psi$
requires
\begin{align}
      \mathcal L_{\boldsymbol\alpha}^{iso} [\widetilde L] -\partial_\lambda \widetilde A_{\boldsymbol\alpha} +[\widetilde L,\widetilde A_{\boldsymbol\alpha}] =0.
\end{align}
Along an isomonodromic family, one usually suppresses the superscript ``iso'' and understands differentiation as including the induced evolution of $q_i$ and $p_i$. 
\end{remark}

We will now concentrate on obtaining an explicit parameterization for the auxiliary matrix by deforming the horizontal sections of the system in the oper gauge. The deformation depends on the vector $\boldsymbol \alpha$. We associate the following auxiliary matrices with it 
\begin{align}
 \widetilde{A}_{\boldsymbol{\alpha}}(\lambda)=\mathcal{L}_{\boldsymbol{\alpha}}[\widetilde{\Psi}(\lambda)] \widetilde{\Psi}^{-1}(\lambda)
 \qquad &\Leftrightarrow \qquad \mathcal{L}_{\boldsymbol{\alpha}}[\widetilde{\Psi}(\lambda)] =\widetilde{A}_{\boldsymbol{\alpha}}(\lambda) \widetilde{\Psi}(\lambda)\cr
A_{\boldsymbol{\alpha}}(\lambda)=\mathcal{L}_{\boldsymbol{\alpha}}[\Psi(\lambda)] \Psi^{-1}(\lambda) \qquad &\Leftrightarrow \qquad \mathcal{L}_{\boldsymbol{\alpha}}[\Psi(\lambda)] =A_{\boldsymbol{\alpha}}(\lambda) \Psi(\lambda).
\end{align}

In particular, $\widetilde{A}_{\boldsymbol{\alpha}}(\lambda)$ is a rational function of $\lambda$ whose only possible poles lie in $\mathcal{R}$, while $A_{\boldsymbol{\alpha}}(\lambda)$ may also have additional poles at $\{q_1,\dots,q_g\}$ (\cite{HURTUBISE20081394}). Note that $\left(L(\lambda),A_{\boldsymbol{\alpha}}(\lambda)\right)$ and $\left(\widetilde{L}(\lambda),\widetilde{A}_{\boldsymbol{\alpha}}(\lambda)\right)$ provide equivalent Lax pairs (i.e. corresponding to the same isomonodromic deformations and providing the same Hamiltonian system) expressed in two different gauges. The corresponding compatibility equations are
\begin{align}
\label{CompatibilityEquation}\mathcal{L}_{\boldsymbol{\alpha}}[L]=[A_{\boldsymbol{\alpha}},L]+\partial_\lambda A_{\boldsymbol{\alpha}}\qquad
\mathcal{L}_{\boldsymbol{\alpha}}[\widetilde{L}]=[\widetilde{A}_{\boldsymbol{\alpha}},\widetilde{L}]+\partial_\lambda \widetilde{A}_{\boldsymbol{\alpha}}.
\end{align} 

We use the asymptotic expansions of the wave matrices to obtain information on the auxiliary matrices. The companion form of $L$ and the compatibility equations determine the second row of $A_{\boldsymbol{\alpha}}(\lambda)$
\begin{align}
 \label{TrivialEntriesA}\left[A_{\boldsymbol{\alpha}}(\lambda)\right]_{2,1}&= \partial_{\lambda} \left[A_{\boldsymbol{\alpha}}(\lambda)\right]_{1,1}+\left[A_{\boldsymbol{\alpha}}(\lambda)\right]_{1,2}L_{2,1}(\lambda),\cr
\left[A_{\boldsymbol{\alpha}}(\lambda)\right]_{2,2}&= \partial_{\lambda} \left[A_{\boldsymbol{\alpha}}(\lambda)\right]_{1,2}+\left[A_{\boldsymbol{\alpha}}(\lambda)\right]_{1,1}+\left[A_{\boldsymbol{\alpha}}(\lambda)\right]_{1,2}L_{2,2}(\lambda),
\end{align}
so that only the first row of $A_{\boldsymbol{\alpha}}(\lambda)$ remains unknown at this stage. The other two entries of the compatibility equation \eqref{CompatibilityEquation} lead to
\begin{align}\label{Compat}\mathcal{L}_{\boldsymbol{\alpha}}[L_{2,1}(\lambda)]&= \frac{\partial^2 \left[A_{\boldsymbol{\alpha}}(\lambda)\right]_{1,1}}{\partial \lambda^2} +2 L_{2,1}(\lambda)\, \partial_\lambda \left[A_{\boldsymbol{\alpha}}(\lambda)\right]_{1,2}+ \left[A_{\boldsymbol{\alpha}}(\lambda)\right]_{1,2} \, \partial_\lambda L_{2,1}(\lambda)\cr
&-  L_{2,2}(\lambda)\, \partial_{\lambda} \left[A_{\boldsymbol{\alpha}}(\lambda)\right]_{1,1},\cr
\mathcal{L}_{\boldsymbol{\alpha}}[L_{2,2}(\lambda)]&= \frac{\partial^2 \left[A_{\boldsymbol{\alpha}}(\lambda)\right]_{1,2}}{\partial \lambda^2} +2 \partial_\lambda \left[A_{\boldsymbol{\alpha}}(\lambda)\right]_{1,1}+ L_{2,2}(\lambda)\,\partial_\lambda \left[A_{\boldsymbol{\alpha}}(\lambda)\right]_{1,2}\cr
&+  \left[A_{\boldsymbol{\alpha}}(\lambda)\right]_{1,2}\,\partial_{\lambda}L_{2,2}(\lambda).
\end{align} 
We use these equations below to determine the evolutions. First, observe that the asymptotic expansions of the wave matrix $\Psi$ determine the auxiliary matrix.

\begin{proposition}[Parameterization of the auxiliary matrix] \label{AuxiliaryMatrixProp} We fix $m=r_\infty-2$ and $K=2m+1$. The auxiliary matrix admits the following parameterization 
\begin{align}
\left[A_{\boldsymbol{\alpha}}(\lambda)\right]_{1,2} &=u\lambda+v+\sum_i\frac{\mu_i}{\lambda-q_i}, \nonumber\\ 
\left[A_{\boldsymbol{\alpha}}(\lambda)\right]_{1,1} &=C_{\boldsymbol{\alpha}}+c_{{\boldsymbol{\alpha}},0} -\sum_i\frac{\mu_i p_i}{\lambda-q_i}, \nonumber\\
\left[A_{\boldsymbol{\alpha}}(\lambda)\right]_{2,1} &=C_{\boldsymbol{\alpha}}' +\sum_i\frac{\mu_i p_i}{(\lambda-q_i)^2} +\left[A_{\boldsymbol{\alpha}}(\lambda)\right]_{1,2}L_{2,1}, \nonumber \\ 
\left[A_{\boldsymbol{\alpha}}(\lambda)\right]_{2,2} &=C_{\boldsymbol{\alpha}}+c_{{\boldsymbol{\alpha}},0} -\sum_i\frac{\mu_i p_i}{\lambda-q_i} +u-\sum_i\frac{\mu_i}{(\lambda-q_i)^2} +\left[A_{\boldsymbol{\alpha}}(\lambda)\right]_{1,2}L_{2,2}\,,
\end{align}
where the additional coefficients determining the parameterization are given by
\begin{align}
    \sum_{j=0}^{\ell} t_{\infty,K-2j}\nu_{\infty,\ell-j-1} = \frac{2\alpha_{\infty,K-2\ell}}{K-2\ell}, \qquad \ell=0,\ldots,m.
\end{align}
At each finite pole, set $ \nu_{s,0}=-\alpha_{X_s}$, and define the remaining coefficients by
\begin{align}
    \sum_{j=1}^{r_s-k}
\bigl(t_{X_s^{(1)},k+j-1}-t_{X_s^{(2)},k+j-1}\bigr)\nu_{s,j}
=
-\frac{\alpha_{X_s^{(1)},k}-\alpha_{X_s^{(2)},k}}{k},
\qquad k=1,\ldots,r_s-1.
\end{align}
More explicitly, we have
\begin{align}
    u:=&\nu_{\infty,-1} =\frac{2\alpha_{\infty,K}}{K\,t_{\infty,K}},\qquad   v:=\nu_{\infty,0} = \frac1{t_{\infty,K}} \left[ \frac{2\alpha_{\infty,K-2}}{K-2} -t_{\infty,K-2}u \right]\quad(m\geq1). \nonumber \\
    \sum_i\mu_iq_i^{k-1}=&\nu_{\infty,k}, \qquad k=1,\ldots,m-1. \nonumber \\
(uX_s+v)&\delta_{j0}+u\delta_{j1} +(-1)^j\sum_i\frac{\mu_i}{(X_s-q_i)^{j+1}} =\nu_{s,j}, \quad j=0,\ldots,r_s-1 \,.
\end{align}
For \(m=0\), \(v\) is determined together with the \(\mu_i\) by the finite-pole interpolation conditions. The function $C_\alpha$ in the first diagonal entry is given by 
\begin{align}
    C_{\boldsymbol{\alpha}}(\lambda)= \sum_{k=1}^{m+1}c_{\infty,k}\lambda^k + \sum_s\sum_{k=1}^{r_s-1} \frac{c_{s,k}}{(\lambda-X_s)^k} \,,
\end{align}
where we have 
\begin{align}
    c_{s,k} = &-\frac{E_{s,k}}{2k} -\frac12\sum_{j=1}^{r_s-k} S_{s,k+j-1}\nu_{s,j}, \qquad k=1,\ldots,r_s-1. \nonumber \\
     c_{\infty,k} =& -\frac{\alpha_{\infty,2k}}{2k} +\frac12\sum_{j=k}^{m+1} t_{\infty,2j}\nu_{\infty,j-k-1}, \qquad k=1,\ldots,m+1.
\end{align}
We have denoted $S_{s,k}=t_{X_s^{(1)},k}+t_{X_s^{(2)},k}$, and $E_{s,k}=\alpha_{X_s^{(1)},k}+\alpha_{X_s^{(2)},k}$. Finally, the chosen normalization gives the remaining coefficient 
\begin{align}
    c_{\boldsymbol{\alpha},0} = \frac12\sum_{j=1}^{m+1} t_{\infty,2j}\nu_{\infty,j-1} -\frac{\tau+m}{2}\nu_{\infty,-1}.
\end{align}
\end{proposition}
\begin{proof}
    Appendix~\ref{appendixB} gives the detailed reconstruction from the explicit system. The coefficients are uniquely determined once the remaining scalar normalization is fixed.
\end{proof}
\begin{remark}
    First, the explicit nature of the above formulas is not impacted by the deformation vector $\boldsymbol{\alpha}$ since any auxiliary matrix will depend on the coefficients of the tangent vector field that one considers. In fact, these coefficients enter explicitly through the coefficient of the vector via the $\nu_{\infty,k},\nu_{s,k}$. Having a parameterization in these coefficients is actually the objective. These coefficients do not appear in the original matrix $L$ whose entries are also present here. Finally, for $m=0$, equivalently $r_\infty=2$, the proof includes the additional constraints.
\end{remark}
We are now set to study the general Hamiltonian evolution of the coordinates by solving the additional two entries of the compatibility equation. This leads in the next section to the general Hamiltonian of the system. We will then establish the reduction of the tangent space and provide the explicit reduced Hamiltonian covering in detail the examples and the degenerate Painlev\'e hierarchies under consideration.

\section{Hamiltonians and Reduction of the Deformation Base} \label{sec3}
The previous section provides the oper parameterization of the Lax pair. This section studies its compatibility equations \eqref{Compat}. This establishes the Hamiltonian evolution and a general Hamiltonian for the system thus trivializing the symplectic structure. However, in order to recover the examples, we must identify $g$ independent deformation vectors spanning the tangent space of the reduced base.

\subsection{The general Hamiltonian}

The starting point is the compatibility equation whose first row vanishes identically. We are left with the second row, whose equations are given in \eqref{Compat}. The first step is to extract the coefficient of $(\lambda-q_i)^{-2}$ in $\mathcal{L}_{\boldsymbol{\alpha}}[L_{2,2}(\lambda)]$. We obtain, for all $i\in \llbracket 1, g\rrbracket$:
\begin{align}
 \label{Lqj}\mathcal{L}_{\boldsymbol{\alpha}}[q_i]=\mu_i\bigl(2p_i-B(q_i)\bigr) -uq_i-v -\sum_{j\neq i}\frac{\mu_i+\mu_j}{q_i-q_j}.
\end{align}
In order to obtain the evolution equation for $p_i$, we extract the coefficient of $(\lambda-q_i)^{-1}$ in the entry $\mathcal{L}_{\boldsymbol{\alpha}}[L_{2,1}(\lambda)]$. We get, for all $i\in \llbracket 1,g\rrbracket$,
\begin{align}
    \label{Lpj} \mathcal{L}_{\boldsymbol{\alpha}}[p_i] = & \mu_i\left[p_iB'(q_i)+F'(q_i)+J'(q_i)\right] +up_i+C_\alpha'(q_i) +\sum_{j\neq i} \frac{(\mu_i+\mu_j)(p_j-p_i)}{(q_i-q_j)^2}\,,
\end{align} 
where we set 
\begin{align}
    B(\lambda) = &P_1(\lambda ) - \sum_s \frac{r_s}{\lambda - X_s}, \qquad J(\lambda) := \sum_{k=0}^{m-2}H_{\infty,k}\lambda^k +\sum_s\sum_{k=1}^{r_s} \frac{H_{s,k}}{(\lambda-X_s)^k} \nonumber \\
    F(\lambda) = & 
 \delta_{m \geq 1}\left( -\sum_{k=m-1}^{2m}\Pi_{\infty,k}\lambda^k
+\frac{\tau-1}{2}t_{\infty,2m+2}\lambda^{m-1} \right)-\sum_s\sum_{j=r_s+1}^{2r_s} \nonumber
\frac{\Pi_{s,j}}{(\lambda-X_s)^j} -\delta_{m,0} \frac14 t_{\infty,2}^{\,2}.
\end{align}
Here $C_\alpha'(q_i)$ means that $C_\alpha$ is differentiated with respect to the spectral variable and then evaluated at $q_i$. These are the evolution equations for both coordinates. To make the evolution explicit, we need an expression for $J(\lambda)$, which contains all the accessory coefficients.

\begin{lemma}[Determination of the accessory coefficients] Using the parameterizations of \autoref{ExplicitLoper} and \autoref{AuxiliaryMatrixProp} and eliminating \(\mathcal L_{\boldsymbol\alpha}[q_j]\) from the double-pole coefficients of the isomonodromic compatibility equations, we obtain the following identities for $j=1,\ldots,g$
\begin{align}
    J(q_j)=R_j \qquad \text{with} \qquad  R_j = p_j^2-B(q_j)p_j-F(q_j) +\sum_{\substack{i=1\\i\neq j}}^{g} \frac{p_i-p_j}{q_j-q_i}.
\end{align}
It suffices to consider the isomonodromic lift of the base direction \(\partial_{t_{\infty,1}}\) to obtain all these identities. For \(m=0\), impose also the infinity constraint
\begin{align}
    \sum_{s=1}^{n}H_{s,1}=\sum_{j=1}^{g}p_j+\chi, \qquad \chi=\frac14t_{\infty,1}^{2} +\frac{\tau-1}{2}t_{\infty,2}.
\end{align}
Then the accessory coefficients are uniquely determined.
\end{lemma}
\begin{proof}
Extract the coefficient of $(\lambda-q_j)^{-2}$ in the equation for $\mathcal{L}_{\boldsymbol{\alpha}}[L_{2,1}(\lambda)]$ in \eqref{Compat} and substitute the evolution of $q_j$ given by \eqref{Lqj}. For the choice of a direction for which $\mu_j\neq 0$, see Appendix~\ref{AppendixC}.
\end{proof}
\begin{remark}
    The above result gives an explicit formula for each of the coefficients of $J(\lambda)$. Set $D_s(\lambda)=\frac{D(\lambda)}{(\lambda-X_s)^{r_s}}$ and define 
    \begin{align}
\mathcal P(\lambda)
=
\sum_{j=1}^{g}
R_jD(q_j)
\frac{Q(\lambda)}{(\lambda-q_j)Q'(q_j)}
+
\begin{cases}
0,&m\ge1,\\
\sigma Q(\lambda),&m=0,
\end{cases}
    \end{align}
where $\sigma = \sum_i p_i + \chi$. We then obtain
    \begin{align}
        H_{s,k} = \left. \frac{1}{(r_s-k)!} \partial_\lambda^{\,r_s-k} \left(\frac{\mathcal P(\lambda)}{D_s(\lambda)}\right) \right|_{\lambda=X_s}, \qquad 1\le k\le r_s.
    \end{align}
For \(m\ge2\), the polynomial accessory coefficients are
\begin{align}
    H_{\infty,k} = \sum_{j=1}^{g}\frac{R_jD(q_j)}{Q'(q_j)} [\zeta^{\,m-2-k}] \frac{\displaystyle\prod_{i\neq j}(1-q_i\zeta)} {\displaystyle\prod_{s=1}^{n}(1-X_s\zeta)^{r_s}},
\qquad 0\le k\le m-2.
\end{align}
Here \([\zeta^\ell]\) denotes the Taylor coefficient at \(\zeta=0\), equivalently the \(\ell\)-th derivative at zero divided by \(\ell!\). \end{remark}

\begin{remark}
For the examples discussed below, we have
\begin{align}
r_s=1:\qquad &H_{s,1}=\frac{\mathcal P(X_s)}{D_s(X_s)}, \nonumber\\[1mm] 
r_s=2:\qquad &H_{s,2}=\frac{\mathcal P(X_s)}{D_s(X_s)}, \qquad \qquad H_{s,1}
= \frac{\mathcal P'(X_s)}{D_s(X_s)} -\frac{\mathcal P(X_s)D_s'(X_s)}{D_s(X_s)^2}.
\end{align}
In particular, for a single double finite pole, \(D_s=1\), so
\begin{align}
    H_{s,2}=\mathcal P(X_s), \qquad H_{s,1}=\mathcal P'(X_s).
\end{align}
\end{remark}

The cubic-pole coefficients of the compatibility equations at the apparent points vanish identically. The explicit evolution equations now allow us to state one of our main results.

\begin{theorem}[The evolution and the general Hamiltonian]\label{ThmHam} In terms of the accessory coefficients, define the Hamiltonian by
\begin{align}
\operatorname{Ham}^{(\boldsymbol\alpha)} (\mathbf{q},\mathbf{p})
=&
\sum_{k=0}^{m-2}\nu_{\infty,k+1}H_{\infty,k}
+\sum_s\alpha_{X_s}H_{s,1}
-\sum_s\sum_{k=2}^{r_s}\nu_{s,k-1}H_{s,k} \nonumber  \\
&+u\left[
\sum_s(X_sH_{s,1}+H_{s,2})-\sum_iq_ip_i
\right] \nonumber  \\
&+(1-\varepsilon)v\left[
\sum_sH_{s,1}-\sum_ip_i
\right]
-\sum_iC_\alpha(q_i)\,,    
\end{align}
where 
\begin{align}
m=r_\infty-2,\qquad \varepsilon= \begin{cases}
0,&m\ge1,\\
1,&m=0,
\end{cases}
\qquad \chi=\frac14t_{\infty,1}^{2}
+\frac{\tau-1}{2}t_{\infty,2}.    
\end{align}
Absent accessory parameters are set to zero. Here \(u,v,\mu_i\) depend on the chosen direction \(\boldsymbol\alpha\). The evolution equations for the coordinates are Hamiltonian in the sense that 
\begin{align}
    \forall\, j\in \llbracket 1,g\rrbracket \,:\quad \mathcal{L}_{\boldsymbol{\alpha}}[q_j]=\frac{\partial \text{Ham}^{(\boldsymbol{\alpha})}(\mathbf{q},\mathbf{p})}{\partial p_j} \quad \text{ and } \quad \mathcal{L}_{\boldsymbol{\alpha}}[p_j]=-\frac{\partial \text{Ham}^{(\boldsymbol{\alpha})}(\mathbf{q},\mathbf{p})}{\partial q_j}.
\end{align}
\end{theorem}
\begin{proof}
The proof is given in Appendix~\ref{AppendixC}.
\end{proof}

\begin{remark}
    The Hamiltonian also has the form 
\begin{align}
\operatorname{Ham}^{(\boldsymbol\alpha)}(\mathbf{q},\mathbf{p})
=&
\sum_{i=1}^{g}\mu_i
\bigl(p_i^2-B(q_i)p_i-F(q_i)\bigr) -\sum_{1\le i<j\le g}
\frac{(\mu_i+\mu_j)(p_i-p_j)}{q_i-q_j}\nonumber  \\
&-\sum_{i=1}^{g}(uq_i+v)p_i
-\sum_{i=1}^{g}C_\alpha(q_i)
-\varepsilon\chi v.    
\end{align}
\end{remark}

The above theorem gives the explicit Hamiltonian and, through the fundamental symplectic two-form, trivializes the symplectic structure of the isomonodromic deformation equations. While the result could be stated in various ways, such as the Hamiltonian representation of isomonodromic deformations restricted to our class of connections, we chose to present it as a trivialization of the symplectic structure. As we will see in the next subsection, some directions have trivial normalized phase evolution. This motivates the reduction of the deformation base.

\begin{remark}[Fundamental symplectic two-form]
Fix the formal monodromy exponents and let
$\pi\colon\mathcal M\to\mathbb B$ denote the local family of connections
on the apparent-coordinate chart of \autoref{apparentsingulaties}. Write
$u_1,\ldots,u_N$ for the deformation coordinates of \autoref{isodeformationvector},
including the positions of the finite poles, and let $H_a$ be the
Hamiltonian associated with $\partial_{u_a}$. Define the fundamental two-form on $\mathcal M$ by
\[
  \Omega
  = \sum_{i=1}^{g} dq_i\wedge dp_i
    - \sum_{a=1}^{N} du_a\wedge dH_a
  = -d\!\left(
      \sum_{i=1}^{g} p_i\,dq_i - \sum_{a=1}^{N} H_a\,du_a
    \right),
\]
where $d$ denotes the exterior differential on the total space.
Thus $\Omega$ is closed, and its restriction to each fixed-time fibre
is the symplectic form $\omega=\sum_{i=1}^{g}dq_i\wedge dp_i$
of \autoref{remarkonapparent}. The form $\Omega$ also determines the isomonodromic connection, if $Z$ projects to $\partial_{u_a}$, then its pairings with the vertical coordinate fields are
\[
  \Omega(Z,\partial_{p_i})=Z[q_i]-\partial_{p_i}H_a,
  \qquad
  \Omega(Z,\partial_{q_i})=-Z[p_i]-\partial_{q_i}H_a.
\]
By \autoref{ThmHam} these pairings vanish for every $i$ precisely when
$Z$ is the isomonodromic lift of $\partial_{u_a}$. Hence
$(\ker d\pi)^{\perp_\Omega}$ is the isomonodromic horizontal
distribution. This is the sense in which \autoref{ThmHam}
\emph{trivializes the symplectic structure}: the apparent coordinates
identify the fibres locally with a common Darboux chart, and
the Hamiltonian formula gives the horizontal lift of every deformation
direction in that chart, before the reduction of the deformation base. Finally, adding a one-form $\eta$ on $\mathbb B$ to the Hamiltonian
one-form $\sum_{a=1}^{N}H_a\,du_a$ changes $\Omega$ by $\pi^*d\eta$.
Since $\pi^*d\eta$ vanishes whenever one argument is vertical,
both the fibre symplectic form and the horizontal distribution remain
independent.
\end{remark}

\subsection{Reduction through the trace and affine transformations} \label{sec3.2}
So far we have considered isomonodromic deformations with respect to all deformation parameters, specified by $\mathcal{L}_{\boldsymbol{\alpha}}$ for a general tangent vector $\boldsymbol{\alpha}\in \mathbb{C}^{2g+4-n}$. As we will see below, there is a distribution of dimension $g+4-n$ along whose isomonodromic lifts the normalized Darboux coordinates are constant. The local quotient has dimension $g$. To see why, recall that the deformation base \(\mathbb B\) has dimension
\[
\dim\mathbb  B
=2r_\infty-2+2\sum_{s=1}^{n}(r_s-1)+n
=2g+4-n.
\]
This parameterization retains the freedom associated with the scalar part of the connection and with the choice of affine spectral coordinate. Consequently, it contains deformation directions whose effect can be absorbed by suitable normalizations of the connection and of its Darboux coordinates. The purpose of the reduction is to separate these normalization directions from the remaining deformations. More precisely, the scalar directions are generated by
\[
  \frac{\partial}{\partial t_{\infty,2j}}\quad(1\leq j\leq m+1), \qquad
\frac{\partial}{\partial t_{X_s^{(1)},k}}
+
\frac{\partial}{\partial t_{X_s^{(2)},k}},
\qquad
1\leq s\leq n,\quad 1\leq k\leq r_s-1.
\]
They form a distribution of rank \(g+2-n\). Together with the infinitesimal generators of the affine transformations 
\[
\lambda\longmapsto a\lambda+b,
\qquad a\neq0,
\]
they determine the distribution of normalization directions. We establish that, on the open set under consideration, this distribution is involutive and has rank \(g+4-n\). Its local quotient therefore defines a reduced deformation base of dimension
\[
(2g+4-n)-(g+4-n)=g.
\]
To obtain a Hamiltonian system over this reduced base, we construct normalized Darboux coordinates. The remaining deformation equations can then be expressed in terms of local coordinates on the quotient, which constitute the nontrivial essential times.

\medskip

Let us stress that this reduction of the deformation base was already known from the early works of Fuchs and Garnier (see \cite{FromGaussToPainleve}) in the case of Fuchsian singularities. Although the strategy remains the same, we need to keep track of the transformations $\lambda \to a\lambda+b$ and $\widetilde{\Psi}\to \e^{-\varphi} \widetilde{\Psi}$ on all quantities involved not only in the Hamiltonian systems but also in the entries of the Lax matrices. The reduction concerns the deformation base; each symplectic fibre retains its $g$ pairs of Darboux coordinates. We first remove the scalar part of the connection, then fix the affine spectral coordinate. The resulting coordinates on the base are dual to explicit deformation
vectors, and the corresponding Hamiltonians are obtained from \autoref{ThmHam} by a time-dependent canonical transformation.

 \medskip 
 
 Set as before $m=r_\infty-2, d=\sum_{s=1}^n r_s$, and $K=2m+1$. We work on a simply connected local chart where $t_{\infty,K}\neq0$, the finite poles are distinct, and the apparent points are distinct from one another and from the finite poles. For $0\leq k\leq r_s-1$, set
\[
 S_{s,k}=t_{X_s^{(1)},k}+t_{X_s^{(2)},k},\qquad
 \theta_{s,k}=\frac{t_{X_s^{(1)},k}-t_{X_s^{(2)},k}}2.
\]
The quantities $S_{s,0}$ and $\theta_{s,0}$ are fixed parameters.
Choose local logarithms and define
\begin{equation}
 \label{red:primitive}
 \varphi(\lambda)=
 -\sum_{j=1}^{m+1}\frac{t_{\infty,2j}}{2j}\lambda^j
 -\frac12\sum_s\sum_{k=1}^{r_s-1}
                      \frac{S_{s,k}}{k(\lambda-X_s)^k}
 +\frac12\sum_s S_{s,0}\log(\lambda-X_s).
\end{equation}
Then $\partial_\lambda\varphi=P_1/2$. The wave matrix
$\overline\Psi=e^{-\varphi}\widetilde\Psi$ satisfies
\[
 \partial_\lambda\overline\Psi=\overline L\,\overline\Psi,
 \qquad
 \overline L=\widetilde L-\frac12P_1 I_2,\qquad
 \operatorname{Tr}\overline L=0.
\]
This factors out the determinant connection. In particular, it is a
local scalar gauge transformation, not necessarily a single-valued
rational one. It replaces the finite exponents by
$\theta_{s,0},-\theta_{s,0}$; their fixed scalar sums have not been
introduced as deformation variables. 

\begin{proposition}[Trace directions and shifted momenta]
\label{red:prop-trace}
The apparent coordinates of $\overline L$ are
\begin{equation}
 \label{red:bar-p}
 q_i,\qquad \overline p_i=p_i-\frac12P_1(q_i).
\end{equation}
This change is symplectic on every fixed-time fibre. The isomonodromic
evolutions of $q_i,\overline p_i$ vanish along all the coordinate
directions
\[
 \partial_{t_{\infty,2j}}\quad(1\leq j\leq m+1),\qquad
 \partial_{S_{s,k}}
 =\frac12\left(\partial_{t_{X_s^{(1)},k}}
                         +\partial_{t_{X_s^{(2)},k}}\right)
 \quad(1\leq k\leq r_s-1).
\]
Consequently, after trace removal the deformation parameters are $ \left( (t_{\infty,2j+1})_{0\leq j\leq m},
 (\theta_{s,k})_{1\leq k\leq r_s-1}, (X_s)_{1\leq s\leq n} \right) $ and their number is $m+d+1=g+2$.
\end{proposition}

\begin{proof}
Scalar subtraction leaves $\widetilde L_{1,2}$ unchanged, and subtracts
$P_1(q_i)/2$ from its diagonal value at $q_i$. This proves
\eqref{red:bar-p}. With the base fixed,
\[
 \sum_i dq_i\wedge d\overline p_i
 =\sum_i dq_i\wedge dp_i
       -\frac12\sum_iP_1'(q_i)\,dq_i\wedge dq_i
 =\sum_i dq_i\wedge dp_i.
\]

For a pure trace deformation \(\mathcal L_{\boldsymbol\alpha}\), the odd infinity times, the finite differences \(\theta_{s,k}\), and the pole positions \(X_s\) are fixed. \autoref{AuxiliaryMatrixProp} therefore gives
\[
\nu_{s,j}=0
\quad
(1\leq s\leq n,\ 0\leq j\leq r_s-1),
\qquad
\nu_{\infty,k}=0
\quad
(-1\leq k\leq m-1).
\]
The finite constant coefficients vanish because the pole positions are fixed; the remaining prescribed coefficients vanish by the triangular interpolation equations. Uniqueness of the global interpolation problem then implies
\[
(A_{\boldsymbol\alpha})_{1,2}=0,
\qquad
u=v=\mu_1=\cdots=\mu_g=0.
\]
This argument also applies when \(m=0\), in which case the infinity condition alone gives only \(u=0\). We then obtain
\[
C_{\boldsymbol\alpha}
=\mathcal L_{\boldsymbol\alpha}\varphi,
\qquad \text{and therefore} \qquad
\partial_\lambda(A_{\boldsymbol\alpha})_{1,1}
=\partial_\lambda(\mathcal L_{\boldsymbol\alpha}\varphi).
\]
The coordinate evolution equations now give the following identities
\[
 \mathcal L_{\boldsymbol\alpha}[q_i]=0,\qquad
 \mathcal L_{\boldsymbol\alpha}[p_i]
 =\partial_\lambda(\mathcal L_{\boldsymbol\alpha}\varphi)(q_i)
 =\frac12(\mathcal L_{\boldsymbol\alpha}P_1)(q_i).
\]
The chain rule applied to \eqref{red:bar-p} proves
$\mathcal L_{\boldsymbol\alpha}[\overline p_i]=0$.
There are $m+1+\sum_s(r_s-1)=g+2-n$ trace coordinates, giving the
stated dimension.
\end{proof}

\begin{remark}[Invariance of the traceless connection and generating function]
The reduction of the trace directions admits a direct geometric
interpretation. Indeed, let $\mathcal{L}_{\alpha}$ be a pure trace
deformation direction and denote by $\varphi^{(0)}$ the function
$\varphi$ evaluated at the trace parameters.
Since the pole positions and the formal monodromy exponents are fixed,
the difference $\varphi-\varphi^{(0)}$ is a single-valued rational
function of $\lambda$. Consequently, the scalar transformation $ \widetilde{\Psi}(\lambda) = e^{\varphi(\lambda)-\varphi^{(0)}(\lambda)} \widetilde{\Psi}^{(0)}(\lambda)$
preserves the monodromy matrices, the Stokes matrices and the connection
matrices, while inducing precisely the prescribed variations of the
scalar irregular times. The corresponding auxiliary matrix in the
normalized gauge is therefore $ \widetilde{A}_{\alpha}(\lambda)
= \mathcal{L}_{\alpha}[\varphi(\lambda)]I_2$.
The compatibility equation immediately implies
\[
\mathcal{L}_{\alpha}[\overline{L}(\lambda)]
=
\partial_{\lambda}\mathcal{L}_{\alpha}[\varphi(\lambda)]I_2
-\frac{1}{2}\mathcal{L}_{\alpha}[P_1(\lambda)]I_2
=0.
\]
Thus, the entire traceless connection is invariant along the
isomonodromic lifts of the trace directions. Alternatively, the triviality of these directions can be understood
from the Hamiltonian perspective. The time-dependent canonical
transformation $(q_i,p_i)\mapsto(q_i,\overline{p}_i)$ admits the
generating function
\[
\mathcal{F}_2(\mathbf{q},\overline{\mathbf{p}},\mathbf{t})
=
\sum_{i=1}^{g}
\left(q_i\overline{p}_i+\varphi(q_i)\right),
\qquad \text{since} \quad
\frac{\partial\mathcal{F}_2}{\partial q_i}
=
\overline{p}_i+\frac{1}{2}P_1(q_i)=p_i,
\qquad
\frac{\partial\mathcal{F}_2}{\partial\overline{p}_i}=q_i.
\]
Moreover, for any pure trace direction, we have 
\[
\operatorname{Ham}^{(\alpha)}
=
-\sum_{i=1}^{g}C_{\alpha}(q_i)
=
-\sum_{i=1}^{g}(\mathcal{L}_{\alpha}\varphi)(q_i).
\]
Consequently, the transformed Hamiltonian vanishes identically,
\[
\overline{\operatorname{Ham}}^{(\alpha)}
=
\operatorname{Ham}^{(\alpha)}
+
\left.\mathcal{L}_{\alpha}[\mathcal{F}_2]
\right|_{\mathbf{q},\overline{\mathbf{p}}\text{ fixed}}
=0,
\]
which provides an alternative proof of the invariance of the shifted
Darboux coordinates.
\end{remark}

This transformation of the auxiliary coefficients was already used in \cite{MarchalP1Hierarchy,marchal2024hamiltonianrepresentationisomonodromicdeformations}. We give a direct proof here. We now turn our attention to the affine reduction, which fixes the remaining freedom to choose the scale and origin of the spectral coordinate. For functions $a\neq0$ and $b$ of the base parameters, introduce
\begin{equation}
 \label{red:affine-map}
 \zeta=a\lambda+b,\qquad
 Y_s=aX_s+b,\qquad
 \check q_i=aq_i+b,\qquad
 \check p_i=a^{-1}\overline p_i.
\end{equation}
At fixed base parameters, this transformation is chosen to preserve the fibrewise symplectic form. The normalization of the upper-right matrix entry is preserved by setting
\begin{equation}
 \label{red:matrix-transform}
 D_a=\operatorname{diag}(a^{m/2},a^{-m/2}),\qquad
 \check{\widetilde L}(\zeta)
 =\frac1aD_a\overline L\left(\frac{\zeta-b}{a}\right)D_a^{-1}.
\end{equation}
Indeed, since $g-d=m-1$,
\[
 \overline L_{1,2}(\lambda)
 =\frac{\prod_i(\lambda-q_i)}{\prod_s(\lambda-X_s)^{r_s}}
 \quad\Longrightarrow\quad
 \check{\widetilde L}_{1,2}(\zeta)
 =\frac{\prod_i(\zeta-\check q_i)}{\prod_s(\zeta-Y_s)^{r_s}}.
\]
The diagonal value at $\check q_i$ is $\check p_i$. The matrix
$\check{\widetilde L}$ is trace-free; its companion matrix, denoted
$\check L$, generally is not. Affine transformations are precisely the Möbius transformations fixing the distinguished pole at infinity. The factor $1/a$ comes from $\partial_\zeta=\frac1a\partial_\lambda$ under the change of spectral coordinate in the connection $1$-form. The transformed auxiliary matrix is fixed by the same wave-function transformation. Applying $\mathcal L_{\boldsymbol\alpha}$ to
$D_a e^{-\varphi(\lambda)}\widetilde\Psi(\lambda)$ at fixed $\zeta$ gives
\begin{equation}
 \label{red:auxiliary-transform}
\begin{aligned}
 \check{\widetilde A}_{\boldsymbol\alpha}(\zeta)
 ={}&(\mathcal L_{\boldsymbol\alpha}D_a)D_a^{-1} +D_a\left[
    \widetilde A_{\boldsymbol\alpha}(\lambda)
    -(\mathcal L_{\boldsymbol\alpha}\varphi)(\lambda)I_2
    -\frac{(\mathcal L_{\boldsymbol\alpha}a)\lambda+
                      \mathcal L_{\boldsymbol\alpha}b}{a}
                      \overline L(\lambda)
        \right]D_a^{-1},
 \qquad \lambda=\frac{\zeta-b}{a}.
\end{aligned}
\end{equation}
Here the derivatives of $\varphi$ on the right are taken at fixed
$\lambda$. Consequently, the transformed Lax pair satisfies the same
compatibility equation in the $\zeta$ coordinate. The non-scalar exponential at infinity is determined by
$-\sum_{j=0}^m t_{\infty,2j+1}\lambda^{j+1/2}/(2j+1)$.
Under \eqref{red:affine-map}, its transformed coefficients are
\begin{equation}
 \label{red:odd-transform}
 \check t_{\infty,2\ell+1}
 =\sum_{j=\ell}^m
   \binom{j-\frac12}{j-\ell}(-b)^{j-\ell}
      a^{-j-\frac12}t_{\infty,2j+1},
 \qquad 0\leq\ell\leq m.
\end{equation}
To see this, differentiate the exponent in the spectral variable,
substitute $\lambda=(\zeta-b)/a$, and expand
\[
 -\frac12\sum_{j=0}^m
      t_{\infty,2j+1}a^{-j-\frac12}(\zeta-b)^{j-\frac12}
\]
at infinity. The coefficient of $\zeta^{\ell-1/2}$ gives
\eqref{red:odd-transform}. At a finite pole the transformed times are
\begin{equation}
 \label{red:finite-transform}
 \check\theta_{s,k}=a^k\theta_{s,k}\quad(k\geq1),
 \qquad \check\theta_{s,0}=\theta_{s,0}.
\end{equation}
The choice of normalization depends on the order of the pole at infinity, first for $m\geq1$. We choose
\begin{equation}
 \label{red:normalization-positive}
 a=\left(\frac{t_{\infty,K}}2\right)^{2/K},
 \qquad
 b=\frac{t_{\infty,K-2}}{K-2}\,a^{-(K-2)/2}.
\end{equation}
Then \eqref{red:odd-transform} gives $\check t_{\infty,K}=2$ and $\check t_{\infty,K-2}=0$. This gives the essential times
\begin{equation}
 \label{red:times-positive}
 \tau_{\infty,\ell}=\frac12\check t_{\infty,2\ell+1}
      \quad(0\leq\ell\leq m-2),\qquad
 \tau_{s,k}=a^k\theta_{s,k}\quad(1\leq k\leq r_s-1),\qquad
 Y_s=aX_s+b.
\end{equation}
There are $(m-1)+\sum_s(r_s-1)+n=g$ essential times. The list at infinity is empty for $m=1$. On the other hand, suppose $m=0$. Since $g=d-1\geq0$, at least one finite pole is present. Choose the labelled pole $X_1$ as an anchor and put
\begin{equation}
 \label{red:normalization-zero}
 a=\left(\frac{t_{\infty,1}}2\right)^2,\qquad b=-aX_1.
\end{equation}
The normalization is now $\check t_{\infty,1}=2$ and $Y_1=0$.
The essential times are
\begin{equation}
 \label{red:times-zero}
 \tau_{s,k}=a^k\theta_{s,k}
       \quad(1\leq s\leq n,\ 1\leq k\leq r_s-1),\qquad
 Y_s=a(X_s-X_1)\quad(2\leq s\leq n).
\end{equation}
Their number is $\sum_s(r_s-1)+(n-1)=d-1=g$.

\begin{proposition}[Local coordinates on the deformation base]
\label{red:prop-base-coordinates}
In either case, the trace coordinates, $a,b$, and the $g$ essential
times form a local coordinate system on the original deformation base.
\end{proposition}

\begin{proof}
The inverse finite-pole formulas are
\[
 X_s=\frac{Y_s-b}{a},\qquad
 \theta_{s,k}=a^{-k}\tau_{s,k}\quad(1\leq k\leq r_s-1),\qquad
 t_{X_s^{(1)},k}=\frac12S_{s,k}+\theta_{s,k},\qquad
 t_{X_s^{(2)},k}=\frac12S_{s,k}-\theta_{s,k}.
\]
For $m=0$ one uses $Y_1=0$ and
$t_{\infty,1}=2a^{1/2}$ on the compatible branch.
For $m\geq1$, inverting \eqref{red:odd-transform} gives 
\begin{equation}
 \label{red:odd-inverse}
 t_{\infty,2\ell+1}
 =a^{\ell+\frac12}\sum_{j=\ell}^m
       \binom{j-\frac12}{j-\ell}b^{j-\ell}
                       \check t_{\infty,2j+1},
 \qquad 0\leq\ell\leq m,
\end{equation}
where $\check t_{\infty,K}=2$, $\check t_{\infty,K-2}=0$, and
$\check t_{\infty,2\ell+1}=2\tau_{\infty,\ell}$ for $\ell\leq m-2$.
This follows by reversing the affine substitution in the differentiated
formal exponential. The even infinity times are retained.
These formulas give a holomorphic local inverse.
\end{proof}
We define the following vector fields corresponding to dilation and translation.
\begin{equation}
 \label{red:affine-fields}
\begin{aligned}
 \mathcal D
 &=\sum_{j=0}^m\frac{2j+1}{2}t_{\infty,2j+1}
                       \partial_{t_{\infty,2j+1}}
   -\sum_s\sum_{k=1}^{r_s-1}k\theta_{s,k}\partial_{\theta_{s,k}}
   -\sum_sX_s\partial_{X_s},\\
 \mathcal T
 &=\sum_{j=0}^{m-1}\frac{2j+1}{2}t_{\infty,2j+3}
                       \partial_{t_{\infty,2j+1}}
   -\sum_s\partial_{X_s}.
\end{aligned}
\end{equation}
The infinity sum in $\mathcal T$ is empty when $m=0$. We use the same symbols for their isomonodromic lifts, as in the previous section when defining the general isomonodromic vector.

\begin{proposition}[Effective triviality of the discarded directions]
\label{red:prop-trivial}
The distribution generated by the trace coordinate fields and
$\mathcal D,\mathcal T$ is involutive and has rank $g+4-n$.
Its local leaves are precisely the level sets of the essential times.
The normalized Darboux coordinates satisfy
\[
 \mathcal D[\check q_i]=\mathcal D[\check p_i]
 =\mathcal T[\check q_i]=\mathcal T[\check p_i]=0,
\]
and are also constant along every trace direction.
\end{proposition}

\begin{proof}
For the companion system associated with the trace-free connection,
the auxiliary interpolation conditions of \autoref{AuxiliaryMatrixProp} give
\[
 (A_{\mathcal D})_{1,2}(\lambda)=\lambda,\qquad
 (A_{\mathcal T})_{1,2}(\lambda)=1.
\]
For example, at a finite pole the first function has Taylor
coefficients $X_s,1,0,\ldots$, and the second has coefficients
$1,0,\ldots$. These agree with
$\mathcal D[X_s]=-X_s$, $\mathcal D[\theta_{s,k}]=-k\theta_{s,k}$,
$\mathcal T[X_s]=-1$, and $\mathcal T[\theta_{s,k}]=0$.
At infinity, the defining odd-time relations give the same prescribed
jets. Uniqueness of the auxiliary interpolation then proves the
identities. Their residues at the apparent points vanish, and their
$C_\alpha$ terms vanish in the trace-free system. The coordinate evolution equations consequently reduce to
\begin{equation}
 \label{red:unshifted-affine-flows}
 \mathcal D[q_i]=-q_i,\qquad
 \mathcal D[\overline p_i]=\overline p_i,\qquad
 \mathcal T[q_i]=-1,\qquad
 \mathcal T[\overline p_i]=0.
\end{equation}
Both normalizations \eqref{red:normalization-positive} and
\eqref{red:normalization-zero} satisfy
\begin{equation}
 \label{red:ab-flows}
 \mathcal D[a]=a,\quad \mathcal D[b]=0,\qquad
 \mathcal T[a]=0,\quad \mathcal T[b]=a.
\end{equation}
The chain rule in \eqref{red:affine-map} now gives the asserted
vanishing of the normalized coordinate evolutions. The finite essential times are invariant since
\[
 \mathcal D[a^k\theta_{s,k}]=0,\qquad
 \mathcal T[a^k\theta_{s,k}]=0,\qquad
 \mathcal D[aX_s+b]=\mathcal T[aX_s+b]=0.
\]
The infinity essential times are invariant by
\eqref{red:odd-transform}, or equivalently by uniqueness of the
normalization of the two highest odd coefficients. Thus \autoref{red:prop-base-coordinates} identifies the base fields as
\begin{equation}
 \label{red:coordinate-fields}
 \mathcal D=a\partial_a,\qquad \mathcal T=a\partial_b,
\end{equation}
where all other new base coordinates are fixed.
In particular, we have the well-known commutation relation of the Lie algebra of the affine group $[\mathcal D,\mathcal T]=\mathcal T$. They are independent because $a\neq0$, and commute with the trace
coordinate fields. The full distribution is therefore involutive of
rank $(g+2-n)+2=g+4-n$. Its leaves have exactly the claimed level-set
description. Trace invariance of $\check q_i,\check p_i$ follows from \autoref{red:prop-trace}, because $a,b$ contain no trace times.
\end{proof}

\autoref{red:prop-base-coordinates} and \autoref{red:prop-trivial} give an explicit local description of the quotient by the normalization directions. The construction uses the chosen branches and, when \(m=0\), the chosen anchor. Along an isomonodromic family, the normalized Darboux coordinates depend only on the essential times and the fixed generalized monodromy data. Restoring the normalization parameters reconstructs the original connection through
\[
\widetilde L(\lambda)
=
aD_a^{-1}\check{\widetilde L}(a\lambda+b)D_a
+\frac12P_1(\lambda)I_2.
\]
Thus the reduction preserves all phase coordinates on each symplectic fibre. \autoref{Remarkdescent} explains how invariance under the normalization directions, together with flatness, implies descent of the deformation equations. We next express the essential coordinate vector fields in the original deformation parameters. Differentiating the inverse coordinate formulas while holding the normalization coordinates fixed gives
\begin{equation}
 \label{red:finite-dual}
 \frac{\partial}{\partial\tau_{s,k}}
 =a^{-k}\left(
   \frac{\partial}{\partial t_{X_s^{(1)},k}}
  -\frac{\partial}{\partial t_{X_s^{(2)},k}}\right),
 \qquad
 \frac{\partial}{\partial Y_s}=a^{-1}\frac{\partial}{\partial X_s}.
\end{equation}
The second formula is used for all $s$ when $m\geq1$, and only for
$s\geq2$ when $m=0$. For $m\geq2$,
\begin{equation}
 \label{red:infinity-dual}
 \frac{\partial}{\partial\tau_{\infty,\ell}}
 =2\sum_{j=0}^{\ell}
      a^{j+\frac12}\binom{\ell-\frac12}{\ell-j}
                b^{\ell-j}\frac{\partial}{\partial t_{\infty,2j+1}},
 \qquad 0\leq\ell\leq m-2.
\end{equation}
For example, the factor $2$ in this expression is required by the
definition $\check t_{\infty,2\ell+1}=2\tau_{\infty,\ell}$. These are coordinate vector fields: each evaluates to $1$ on its own essential time and to $0$ on every other new base coordinate. They therefore commute. The discarded coordinate fields are
$\partial_a=a^{-1}\mathcal D$ and $\partial_b=a^{-1}\mathcal T$,
together with the trace coordinate fields. In particular,
$\mathcal D,\mathcal T$ themselves form a noncommuting frame; they
should not be identified with two commuting time derivatives. These coordinate fields describe the essential deformation directions whose Hamiltonians will be computed in the next subsection. The following remarks clarify the local quotient, the associated splitting of deformation directions, and the descent of the isomonodromic connection.

\begin{remark}[Local quotient and splitting of deformation directions]
Let \(\mathbf c\) denote the trace coordinates, set \(\boldsymbol\rho=(\mathbf c,a,b)\), and let \(\boldsymbol\eta=(\eta_1,\ldots,\eta_g)\) denote the complete collection of essential times, including the relevant normalized pole positions. \autoref{red:prop-base-coordinates} identifies a neighbourhood in the deformation base with a product chart having coordinates \((\boldsymbol\rho,\boldsymbol\eta)\). The projection
\[
\pi:\mathbb B\longrightarrow\mathcal B_{\mathrm{red}},
\qquad
(\boldsymbol\rho,\boldsymbol\eta)\longmapsto\boldsymbol\eta,
\]
has kernel distribution
\[
\mathcal F=\ker(d\pi)
=
\operatorname{span}\left\{
\partial_{\rho_1},\ldots,\partial_{\rho_{g+4-n}}
\right\}.
\]
The chosen coordinates also provide a complementary distribution
\[
\mathcal H=
\operatorname{span}\left\{
\partial_{\eta_1},\ldots,\partial_{\eta_g}
\right\},
\]
where the derivatives are taken with \(\boldsymbol\rho\) fixed. Thus
\[
T\mathbb B=\mathcal F\oplus\mathcal H,
\qquad
d\pi|_{\mathcal H}:\mathcal H\xrightarrow{\sim}
\pi^*T\mathcal B_{\mathrm{red}}.
\]

The quotient \(T\mathbb B/\mathcal F\) describes the essential deformation directions independently of a choice of complement. The explicit subbundle \(\mathcal H\), however, depends on the chosen normalization coordinates. A different local section of \(\pi\) may change the representatives of essential directions by adding normalization directions. This construction reduces the dimension of the deformation base from \(2g+4-n\) to \(g\). Each symplectic fibre retains its \(g\) canonical pairs: the transformation to \((\check q_i,\check p_i)\) is an invertible canonical change on each fibre, and no phase-space coordinates are eliminated.
\end{remark} 

The preceding construction identifies a distribution of deformation
directions along which the normalized Darboux coordinates remain
constant. We now show that this distribution admits an equivalent
characterization in terms of the residues of the auxiliary matrix
at the apparent singularities. This characterization also establishes
the generic independence of the essential deformation equations.

\begin{proposition}[Characterization of the normalization directions
and independence of the essential deformations]
\label{prop:characterization_normalization_directions}
At every point of the apparent-coordinate chart, the normalization distribution is characterized by
\[
\mathcal F
=
\left\{
\mathcal L_\alpha\in T\mathbb B
\;\middle|\;
\mu_i=0,\quad 1\leq i\leq g
\right\},
\]
where the coefficients $\mu_i$ are the residues of
$(A_\alpha)_{1,2}$ at the apparent singularities $q_i$. Consequently, at every point of the apparent-coordinate chart, the linear map
\begin{align}
T\mathbb B/\mathcal F
&\longrightarrow \mathbb C^g,\\
[\mathcal L_\alpha]
&\longmapsto
(\mu_1,\ldots,\mu_g)
\end{align}
is an isomorphism. Moreover, the $g$ essential deformation equations are generically independent in the sense that $
\det\left(
\frac{\partial\check q_i}{\partial\eta_j}
\right)_{1\leq i,j\leq g}
\neq 0$ on a dense open subset of each symplectic fibre.
In particular, the normalization distribution is the maximal
distribution of deformation directions whose isomonodromic lifts
annihilate the normalized Darboux coordinates identically on the
symplectic fibres.
\end{proposition}
\begin{proof}
By the reduction above, the upper-right entry of the auxiliary matrix vanishes for every pure trace deformation, while $(A_{\mathcal D})_{1,2}(\lambda)=\lambda,$ and $(A_{\mathcal T})_{1,2}(\lambda)=1$.
Consequently, every deformation direction belonging to
$\mathcal F$ satisfies $\mu_1=\cdots=\mu_g=0$.
Conversely, suppose that a deformation direction
$\mathcal L_\alpha$ satisfies $ \mu_1=\cdots=\mu_g=0$. Then $(A_\alpha)_{1,2}(\lambda)=u\lambda+v$. At the point under consideration, define the deformation direction $\mathcal L_\beta = \mathcal L_\alpha-u\mathcal D-v\mathcal T$.
By linearity of the auxiliary interpolation problem, we obtain $(A_\beta)_{1,2}(\lambda)=0$. In particular, all its prescribed interpolation coefficients
at infinity and at the finite poles vanish. 
Therefore this implies
\[
\mathcal L_\beta[t_{\infty,2j+1}]=0,
\qquad 0\leq j\leq m,
\]
while the finite-pole interpolation conditions imply
\[
\mathcal L_\beta[X_s]=0,
\qquad
\mathcal L_\beta[\theta_{s,k}]=0,
\qquad
1\leq s\leq n,\quad 1\leq k\leq r_s-1.
\]
Hence $\mathcal L_\beta$ is a pure trace deformation.
It follows that $ \mathcal L_\alpha =\mathcal L_\beta+u\mathcal D+v\mathcal T \in\mathcal F$. This proves the characterization of $\mathcal F$. The induced linear map $ T\mathbb B/\mathcal F\longrightarrow\mathbb C^g$
is therefore injective. Since
\[
\dim(T\mathbb B/\mathcal F)
=
(2g+4-n)-(g+4-n)=g,
\]
it is an isomorphism. We now establish the generic independence of the essential
deformation equations. For $1\leq j\leq g$, denote by
$u^{(j)}$, $v^{(j)}$ and $\mu_i^{(j)}$ the auxiliary
coefficients associated with the essential coordinate vector
field $\partial_{\eta_j}$. Since the classes of the vector fields
$\partial_{\eta_1},\ldots,\partial_{\eta_g}$ form a basis of
$T\mathbb B/\mathcal F$, the preceding isomorphism implies $\det\left(\mu_i^{(j)}\right)_{1\leq i,j\leq g}\neq 0$.
Recall that the essential coordinate vector fields are defined
by keeping all normalization coordinates fixed. In particular, $\partial_{\eta_j}a=\partial_{\eta_j}b=0$. We thus obtain
\begin{align*}
\frac{\partial\check q_i}{\partial\eta_j}
&=
a\frac{\partial q_i}{\partial\eta_j}\\
&=
a\mu_i^{(j)}\bigl(2p_i-B(q_i)\bigr)
-au^{(j)}q_i-av^{(j)}
-a\sum_{\substack{\ell=1\\\ell\neq i}}^g
\frac{\mu_i^{(j)}+\mu_\ell^{(j)}}{q_i-q_\ell}.
\end{align*}
Substituting $ p_i=a\check p_i+\frac12P_1(q_i)$ and using the definition of $B(\lambda)$ gives
\begin{align*}
\frac{\partial\check q_i}{\partial\eta_j}
={}&
2a^2\mu_i^{(j)}\check p_i
+a\mu_i^{(j)}
\sum_{s=1}^n\frac{r_s}{q_i-X_s} -au^{(j)}q_i-av^{(j)}
-a\sum_{\substack{\ell=1\\\ell\neq i}}^g
\frac{\mu_i^{(j)}+\mu_\ell^{(j)}}{q_i-q_\ell}.
\end{align*}
Since $u^{(j)}$, $v^{(j)}$ and $\mu_i^{(j)}$ are independent
of the momenta, the determinant $ \det\left( \frac{\partial\check q_i}{\partial\eta_j} \right)_{1\leq i,j\leq g}$
is a polynomial in $\check p_1,\ldots,\check p_g$ whose
homogeneous component of highest total degree is
\[
2^g a^{2g}
\det\left(\mu_i^{(j)}\right)_{1\leq i,j\leq g}
\prod_{i=1}^g\check p_i.
\]
This polynomial is nonzero since $a\neq 0$ and the residue
matrix is invertible. Thus $\det\left( \frac{\partial\check q_i}{\partial\eta_j} \right)_{1\leq i,j\leq g} \neq 0$
on a dense open subset of each symplectic fibre.
Finally, consider a deformation vector field written in the
coordinates of the above remark as
\[
V=
\sum_{\mu=1}^{g+4-n}u_\mu\partial_{\rho_\mu}
+
\sum_{j=1}^g v_j\partial_{\eta_j}.
\]
Its isomonodromic lift satisfies
\[
V^{\mathrm{iso}}[\check q_i]
=
\sum_{j=1}^g v_j
\frac{\partial\check q_i}{\partial\eta_j}.
\]
If $V^{\mathrm{iso}}$ annihilates all normalized Darboux
coordinates identically on the symplectic fibres, the generic
invertibility established above implies $v_1=\cdots=v_g=0$.
Thus $V\in\mathcal F$, proving the maximality assertion.
\end{proof}

\begin{remark}[Descent of the deformation equations]\label{Remarkdescent} The invariance established in \autoref{red:prop-trivial}, together with flatness of the isomonodromic connection, implies that the deformation equations descend to \(\mathcal B_{\mathrm{red}}\). Indeed, use local coordinates $ (\boldsymbol\rho,\boldsymbol\eta,\check{\mathbf q},\check{\mathbf p})$ on the total space of the family. Since the normalized Darboux coordinates are annihilated by the isomonodromic lifts of the normalization directions, these lifts are $
N_\mu:=(\partial_{\rho_\mu})^{\mathrm{iso}}
=\partial_{\rho_\mu}$.
Write the essential lifts as
\[
E_j:=(\partial_{\eta_j})^{\mathrm{iso}}
=
\partial_{\eta_j}
+\sum_{i=1}^{g}
\left(
F_{ji}\,\partial_{\check q_i}
+
G_{ji}\,\partial_{\check p_i}
\right).
\]
Initially, the coefficients \(F_{ji},G_{ji}\) may depend on all displayed coordinates. The base coordinate fields commute, so flatness gives
$[N_\mu,E_j]=0$. In these coordinates, this identity reads
\[
\sum_{i=1}^{g}
\left(
\partial_{\rho_\mu}F_{ji}\,\partial_{\check q_i}
+
\partial_{\rho_\mu}G_{ji}\,\partial_{\check p_i}
\right)=0
\qquad \Longrightarrow \qquad
\partial_{\rho_\mu}F_{ji}
=
\partial_{\rho_\mu}G_{ji}=0
\]
for all indices. The essential deformation equations consequently have the form
\[
\frac{\partial\check q_i}{\partial\eta_j}
=
F_{ji}(\boldsymbol\eta,\check{\mathbf q},\check{\mathbf p}),
\qquad
\frac{\partial\check p_i}{\partial\eta_j}
=
G_{ji}(\boldsymbol\eta,\check{\mathbf q},\check{\mathbf p}),
\]
with the fixed formal parameters suppressed. Thus the normalization coordinates disappear from the coefficients of the essential equations. Restricting to any local section \(\boldsymbol\rho=\boldsymbol\rho_*\) produces the same reduced equations in these normalized coordinates.
\end{remark}
Finally, let us clarify that an arbitrary deformation vector field
\[
V=\sum_{\mu=1}^{g+4-n}u_\mu(\rho,\eta)\partial_{\rho_\mu}
+\sum_{j=1}^{g}v_j(\rho,\eta)\partial_{\eta_j}
\]
is projectable onto $\mathcal{B}_{\mathrm{red}}$ if and only if
its essential coefficients $v_j$ are independent of $\rho$,
or equivalently, if $[V,\Gamma(\mathcal{F})]\subseteq
\Gamma(\mathcal{F})$. In this case, its projection is given by
\[
V_{\mathrm{red}}=\sum_{j=1}^g v_j(\eta)\partial_{\eta_j}.
\]
In particular, all essential coordinate vector fields are projectable.
This additional condition concerns the choice of deformation vector
field and does not affect the descent of the isomonodromic connection
established above. We are now ready to give the explicit reduced Lax pair and Hamiltonian evolution.

\subsection{The reduced Hamiltonian and Lax pair} \label{red:ham-transform}

The two transformations of the Darboux coordinates are canonical on each fixed-time fibre but depend on the deformation parameters. Their parameter dependence therefore contributes additional terms to the Hamiltonian. We first compute these terms for an arbitrary deformation direction, and then specialize to the essential coordinate directions. Let $\operatorname{Ham}^{(\boldsymbol\alpha)}$ denote the Hamiltonian of \autoref{ThmHam}, and let $\mathcal L_{\boldsymbol\alpha}\varphi$ mean differentiation of \eqref{red:primitive} at fixed spectral argument.

\begin{proposition}[Transformation of the Hamiltonian]
\label{red:prop-ham-transform}
A Hamiltonian for the evolution of $\check q_i,\check p_i$ is
\begin{equation}
 \label{red:ham-transform-formula}
\begin{aligned}
 \check{\operatorname{Ham}}^{(\boldsymbol\alpha)}
 ={}&\operatorname{Ham}^{(\boldsymbol\alpha)}
       +\sum_i(\mathcal L_{\boldsymbol\alpha}\varphi)(q_i) +\sum_i\bigl((\mathcal L_{\boldsymbol\alpha}a)q_i
                         +\mathcal L_{\boldsymbol\alpha}b\bigr)\check p_i,
\end{aligned}
\end{equation}
where the right-hand side is expressed in the new coordinates through
\[
 q_i=\frac{\check q_i-b}{a},\qquad
 p_i=a\check p_i+\frac12P_1(q_i).
\]
For every normalization direction, the transformed Hamiltonian is independent of the phase coordinates. It may therefore be chosen to vanish by subtracting a function of the base parameters alone.
\end{proposition}

\begin{proof}
A generating function is
\[
 \mathcal S(q,\check p)
 =\sum_i\bigl((aq_i+b)\check p_i+\varphi(q_i)\bigr).
\]
It satisfies
$p_i=\partial_{q_i}\mathcal S=a\check p_i+\varphi'(q_i)$ and
$\check q_i=\partial_{\check p_i}\mathcal S$.
Along any parameterized base curve with tangent
$\mathcal L_{\boldsymbol\alpha}$, differentiation gives
\[
 \sum_i p_i\,dq_i-\operatorname{Ham}^{(\boldsymbol\alpha)}dt
 =\sum_i\check p_i\,d\check q_i
       -\check{\operatorname{Ham}}^{(\boldsymbol\alpha)}dt
       +d\!\left(\sum_i\varphi(q_i)\right)
\]
precisely for \eqref{red:ham-transform-formula}. This proves the
Hamilton equations in the transformed coordinates. For a pure trace direction one may choose
$\operatorname{Ham}^{(\boldsymbol\alpha)}
=-\sum_i(\mathcal L_{\boldsymbol\alpha}\varphi)(q_i)$,
up to a function of the base alone, so the first correction cancels it.
After trace removal, \eqref{red:unshifted-affine-flows} has Hamiltonians
$-\sum_iq_i\overline p_i$ and $-\sum_i\overline p_i$ for
$\mathcal D$ and $\mathcal T$. By \eqref{red:ab-flows}, the affine
correction in \eqref{red:ham-transform-formula} is respectively
$\sum_iq_i\overline p_i$ and $\sum_i\overline p_i$.
The transformed Hamiltonians therefore have zero phase derivatives;
their base-only terms may be chosen to vanish.
\end{proof}

We may now compute the reduced Hamiltonians by applying \autoref{ThmHam} directly to the normalized trace-free representative. Factoring out the determinant connection removes its scalar formal data, including the scalar exponents. These exponents remain fixed. For this representative the scalar primitive may be chosen to vanish, and the affine normalization is fixed by \(a=1\), \(b=0\). The Hamiltonians obtained in this way generate the reduced essential evolutions and agree, up to functions of the base alone, with those obtained from \eqref{red:ham-transform-formula}. When transforming the original Hamiltonians, the correction involving the original primitive \(\varphi\) must be retained. The following formulas make the reduction effective: they determine all accessory coefficients by interpolation and then give the Hamiltonian of each essential time. Write
\[
\check{\theta}_{s,0}=\theta_{s,0},
\qquad
\check{\theta}_{s,k}=\tau_{s,k},
\qquad (1\leq k\leq r_s-1).
\]
For $m\geq1$, encode the normalized odd infinity times in the polynomial $W(\zeta)=\zeta^m+\sum_{\ell=0}^{m-2}\tau_{\infty,\ell}\zeta^\ell$. The sum is empty for $m=1$. The fixed parts of the reduced companion matrix are
\begin{equation}
\begin{aligned}
\check B(\zeta)
&=-\sum_s\frac{r_s}{\zeta-Y_s},\\
\check F(\zeta)
&=\sum_s\sum_{k=r_s+1}^{2r_s}
\frac{
\displaystyle\sum_{\substack{a+b=k-2\\0\leq a,b\leq r_s-1}}
\check{\theta}_{s,a}\check{\theta}_{s,b}
}{(\zeta-Y_s)^k}
&\quad+
\begin{cases}
\displaystyle\sum_{k=m-1}^{2m-1}
[\zeta^{k+1}]W(\zeta)^2\,\zeta^k,
& m\geq1,\\
0,&m=0.
\end{cases}
\end{aligned}
\end{equation}
Here $[\zeta^{k+1}]W^2$ denotes a polynomial coefficient. These expressions
follow directly from \autoref{ExplicitLoper} by using the reduction of the previous subsection, in particular
\begin{equation} \label{reducedoperentries}
\check L_{2,2}(\zeta)
=\check B(\zeta)+\sum_i\frac{1}{\zeta-\check q_i},
\qquad
\check L_{2,1}(\zeta)
=\check F(\zeta)+\check J(\zeta)
-\sum_i\frac{\check p_i}{\zeta-\check q_i},
\end{equation}
with
\[
\check J(\zeta)
=\sum_{k=0}^{m-2}\check H_{\infty,k}\zeta^k
+\sum_s\sum_{k=1}^{r_s}\frac{\check H_{s,k}}{(\zeta-Y_s)^k}.
\]
At the apparent points, the interpolation conditions for $\check{J}$ are
\begin{equation}\label{accesorycalculation}
\check R_i
=\check p_i^2-\check B(\check q_i)\check p_i-\check F(\check q_i)
+\sum_{j\neq i}\frac{\check p_j-\check p_i}{\check q_i-\check q_j},
\qquad
\check J(\check q_i)=\check R_i.
\end{equation}
Put
\[
\check Q(\zeta)=\prod_i(\zeta-\check q_i),
\qquad
\check D(\zeta)=\prod_s(\zeta-Y_s)^{r_s},
\qquad
\varepsilon=
\begin{cases}
0,&m\geq1,\\
1,&m=0.
\end{cases}
\]
The reconstruction provides 
\begin{equation} \label{eq:accessory}
\check J(\zeta)
=\frac{1}{\check D(\zeta)}
\left[
\sum_i\check R_i\check D(\check q_i)
\frac{\check Q(\zeta)}
{(\zeta-\check q_i)\check Q'(\check q_i)}
+\varepsilon\left(\sum_i\check p_i+1\right)\check Q(\zeta)
\right].
\end{equation}
Indeed, the first term has the prescribed values at the apparent points.
For $m\geq1$, its numerator has degree at most $g-1$. For $m=0$, the
additional term supplies the coefficient required by
\begin{equation} \label{Condtionm=0}
\sum_s\check H_{s,1}=\sum_i\check p_i+1,
\end{equation}
because $\check t_{\infty,1}=2$ and $P_1=0$ give $\check\chi=1$.
The difference of two admissible numerators has degree at most $g-1$
and vanishes at every apparent point, proving uniqueness. Thus every $\check H_{s,k}$ is obtained by taking the indicated Laurent
coefficient of \eqref{eq:accessory}; explicitly,
\[
\check H_{s,k}
=\left.
\frac{1}{(r_s-k)!}\partial_\zeta^{r_s-k}
\left((\zeta-Y_s)^{r_s}\check J(\zeta)\right)
\right|_{\zeta=Y_s}.
\]
The $\check H_{\infty,k}$ are the coefficients of its polynomial part at
infinity. This is a finite algebraic prescription in the normalized Darboux
coordinates and essential times.

\begin{theorem}[Reduced Hamiltonians]\label{reducedHamiltoniantheorem}
For a deformation of the essential times, let $\nu_{\infty,k}$ and
$\nu_{s,k}$ denote the local coefficients of the normalized auxiliary entry
$(\check A_{\boldsymbol\alpha})_{1,2}$. A reduced Hamiltonian is
\begin{align} \label{redHam}
\check{\mathrm{Ham}}^{(\boldsymbol\alpha)}
=\sum_{k=0}^{m-2}\nu_{\infty,k+1}\check H_{\infty,k}
+\sum_s\mathcal L_{\boldsymbol\alpha}[Y_s]\check H_{s,1}
-\sum_s\sum_{k=2}^{r_s}\nu_{s,k-1}\check H_{s,k}.
\end{align}
For $m=0$, the middle sum has no contribution from $s=1$. Explicitly,
the $g$ coordinate Hamiltonians are
\begin{align}
H_{Y_s}
&=\check H_{s,1}, 
\\
H_{\tau_{s,k}}
&=\frac1k\sum_{j=1}^{r_s-1}
\check H_{s,j+1}[z^j]\frac{z^{r_s-k}}{P_s(z)},
\qquad
P_s(z)=\sum_{a=0}^{r_s-1}\check{\theta}_{s,a}z^{r_s-1-a}, \quad 1\leq s\leq n,\,\, 1\leq k\leq r_s-1
\\
H_{\tau_{\infty,\ell}}
&=\frac{2}{2\ell+1}
\sum_{k=0}^{m-2}\check H_{\infty,k}
[\zeta^{-k-1}]\frac{\zeta^{\ell+1}}{W(\zeta)},
\qquad 0\leq\ell\leq m-2.
\end{align}
When $m=0$, the range in the first equation starts at $s=2$. In the second equation, the expansion is at $z=0$; in the third one, it is at
$\zeta=\infty$. For every essential time $T$,
\begin{equation}
\frac{\partial\check q_i}{\partial T}
=\frac{\partial H_T}{\partial\check p_i},
\qquad
\frac{\partial\check p_i}{\partial T}
=-\frac{\partial H_T}{\partial\check q_i}.
\end{equation}
The coefficients in these equations depend only on the essential times,
the normalized phase coordinates, and the fixed non-scalar formal exponents. The accessory coefficients follow from \eqref{eq:accessory}, and the formulas above then determine the Hamiltonians. 
\end{theorem}

\begin{proof}
On the normalized trace-free representative, $C_{\boldsymbol\alpha}=0$.
For $m\geq1$, preserving the two highest odd times gives $u=v=0$.
The general Hamiltonian of \autoref{ThmHam} therefore immediately yields \eqref{redHam}. For $m=0$, preserving $\check t_{\infty,1}$ gives $u=0$, while
$v$ need not vanish. Nevertheless, the coefficient of the $v$-term in the
accessory-coefficient form of that theorem is $1-\varepsilon=0$, so \eqref{redHam}
holds in this case as well. The Hamilton equations follow from \autoref{red:prop-ham-transform} and the general theorem. It remains to compute the prescribed auxiliary coefficients for each coordinate direction. For a moving pole $Y_s$, the finite constant
coefficient is $\nu_{s,0}=-1$, all other prescribed finite coefficients
vanish, and all prescribed relevant infinity coefficients vanish. This proves the first equation. For $\partial_{\tau_{s,k}}$, the finite irregular interpolation equations
are, for $1\leq a\leq r_s-1$,
\[
\sum_{j=1}^{r_s-a}\check{\theta}_{s,a+j-1}\nu_{s,j}
=-\frac{\delta_{a,k}}{k},
\qquad
\nu_{s,0}=0.
\]
Multiplication by $P_s(z)$ shows that these equations are equivalent to
\[
(\check A_{\partial_{\tau_{s,k}}})_{1,2}(Y_s+z)
=-\frac1k\frac{z^{r_s-k}}{P_s(z)}+O(z^{r_s}).
\]
Here $P_s(0)=\tau_{s,r_s-1}\neq0$ by the nondegeneracy assumption.
All prescribed coefficients at the other poles vanish, as do the relevant
infinity coefficients. Substitution into \eqref{redHam} proves the second equation. For example,
at a double pole this reduces to $ H_{\tau_{s,1}}=\frac{\check H_{s,2}}{\tau_{s,1}}$.
For the infinity coordinate direction, the normalization gives
\[
\partial_{\tau_{\infty,\ell}}\check t_{\infty,2\ell+1}=2,
\qquad
\sum_j\check t_{\infty,2j+1}\zeta^j=2W(\zeta).
\]
The infinity interpolation condition consequently gives
\[
(\check A_{\partial_{\tau_{\infty,\ell}}})_{1,2}(\zeta)
=\frac{2}{2\ell+1}\frac{\zeta^{\ell+1}}{W(\zeta)}
+O(\zeta^{-m}).
\]
Its prescribed finite coefficients vanish. The last formula follows by
extracting the coefficients required in \eqref{redHam}. Finally, the interpolation leading to \eqref{eq:accessory} shows explicitly that every resulting Hamiltonian uses reduced data only.
\end{proof}

\begin{remark}[The constant auxiliary coefficient when $m=0$]
The phase-space form of the reduced Hamiltonian is
\[
\check{\mathrm{Ham}}^{(\boldsymbol\alpha)}
=
\begin{cases}
\displaystyle\sum_i\mu_i\check R_i,
&m\geq1,\\[1ex]
\displaystyle\sum_i\mu_i\check R_i
-v\left(\sum_i\check p_i+1\right),
&m=0.
\end{cases}
\]
In the second case, $(\check A_{\boldsymbol\alpha})_{1,2}(0)=0$
because the anchor $Y_1=0$ is fixed. Hence
$v=\sum_i\mu_i/\check q_i$, with the residues determined by the remaining
interpolation conditions. Thus $v$ is not an extra time. The term
involving $v$ cancels in the accessory form precisely by \eqref{Condtionm=0}; it must
be retained if the phase-space form is used.
\end{remark}

The reduction has thus removed $g+4-n$ normalization directions from the
$2g+4-n$-dimensional deformation base, while retaining all $g$ canonical
pairs. The surviving $g$ directions are the commuting coordinate fields \eqref{red:finite-dual}--\eqref{red:infinity-dual}. The resulting system is a nonautonomous isomonodromic
Hamiltonian system. In \autoref{sec:Examples}, we illustrate these formulas by recovering several known examples.

\section{Examples: Degenerate Painlev\'e} \label{sec:Examples}

We now apply the general construction to four examples: Painlev\'e III of type \(D_7\), the degenerate Painlev\'e V equation, the folded Flaschka–Newell representation of Painlev\'e II, and a Garnier system of type \(\frac52+2\). These examples illustrate how different pole configurations fit into the same framework of normalization, interpolation, and Hamiltonian reduction. The three Painlev\'e examples yield systems with one essential deformation time, while the Garnier example illustrates the construction with several commuting deformation directions. In each case, we specify the normalized formal data, identify the essential times and fixed parameters, and reconstruct the accessory coefficients and reduced Hamiltonians using the formulas of \autoref{red:ham-transform}. We then derive the corresponding Hamilton equations and Lax pair, making explicit the changes of variables and parameters needed to compare them with standard formulations in the literature. 

\medskip

In the first two examples, before affine normalization, the trace-free base coordinates are
$(t_{\infty,1},\theta_{1,1},X_1)$ in the first case and
$(t_{\infty,1},X_1,X_2)$ in the second. With
$a=(t_{\infty,1}/2)^2$ and $\zeta=a(\lambda-X_1)$, the surviving
invariants are respectively
\[
 s=a\theta_{1,1},\qquad T=a(X_2-X_1).
\]
The other two directions fix the scale and the origin of the spectral
coordinate. Including the scalar directions, the original bases have
dimensions $5$ and $4$, while the discarded distributions have ranks
$4$ and $3$. Both quotients therefore have dimension $1=g$. In \autoref{g252:section}, we consider a higher member of the hierarchy with $g=2$.

\subsection{Degenerate Painlev\'e III of type \texorpdfstring{$D_7$}{D7}} \label{PIIID_7}

This example corresponds to $r_\infty=2$, $m=0$, $d=2$, and thus $g=m+d-1=1$. We fix $\check t_{\infty,1}=2$ and $Y_1=0$. The only finite pole is at $0$ and has order $r_1=2$. Write $s=\tau_{1,1}$ for the essential time and $\theta=\theta_{1,0}$ for the fixed exponent. Here we suppress the checks on the reduced variables and matrices and write $\lambda$ for the normalized spectral variable. The oper entries follow from \eqref{reducedoperentries}
\begin{align}
 L_{2,2}(\lambda)&=\frac1{\lambda-q}-\frac2\lambda, \qquad
 L_{2,1}(\lambda) =\frac{s^2}{\lambda^4}
       +\frac{2s\theta}{\lambda^3}
       +\frac{H_{1,2}}{\lambda^2}
       +\frac{H_{1,1}}\lambda-\frac{p}{\lambda-q}.
 \label{ex:d7-oper}
\end{align}
The accessory equations \eqref{accesorycalculation} give, along with the condition $H_{1,1}=p+1$, the equation 
\[
 \frac{p+1}{q}+\frac{H_{1,2}}{q^2}
       =p^2+\frac{2p}{q}-\frac{s^2}{q^4}-\frac{2s\theta}{q^3}.
\]
Hence
\begin{equation}
 H_{1,2}=q^2p^2+qp-\frac{s^2}{q^2}-\frac{2s\theta}{q}-q,
 \qquad
 \displaystyle
 H_s=\frac{H_{1,2}}s
 =\frac{q^2p^2+qp-q}{s}-\frac{s}{q^2}-\frac{2\theta}{q}.
 \label{ex:d7-H}
\end{equation}
\autoref{reducedHamiltoniantheorem} gives the Hamiltonian $H_s=H_{1,2}/s$ in terms of the accessory coefficient $H_{1,2}$. Direct interpolation for the auxiliary matrix gives
\begin{equation}
 \mu=\frac{q^2}{s},\quad v=\frac qs,\qquad
 (A_s)_{1,2}(\lambda)=\frac{q\lambda}{s(\lambda-q)},\qquad
 (A_s)_{1,1}(\lambda)=-\frac{q^2p}{s(\lambda-q)}.
 \label{ex:d7-oper-A}
\end{equation}
Indeed, with $J=H_{1,2}/\lambda^2+(p+1)/\lambda$, the phase-coordinate Hamiltonian is $\mu J(q)-v(p+1)=H_{1,2}/s$. Thus the constant auxiliary term again cancels only after the accessory constraint has been used. The resulting canonical equations are
\begin{equation}  \label{ex:d7-flow}
 q_s=\frac{2q^2p+q}{s},\qquad
 p_s=-\frac1s\left(2qp^2+p+\frac{2s^2}{q^3}
                                      +\frac{2s\theta}{q^2}-1\right).
\end{equation}
Inverting the oper gauge transformation gives the geometric Lax pair
\begin{equation} \label{ex:d7-pair}
 \widetilde L(\lambda)=
 \begin{pmatrix}
 P_0/\lambda^2&(\lambda-q)/\lambda^2\\
 1+c_1/\lambda+c_2/\lambda^2&-P_0/\lambda^2
 \end{pmatrix},\qquad
 \widetilde A_s(\lambda)=\frac1s
 \begin{pmatrix}
 -P_0/\lambda&q/\lambda\\
 q-c_2/\lambda&P_0/\lambda
 \end{pmatrix} \,,
\end{equation}
where the additional coefficients introduced are given by 
\begin{equation}
 P_0=q^2p,\qquad
 c_2=\frac{P_0^2-s^2}{q},\qquad
 c_1=\frac{c_2-2s\theta}{q}.
 \label{ex:d7-coefficients}
\end{equation}
All coefficients in \eqref{ex:d7-pair} are thus explicit rational
functions of $(q,p,s,\theta)$. In particular,
\begin{equation}
 -\det\widetilde L(\lambda)
  =\frac{s^2}{\lambda^4}+\frac{2s\theta}{\lambda^3}
                  +\frac{c_1-q}{\lambda^2}+\frac1\lambda.
 \label{ex:d7-determinant}
\end{equation}
This identity fixes the semisimple leading eigenvalues $\pm s$ at
$0$ and their next coefficients $\pm\theta$, and gives the normalized
ramified leading term at infinity. Together with
$\widetilde L_{1,1}(q)=p$ and the normalized upper-right entry, it
determines \eqref{ex:d7-coefficients}.
\begin{proposition}
The compatibility equation for \eqref{ex:d7-pair} is equivalent to
\eqref{ex:d7-flow}.
\end{proposition}
The proof is a direct computation. By eliminating $p$ from the evolutions, we obtain 
\begin{equation}
 q_{ss}=\frac{q_s^2}{q}-\frac{q_s}{s}
                    +\frac{2q^2}{s^2}-\frac{4\theta}{s}-\frac4q.
 \label{ex:d7-q-equation}
\end{equation}
To obtain a standard degeneration equation of type $D_7$, we introduce $s=r^2$ and $q=r u(r)$ on a local branch. Since
\[
 q_s=\frac{u+ru_r}{2r},\qquad
 q_{ss}=\frac{ru_r+r^2u_{rr}-u}{4r^3},
\]
equation \eqref{ex:d7-q-equation} is equivalent to
\begin{equation}
 u_{rr}=\frac{u_r^2}{u}-\frac{u_r}{r}
              +\frac{8u^2-16\theta}{r}-\frac{16}{u}.
 \label{ex:d7-standard}
\end{equation}
Thus, in the convention $u_{rr}=u_r^2/u-u_r/r+(\alpha u^2+\beta)/r+\gamma u^3+\delta/u$,
the parameters are $(8,-16\theta,0,-16)$, the $D_7$ degeneration. 

\medskip

To compare our construction with that of \cite[Section~4.6]{AIF_2009__59_7_2611_0}, we need an additional birational transformation. Let $(Q,P,t,\Theta)$ denote, respectively, the position, momentum, time,
and parameter written $(q,p,t,\theta_\infty)$ in \cite{AIF_2009__59_7_2611_0}, and define
\begin{equation}
 t=2s,\quad \Theta=2\theta,\quad
 \eta=tQ^2+\Theta Q-2P,\quad \rho=\frac PQ-\frac{tQ}{2},\qquad
 q=\frac{t\eta}{2},\quad P_0=\frac t2+q\rho,\quad p=\frac{P_0}{q^2}.
 \label{ex:d7-birational}
\end{equation}
This is a birational transformation between open phase-space charts.
Its inverse is
\begin{equation}
 Q=\frac{q^2}{2s(\theta q-q^2p+s)},\qquad
 P=Q\left(\frac{q^2p-s}{q}+sQ\right),\qquad t=2s.
 \label{ex:d7-inverse}
\end{equation}
In particular, the comparison is made where the denominators in
\eqref{ex:d7-birational}--\eqref{ex:d7-inverse} do not vanish. The time-dependent canonical transformation is generated by
\begin{equation}
 \mathcal S_7(q,Q,t)
 =-\frac{t}{2q}+\frac\Theta2\log\frac{q}{tQ}
                          -\frac{q}{tQ}-\frac{tQ}{2}.
 \label{ex:d7-generating}
\end{equation}
Indeed,
\begin{align}
 \partial_q\mathcal S_7
   &=\frac{t}{2q^2}+\frac\Theta{2q}-\frac1{tQ}=p,\qquad
 -\partial_Q\mathcal S_7
    =\frac\Theta{2Q}-\frac{q}{tQ^2}+\frac t2=\frac P{Q^2}.
 \label{ex:d7-momenta}
\end{align}
The equalities on the right are precisely
\eqref{ex:d7-birational}. Thus, at fixed time,
$dp\wedge dq=dP\wedge dQ/Q^2$.
Since $ds=dt/2$, the old Hamiltonian for the time $t$ is $H_s/2$.
The identity of canonical one-forms is
\begin{equation}
 p\,dq-\frac{H_s}{2}\,dt
 =\frac P{Q^2}\,dQ
       -\left(\frac{H_s}{2}+\partial_t\mathcal S_7\right)dt
       +d\mathcal S_7.
 \label{ex:d7-one-form}
\end{equation}
In $\partial_t\mathcal S_7$, $q$ and $Q$ are held fixed. To compute the transformed Hamiltonian explicitly, first observe that
\[
 \frac{H_s}{2}
   =\frac{q^2p^2+qp-q}{t}-\frac{t}{4q^2}-\frac{\Theta} {2q},
 \qquad
 \partial_t\mathcal S_7
   =-\frac1{2q}-\frac\Theta{2t}+\frac{q}{t^2Q}-\frac Q2.
\]
Substituting $p=t/(2q^2)+\Theta/(2q)-1/(tQ)$ and collecting terms
gives
\begin{equation}
 \frac{H_s}{2}+\partial_t\mathcal S_7
 =\frac1t\left(\frac\Theta2-\frac{q}{tQ}\right)^2
                  -\frac qt-\frac Q2-\frac1{Qt}.
 \label{ex:d7-H-intermediate}
\end{equation}
Since $\Theta/2-q/(tQ)=P/Q-tQ/2$ and
$q/t=(tQ^2+\Theta Q-2P)/2$, this becomes
\begin{equation}
 \frac{H_s}{2}+\partial_t\mathcal S_7
   =\frac{P^2}{Q^2t}-\frac{tQ^2}{4}
                         -\frac{\Theta+1}{2}Q-\frac1{Qt}
   =-H_{\mathrm{III}(D_7)}^{\mathrm{lit}}.
 \label{ex:d7-lit-H-identity}
\end{equation}
The Hamiltonian $H_{\mathrm{III}(D_7)}^{\mathrm{lit}}$ in \eqref{ex:d7-lit-H-identity} is the one in \cite[Section~4.6, equation~(4.20)]{AIF_2009__59_7_2611_0}. Its negative occurs on the right of \eqref{ex:d7-lit-H-identity}. The convention in \cite[equation~(4.21)]{AIF_2009__59_7_2611_0} is
$Q_t=-Q^2\partial_P H_{\mathrm{III}(D_7)}^{\mathrm{lit}}$ and
$P_t=Q^2\partial_Q H_{\mathrm{III}(D_7)}^{\mathrm{lit}}$.
Consequently, the equations are
\begin{equation}
 Q_t=\frac{2P}{t},\qquad
 P_t=\frac{2P^2}{tQ}+\frac{tQ^3}{2}
                       +\frac{\Theta+1}{2}Q^2-\frac1t,
 \label{ex:d7-lit-flow}
\end{equation}
which agree with the system in \cite[equation~(4.18)]{AIF_2009__59_7_2611_0}. In particular, the term
$+1$ in $\Theta+1$ is supplied by the time-dependent transformation.

\medskip

In the reference, the ramified pole is at $z=0$ and the unramified
irregular pole is at $z=\infty$. Hence a comparison requires the
spectral inversion $z=1/\lambda$. Write its operator pair as
$(\partial_z+C)\Phi=0$, $(\partial_t+B)\Phi=0$, where
\begin{align}
 C(z)&=\frac{C_0}{z^2}+\frac{C_1}{z}+C_2,\nonumber\\
 C_0&=\begin{pmatrix}-\eta/2&\eta^2/(4Q)\\-Q&\eta/2\end{pmatrix},\qquad
 C_1=\begin{pmatrix}\Theta/2&b\\1&-\Theta/2\end{pmatrix},\qquad
 C_2=\begin{pmatrix}t/2&0\\0&-t/2\end{pmatrix},\label{ex:d7-lit-C}\\
 b&=\frac{t^2Q^4-\Theta^2Q^2-4PtQ^2-4Q+4P^2}{4Q^2},\nonumber\\
 B(z)&=\begin{pmatrix}
 z/2+Q/2+\Theta/(2t)&b/t\\
 1/t&-z/2-Q/2-\Theta/(2t)
 \end{pmatrix}.
 \label{ex:d7-lit-B}
\end{align}
These are the matrices of Section~4.6 of \cite{AIF_2009__59_7_2611_0} in the comparison notation.
The following gauge is independent of the spectral variable.
\begin{equation}
 R=Q^{-1/2}
 \begin{pmatrix}-Q&\eta/2\\-\rho Q&1+\rho\eta/2\end{pmatrix},\qquad
 \widetilde\Psi(\lambda,s)=R(t)\Phi(1/\lambda,t),\qquad t=2s.
 \label{ex:d7-gauge}
\end{equation}
It has determinant $-1$. In particular, its inverse exists on the
comparison chart. The factor $Q^{-1/2}$ makes its determinant constant
and is necessary for a trace-free time matrix. We verify the spatial transformation explicitly. Put
$R_0=Q^{1/2}R$ and $N=\left(\begin{smallmatrix}0&0\\1&0\end{smallmatrix}\right)$.
Since
\[
 R_0^{-1}=\begin{pmatrix}
 -(1+\rho\eta/2)/Q&\eta/(2Q)\\-\rho&1
 \end{pmatrix},
\]
ordinary matrix multiplication, with \eqref{ex:d7-birational}, gives
\begin{equation}
 R_0C_0R_0^{-1}=N,\qquad
 R_0C_1R_0^{-1}=\begin{pmatrix}0&1\\c_1&0\end{pmatrix},\qquad
 R_0C_2R_0^{-1}=\begin{pmatrix}P_0&-q\\c_2&-P_0\end{pmatrix}.
 \label{ex:d7-gauge-coefficients}
\end{equation}
The coefficient identities needed here are
\begin{equation}
 c_2=t\rho+q\rho^2,\qquad
 c_1=\rho^2+\frac{2\rho-\Theta}{\eta}=\rho^2-\frac1Q,\qquad
 b=\rho^2-\frac{\Theta^2}{4}-\frac1Q,
 \label{ex:d7-gauge-simplifications}
\end{equation}
which follow respectively from $q=t\eta/2$, $P_0=t/2+q\rho$,
and $P=Q(\rho+tQ/2)$. Thus
\begin{equation}
 \widetilde L(\lambda)
 =R\left(C_0+\frac{C_1}{\lambda}+\frac{C_2}{\lambda^2}\right)R^{-1},
 \label{ex:d7-spatial-gauge}
\end{equation}
exactly as required: the minus sign in the reference's differential
operator cancels the minus sign from $\partial_\lambda(1/\lambda)$. With $t=2s$, the same gauge gives the time matrix in \eqref{ex:d7-pair} when $R$ is differentiated along the flow.

\subsection{Degenerate Painlev\'e V}\label{DegPV}

As in the previous example, we have $r_\infty=2$, $m=0$, $d=2$, and thus $g=m+d-1=1$. The main difference is that the finite poles are two simple poles with $r_1=r_2=1$. We fix $\check t_{\infty,1}=2$ and $Y_1=0$. The essential time is denoted $T=Y_2$ and the fixed exponents are $\theta_{1,0}, \theta_{2,0}$. For this example write $\theta_0=\theta_{1,0}$ and $\theta_1=\theta_{2,0}$. The finite poles are $0,T$, with $T\ne0$, and $\check q\notin\{0,T\}$. Then \eqref{reducedoperentries} gives
\begin{align}
 \check L_{2,2}(\zeta)&=\frac1{\zeta-\check q}
                         -\frac1\zeta-\frac1{\zeta-T},\nonumber\\
 \check L_{2,1}(\zeta)&=\frac{\theta_0^2}{\zeta^2}
       +\frac{\theta_1^2}{(\zeta-T)^2}
       +\frac{\check H_{1,1}}\zeta
       +\frac{\check H_{2,1}}{\zeta-T}
       -\frac{\check p}{\zeta-\check q}.
 \label{ex:dpv-oper}
\end{align}
The accessory equations of \eqref{accesorycalculation} specialize to
\begin{align}
 \check H_{1,1}+\check H_{2,1}&=\check p+1,\nonumber\\
 \frac{\check H_{1,1}}{\check q}
       +\frac{\check H_{2,1}}{\check q-T}
 &=\check p^2+\left(\frac1{\check q}
                         +\frac1{\check q-T}\right)\check p
       -\frac{\theta_0^2}{\check q^2}
       -\frac{\theta_1^2}{(\check q-T)^2}.
 \label{ex:dpv-accessory-equations}
\end{align}
Eliminating $\check H_{1,1}$ yields
\begin{equation}
 \displaystyle
 H_T=\check H_{2,1}
 =\frac1T\left[
 \check q(\check q-T)\check p^2+\check q\check p-(\check q-T)
 -\theta_0^2\frac{\check q-T}{\check q}
 -\theta_1^2\frac{\check q}{\check q-T}\right].
 \label{ex:dpv-H}
\end{equation}
The other accessory coefficient is $\check H_{1,1}=\check p+1-H_T$.
The equality $H_T=\check H_{2,1}$ is precisely the moving-pole
Hamiltonian formula of \autoref{reducedHamiltoniantheorem}. For completeness, the interpolation conditions for $\partial_T$ are
$(\check A_T)_{1,2}(0)=0$ and $(\check A_T)_{1,2}(T)=-1$.
Writing $(\check A_T)_{1,2}=v+\mu/(\zeta-\check q)$ gives
\begin{equation}
 \mu=\frac{\check q(\check q-T)}T,\qquad
 v=\frac{\check q-T}T,\qquad
 (\check A_T)_{1,2}=\frac{(\check q-T)\zeta}{T(\zeta-\check q)},\qquad
 (\check A_T)_{1,1}=-\frac{\check q(\check q-T)\check p}{T(\zeta-\check q)}.
 \label{ex:dpv-oper-A}
\end{equation}
In the phase-coordinate formula, the Hamiltonian is
$\mu\check J(\check q)-v(\check p+1)$, where
$\check J=\check H_{1,1}/\zeta+\check H_{2,1}/(\zeta-T)$.
Indeed, this equals
\[
 \frac{(\check q-T)\check H_{1,1}+\check q\check H_{2,1}
       -(\check q-T)(\check H_{1,1}+\check H_{2,1})}{T}
 =\check H_{2,1}.
\]
This verifies directly the cancellation of the constant auxiliary
coefficient in the accessory form of the reduced Hamiltonian. Differentiating \eqref{ex:dpv-H} gives the evolution
\begin{align}
 \check q_T&=\frac{2\check q(\check q-T)\check p+\check q}{T}, \qquad
 \check p_T=-\frac{(2\check q-T)\check p^2+\check p-1}{T}
                 +\frac{\theta_0^2}{\check q^2}
                 -\frac{\theta_1^2}{(\check q-T)^2}.
 \label{ex:dpv-normalized-flow}
\end{align}

Define the two explicitly determined coefficients
\[
 \check c_0=\frac{T^2\theta_0^2-\check q^2(\check q-T)^2\check p^2}{T\check q},
 \qquad
 \check c_T=\frac{\check q^2(\check q-T)^2\check p^2-T^2\theta_1^2}
                    {T(\check q-T)}.
\]
The trace-free reduced pair is
\begin{align}
 \check{\widetilde L}(\zeta)
 &=\begin{pmatrix}
 \dfrac{\check q(\check q-T)\check p}{\zeta(\zeta-T)}
   &\dfrac{\zeta-\check q}{\zeta(\zeta-T)}\\[2mm]
 1+\dfrac{\check c_0}{\zeta}+\dfrac{\check c_T}{\zeta-T}
   &-\dfrac{\check q(\check q-T)\check p}{\zeta(\zeta-T)}
 \end{pmatrix},\label{ex:dpv-normalized-L}\\
 \check{\widetilde A}_T(\zeta)
 &=\begin{pmatrix}
 -\dfrac{\check q(\check q-T)\check p}{T(\zeta-T)}
   &\dfrac{\check q-T}{T(\zeta-T)}\\[2mm]
 \dfrac{\check q-T}{T}-\dfrac{\check c_T}{\zeta-T}
   &\dfrac{\check q(\check q-T)\check p}{T(\zeta-T)}
 \end{pmatrix}.
 \label{ex:dpv-normalized-A}
\end{align}
We obtain the Lax matrix by inverting the oper gauge transformation. For a direct compatibility check and comparison with the literature, put
\begin{equation}
 x=T,\qquad \zeta=x\lambda,\qquad
 \check q=xq,\qquad \check p=p/x.
 \label{ex:dpv-fixed-chart}
\end{equation}
The canonical one-form transforms as
\[
 \check p\,d\check q-H_T\,dT
   =p\,dq-\left(H_T-\frac{qp}{x}\right)dx.
\]
Consequently, the fixed-pole Hamiltonian is
\begin{equation}
 K_x=\frac{q(q-1)p^2-\theta_0^2(q-1)/q
                          -\theta_1^2q/(q-1)}{x}-(q-1).
 \label{ex:dpv-fixed-H}
\end{equation}
The subtraction of $qp/x$ is essential. At the matrix level the chain
rule at fixed $\lambda$ gives
\begin{equation}
 \widetilde L(\lambda)=x\check{\widetilde L}(x\lambda),\qquad
 \widetilde A_x(\lambda)
   =\check{\widetilde A}_T(x\lambda)
                  +\frac{\lambda}{x}\widetilde L(\lambda).
 \label{ex:dpv-spectral-correction}
\end{equation}
Set $P=q(q-1)p$, the momentum used for comparison below, and write
\[
 c_0=\frac{\theta_0^2-P^2}{q},\qquad
 c_1=\frac{P^2-\theta_1^2}{q-1},\qquad
 \kappa=q-1+\frac1x\left(
 \frac{P^2}{q(q-1)}+\frac{\theta_0^2}{q}-\frac{\theta_1^2}{q-1}\right).
\]
Then \eqref{ex:dpv-spectral-correction} becomes
\begin{equation}
 \widetilde L(\lambda)=
 \begin{pmatrix}
 \dfrac{P}{\lambda(\lambda-1)}&\dfrac{\lambda-q}{\lambda(\lambda-1)}\\[2mm]
 x+\dfrac{c_0}{\lambda}+\dfrac{c_1}{\lambda-1}
            &-\dfrac{P}{\lambda(\lambda-1)}
 \end{pmatrix},\qquad
 \widetilde A_x(\lambda)=
 \begin{pmatrix}0&1/x\\ \lambda+\kappa&0\end{pmatrix}.
 \label{ex:dpv-fixed-pair}
\end{equation}
 
\begin{proposition}
The compatibility equation for \eqref{ex:dpv-fixed-pair} is equivalent
to the Hamilton equations of \eqref{ex:dpv-fixed-H}. Hence
\eqref{ex:dpv-normalized-L} and \eqref{ex:dpv-normalized-A} form a Lax pair
for \eqref{ex:dpv-normalized-flow}.
\end{proposition}
The proof of the above proposition is a direct computation of the compatibility equation. Eliminating $p$ from the evolution equations gives 
\begin{equation}
 q_{xx}=\frac{2q-1}{2q(q-1)}q_x^2-\frac{q_x}{x}
  +\frac{2\theta_0^2(q-1)}{qx^2}
  -\frac{2\theta_1^2q}{(q-1)x^2}+\frac{2q(q-1)}{x}.
 \label{ex:dpv-q-equation}
\end{equation}
With $y=q/(q-1)$, the identities
$y_x=-q_x/(q-1)^2$ and
$y_{xx}=2q_x^2/(q-1)^3-q_{xx}/(q-1)^2$ yield
\begin{equation}
 y_{xx}=\left(\frac1{2y}+\frac1{y-1}\right)y_x^2-\frac{y_x}{x}
 +\frac{(y-1)^2}{x^2}
           \left(2\theta_1^2y-\frac{2\theta_0^2}{y}\right)
 -\frac{2y}{x}.
 \label{ex:dpv-standard}
\end{equation}
In the convention with final terms
$\gamma y/x+\delta y(y+1)/(y-1)$, this is $P_{\mathrm V}$ with
\begin{equation}
 (\alpha,\beta,\gamma,\delta)
       =(2\theta_1^2,-2\theta_0^2,-2,0).
 \label{ex:dpv-parameters}
\end{equation}
In particular, $\gamma\ne0$ and $\delta=0$: this is the degenerate
$P_{\mathrm V}$ family, identified with type $D_6$ in Section 4.4 of \cite{AIF_2009__59_7_2611_0}. To compare the two formulations, we use the variables and parameters
\begin{equation}
 x=t^2,\qquad P=q(q-1)p,\qquad
 \Theta_0=2\theta_0,\quad\Theta_1=2\theta_1.
 \label{ex:dpv-literature-map}
\end{equation}
Van der Put and Saito use the operator convention
$(\partial_\lambda+C)\Phi=0$, $(\partial_t+B)\Phi=0$.
Put $\mathcal J=\left(\begin{smallmatrix}0&1\\-1&0\end{smallmatrix}\right)$
and $\Phi=\mathcal J\widetilde\Psi$. Since
$\mathcal J M\mathcal J^{-1}=-M^{\mathsf T}$ for every trace-free $2\times2$ matrix,
the required matrices are exactly
\begin{equation}
 C=\widetilde L^{\mathsf T}\big|_{x=t^2},\qquad
 B=(2t\widetilde A_x)^{\mathsf T}\big|_{x=t^2}.
 \label{ex:dpv-transpose}
\end{equation}
Explicitly,
\begin{align}
 C&=\frac1\lambda
  \begin{pmatrix}-P&(\theta_0^2-P^2)/q\\q&P\end{pmatrix}
 +\frac1{\lambda-1}
  \begin{pmatrix}P&(P^2-\theta_1^2)/(q-1)\\1-q&-P\end{pmatrix}
 +\begin{pmatrix}0&t^2\\0&0\end{pmatrix},\label{ex:dpv-lit-C}\\
 B&=\begin{pmatrix}
 0&\displaystyle 2t(\lambda+q-1)+\frac2t\left(
   \frac{P^2}{q(q-1)}+\frac{\theta_0^2}{q}-\frac{\theta_1^2}{q-1}\right)\\[2mm]
 2/t&0
 \end{pmatrix}.
 \label{ex:dpv-lit-B}
\end{align}
These coincide entry by entry with the pair in
\cite[Section~4.4, equation~(4.6) and the displayed matrices $B_0,B_1$]{AIF_2009__59_7_2611_0},
after replacing the reference's $(p,\theta_0,\theta_1)$ by
$(P,\Theta_0,\Theta_1)$. The momentum change gives the following expression for $dp\wedge dq$
\[
 dp\wedge dq=\frac{dP\wedge dq}{q(q-1)}.
\]
In these variables
\begin{equation}
 H_{\mathrm{dV}}^{\mathrm{lit}}
 =-\frac{2P^2}{tq(q-1)}-\frac{2\theta_0^2}{tq}
            +\frac{2\theta_1^2}{t(q-1)}+2tq,
 \label{ex:dpv-lit-H}
\end{equation}
with $q_t=-q(q-1)\partial_P H_{\mathrm{dV}}^{\mathrm{lit}}$ and
$P_t=q(q-1)\partial_q H_{\mathrm{dV}}^{\mathrm{lit}}$.
Direct substitution into \eqref{ex:dpv-fixed-H} gives
\begin{equation}
 2tK_x\big|_{x=t^2,\ p=P/(q(q-1))}
 =-H_{\mathrm{dV}}^{\mathrm{lit}}
                  -\frac{2(\theta_0^2+\theta_1^2)}t+2t.
 \label{ex:dpv-lit-H-identity}
\end{equation}
The final two terms depend only on $t$. The minus sign is accounted
for by the reference's Hamiltonian convention. This establishes
agreement of the symplectic structure and Hamiltonian flow, in
addition to agreement of both Lax matrices.

\subsection{The folded Flaschka--Newell Painlev\'e II}\label{FNPII}

The original Flaschka--Newell representation of Painlev\'e II \cite{Flaschka1980} is unramified. Its symmetry allows the Lax pair to descend to the quotient, as explained in \cite{FIKN2006}. Recently, this same symmetry has been used to identify the Lax pair as an invariant locus of the Painlev\'e IV hierarchy \cite{alameddine2026symmetryreductionpainleveiv}, and the folding operation (different than the symmetry reduction) has been defined in \cite{alameddine2026foldingbesselcliffordsystemequivariant}. This Lax representation is sometimes called degenerate Painlev\'e IV because its pole orders coincide with those of the Painlev\'e IV pair, although the leading coefficient at infinity is nilpotent in the folded system and semisimple in the standard Painlev\'e IV system. We recover the folded pair, which still represents Painlev\'e II, and resolve the ambiguity in its normalization. Let us start with a review of the folding. Let $W=W(T)$ satisfy
\begin{equation}
 W_{TT}=2W^3+TW+\alpha,
 \qquad Z=W_T+W^2+T/2.
 \label{fn:PII}
\end{equation}
We use the following normalization of the Flaschka--Newell pair:
\begin{align}
 \partial_\xi\Phi_{\mathrm{FN}}&=L^{\mathrm{FN}}\Phi_{\mathrm{FN}}, \qquad \qquad
  \partial_T\Phi_{\mathrm{FN}}=A^{\mathrm{FN}}\Phi_{\mathrm{FN}},\nonumber\\
 L^{\mathrm{FN}}&=
 \begin{pmatrix}
 -i(4\xi^2+2W^2+T)&4\xi W+2iW_T-\alpha/\xi\\
 4\xi W-2iW_T-\alpha/\xi&i(4\xi^2+2W^2+T)
 \end{pmatrix}, \qquad
  A^{\mathrm{FN}}=\begin{pmatrix}-i\xi&W\\W&i\xi\end{pmatrix}.
 \label{fn:original-A}
\end{align}
Compatibility is equivalent to \eqref{fn:PII}. This is the classical Flaschka--Newell system \cite{Flaschka1980}. For the normalization of Miller--Sheng, see \cite[Section~2.1]{MillerSheng2017}. With the Pauli matrix $\sigma_1$, the symmetry reads
\begin{equation}
 L^{\mathrm{FN}}(-\xi,T)
       =-\sigma_1L^{\mathrm{FN}}(\xi,T)\sigma_1,\qquad
 A^{\mathrm{FN}}(-\xi,T)
       =\sigma_1A^{\mathrm{FN}}(\xi,T)\sigma_1.
 \label{fn:parity}
\end{equation}
Thus the connection is equivariant under the involution in the sense of \cite{alameddine2026foldingbesselcliffordsystemequivariant}. The symmetry is a statement about its coefficient
matrices: a fundamental solution may also transform by a constant matrix on the right. Now we fix $c^3=-2$ and define
\begin{equation}
 T=ct,\qquad k=-ic\xi,\qquad w=cW,\qquad q=-Z/c,
 \qquad \theta=-\alpha-\frac12.
 \label{fn:scaling}
\end{equation}
Since $Z_T=2WZ+\alpha+1/2$, equations \eqref{fn:PII} imply
\begin{equation}
 q_t=2qw+\theta,\qquad w_t=-w^2+2q+t.
 \label{fn:qw-flow}
\end{equation}
Comparison with our construction fixes the finite exponent by
$\theta=2\theta_{1,0}$. To perform the folding, we diagonalize the symmetry. Set
\[
 S=\frac1{\sqrt2}\begin{pmatrix}1&1\\1&-1\end{pmatrix},\qquad
 \widehat\Phi(k,t)=S\Phi_{\mathrm{FN}}(ik/c,ct).
\]
Then $S^{-1}=S$ and $S\sigma_1S=\sigma_3=\operatorname{diag}(1,-1)$. The transformed pair is
\begin{equation}
 \widehat L(k,t)=
 \begin{pmatrix}
 2kw+\dfrac{\theta+1/2}{k}&2k^2-2q\\[1mm]
 2k^2+2q+2t-2w^2&-2kw-\dfrac{\theta+1/2}{k}
 \end{pmatrix},\qquad
 \widehat A_t(k,t)=\begin{pmatrix}w&k\\k&-w\end{pmatrix}.
 \label{fn:diagonalized-pair}
\end{equation}
Indeed, $\widehat L=(i/c)SL^{\mathrm{FN}}S$ and
$\widehat A_t=cSA^{\mathrm{FN}}S$, with \eqref{fn:scaling} substituted. The symmetry becomes
\begin{equation}
 \widehat L(-k)=-\sigma_3\widehat L(k)\sigma_3,\qquad
 \widehat A_t(-k)=\sigma_3\widehat A_t(k)\sigma_3.
 \label{fn:diagonal-parity}
\end{equation}
The following lemma describes the folding.

\begin{lemma}[Explicit symmetry descent]
\label{fn:prop-descent}
Set $\lambda=k^2$ and
\begin{equation}
 \widetilde\Psi(\lambda,t)
   =k^{-1/2}\begin{pmatrix}1&0\\w&k\end{pmatrix}
                 S\Phi_{\mathrm{FN}}(ik/c,ct).
 \label{fn:total-gauge}
\end{equation}
On a local branch of $k=\sqrt\lambda$, this wave matrix satisfies
a pair with rational, trace-free coefficient matrices
\begin{equation}
 \widetilde L(\lambda,t)=
 \begin{pmatrix}
 \dfrac{qp}{\lambda}&1-\dfrac q\lambda\\[2mm]
 \lambda+q+t+\dfrac{q^2p^2-\theta^2/4}{q\lambda}
             &-\dfrac{qp}{\lambda}
 \end{pmatrix},\qquad
 \widetilde A_t(\lambda,t)=
 \begin{pmatrix}0&1\\\lambda+2q+t&0\end{pmatrix},
 \label{fn:quotient-pair}
\end{equation}
where 
\begin{equation}
 p=w+\frac{\theta}{2q}.
 \label{fn:p-shift}
\end{equation}
The finite residue eigenvalues are $\pm\theta/2$. The Katz invariant in the folded system is $3/2$.
\end{lemma}

\begin{proof}
    Apply the gauge transformation in \eqref{fn:total-gauge} and use $\lambda=k^2$, as in \cite{alameddine2026foldingbesselcliffordsystemequivariant}. After these transformations, the formal exponential has leading terms $\exp(\pm\frac23\lambda^{3/2})$. Thus the Katz invariant is $3/2$.
\end{proof}
In \eqref{fn:total-gauge}, let $G$ denote the factor multiplying $\Phi_{\mathrm{FN}}$, including $k^{-1/2}$ and $S$. The term $(\partial_\lambda G)G^{-1}$ shifts the formal monodromy exponents on the quotient. The quotient connection has $r_\infty=3$, one finite pole with $r_1=1$, and hence $
 m=1,\, \, d=1,\,\, g=m+d-1=1$. In the fixed-pole coordinate of \eqref{fn:quotient-pair}, its parameters are
\begin{equation}
 t_{\infty,3}=2,\qquad t_{\infty,1}=t,\qquad X_1=0,
 \qquad \theta_{1,0}=\theta/2.
 \label{fn:fixed-section}
\end{equation}
To reach the normalization that we chose, define
\begin{equation}
 \zeta=\lambda+t,\qquad Y_1=t,\qquad
 \check q=q+t,\qquad\check p=p.
 \label{fn:translation}
\end{equation}
Then $\check t_{\infty,3}=2$ and $\check t_{\infty,1}=0$.
There are no remaining infinity times when $m=1$, so the single
essential time is the position $Y_1=t$. More generally, before fixing
the section, it is
\[
 Y_1=aX_1+b,\qquad
 a=(t_{\infty,3}/2)^{2/3},\qquad b=t_{\infty,1}a^{-1/2}.
\]
Thus this example realizes precisely the $m=1$ reduction. Its
five-dimensional deformation base loses two scalar directions and
two affine directions, leaving one time and one Darboux pair.  The chain rule gives
\begin{equation}
 \check{\widetilde L}(\zeta)=\widetilde L(\zeta-t),\qquad
 \check{\widetilde A}_t(\zeta)
       =\widetilde A_t(\zeta-t)-\widetilde L(\zeta-t).
 \label{fn:normalized-gauge}
\end{equation}
In normalized coordinates these matrices are explicitly
\begin{align}
 \check{\widetilde L}(\zeta)
 &=\begin{pmatrix}
 \dfrac{(\check q-t)\check p}{\zeta-t}&\dfrac{\zeta-\check q}{\zeta-t}\\[2mm]
 \zeta+\check q-t+\dfrac{(\check q-t)^2\check p^2-\theta^2/4}{(\check q-t)(\zeta-t)}
          &-\dfrac{(\check q-t)\check p}{\zeta-t}
 \end{pmatrix},\label{fn:normalized-L}\\
 \check{\widetilde A}_t(\zeta)
 &=\begin{pmatrix}
 -\dfrac{(\check q-t)\check p}{\zeta-t}&\dfrac{\check q-t}{\zeta-t}\\[2mm]
 \check q-t-\dfrac{(\check q-t)^2\check p^2-\theta^2/4}{(\check q-t)(\zeta-t)}
          &\dfrac{(\check q-t)\check p}{\zeta-t}
 \end{pmatrix}.
 \label{fn:normalized-A}
\end{align}
We now derive the same pair from the oper construction, independently of the symmetry, the entries are
\begin{align}
 \check L_{2,2}(\zeta)
   &=\frac1{\zeta-\check q}-\frac1{\zeta-t},\qquad
 \check L_{2,1}(\zeta)
   =\zeta+\frac{\theta^2}{4(\zeta-t)^2}
          +\frac{\check H_{1,1}}{\zeta-t}
          -\frac{\check p}{\zeta-\check q}.
 \label{fn:normalized-oper}
\end{align}
The apparent-singularity relation is
\[
 \frac{\check H_{1,1}}{\check q-t}
 =\check p^2+\frac{\check p}{\check q-t}
                -\check q-\frac{\theta^2}{4(\check q-t)^2}.
\]
It uniquely determines the accessory coefficient, and the reduced
moving-pole Hamiltonian is
\begin{equation}
 H_{Y_1}=\check H_{1,1}
   =(\check q-t)\check p^2+\check p-\check q(\check q-t)
                  -\frac{\theta^2}{4(\check q-t)}.
 \label{fn:normalized-H}
\end{equation}
The auxiliary entry has no polynomial part and must take the value $-1$ at $\zeta=t$. Its unique form is therefore
\begin{equation}
 (\check A_t)_{1,2}=\frac{\check q-t}{\zeta-\check q},\qquad
 (\check A_t)_{1,1}=-\frac{(\check q-t)\check p}{\zeta-\check q}.
 \label{fn:normalized-oper-A}
\end{equation}
The Hamilton equations of \eqref{fn:normalized-H} read
\begin{equation}
 \check q_t=2(\check q-t)\check p+1,\qquad
 \check p_t=-\check p^2+2\check q-t
                         -\frac{\theta^2}{4(\check q-t)^2}.
 \label{fn:normalized-flow}
\end{equation}
In the fixed-pole chart \eqref{fn:translation}, the canonical one-form becomes
\[
 \check p\,d\check q-H_{Y_1}\,dt
       =p\,dq-(H_{Y_1}-p)\,dt.
\]
Consequently
\begin{equation} 
K_t=H_{Y_1}-p =qp^2-q^2-tq-\frac{\theta^2}{4q}.
 \label{fn:fixed-H}
\end{equation}
Writing $H_{1,1}=H_{Y_1}$ in this chart, the oper entries and auxiliary
first row are
\begin{align}
 L_{2,2}(\lambda)&=\frac1{\lambda-q}-\frac1\lambda,\nonumber\\
 L_{2,1}(\lambda)&=\lambda+t+\frac{\theta^2}{4\lambda^2}
          +\frac{H_{1,1}}\lambda-\frac p{\lambda-q},
 &H_{1,1}&=qp^2+p-q^2-tq-\frac{\theta^2}{4q},\label{fn:fixed-oper}\\
 (A_t)_{1,2}(\lambda)&=\frac\lambda{\lambda-q},
 &(A_t)_{1,1}(\lambda)&=-\frac{qp}{\lambda-q}.
 \label{fn:fixed-oper-A}
\end{align}
The $1$ added to the normalized upper-right auxiliary entry is the
upper-right entry of $L$: at fixed $\lambda$, $A_t=\check A_t+\check L$.
The remaining entries are explicitly specified by
\begin{equation}
 (A_t)_{2,1}=\partial_\lambda(A_t)_{1,1}+(A_t)_{1,2}L_{2,1},\qquad
 (A_t)_{2,2}=\partial_\lambda(A_t)_{1,2}
                     +(A_t)_{1,1}+(A_t)_{1,2}L_{2,2}.
 \label{fn:oper-second-row}
\end{equation}
One can easily verify this using the oper gauge. We then have the following.
\begin{proposition}
\label{fn:prop-hamiltonian}
The compatibility equation for \eqref{fn:quotient-pair} is equivalent
to the canonical equations of \eqref{fn:fixed-H}:
\begin{equation}
 q_t=2qp,\qquad
 p_t=-p^2+2q+t-\frac{\theta^2}{4q^2}.
 \label{fn:canonical-flow}
\end{equation}
On $q\ne0$, these equations are canonically equivalent, after the
constant time rescaling $T=ct$, to the polynomial Painlev\'e II
Hamiltonian
\begin{equation}
 H_{\mathrm{II}}(W,Z;T)
   =\frac12Z^2-\left(W^2+\frac T2\right)Z
                        -\left(\alpha+\frac12\right)W,
 \qquad \alpha=-\theta-\frac12.
 \label{fn:polynomial-H}
\end{equation}
\end{proposition}
\begin{proof}
    Direct substitution gives the result. 
\end{proof}
This proves our claim and gives new matrices in various gauges for the Painlev\'e II equation in the reformulation of Flaschka--Newell. 

\begin{remark}[Resonance under folding]\label{fn:resonance}
The residue eigenvalues at the origin are $\pm\alpha$ in the
original Flaschka--Newell system \eqref{fn:original-A} and
$\pm\theta/2$ in the folded system \eqref{fn:quotient-pair},
where $\theta=-\alpha-\frac12$. Consequently, the nonresonance
assumption of \autoref{prop:local-formal-diagonalization} for
the folded system reads $\theta\notin\mathbb Z\Longleftrightarrow\alpha\notin\frac12+\mathbb Z$.
In particular, for $\alpha\in\mathbb Z\setminus\{0\}$, the
original system is resonant at the origin, whereas the folded
system is nonresonant. Pulling back a local basis of
the latter by $\lambda=k^2$ and inverting \eqref{fn:total-gauge}
gives columns of the form $k^{1/2\pm\theta}$ times meromorphic
vectors. Since both exponents are integers, the original system
admits a local meromorphic fundamental matrix without logarithmic
terms. For $\alpha=0$, the origin is an ordinary point of the
original system. Conversely, for $\alpha\in\frac12+\mathbb Z$, the folded system
is resonant at the origin. Although the explicit folding and
the Hamiltonian identities of \autoref{fn:prop-hamiltonian}
remain valid on $q\neq0$, the local formal classification at
$\lambda=0$ requires a separate analysis. In particular, when
$\alpha=-\frac12$, the residue is nonzero and nilpotent, so
that logarithmic terms are unavoidable.
\end{remark}

\subsection{Higher members of the hierarchies: the ramified Garnier system of type
\texorpdfstring{$\frac52+2$}{5/2+2}}
\label{g252:section}

Higher members of the hierarchies correspond to $g\geq2$. There are $g$ isomonodromic times and $g$ Hamiltonians governing the evolution of the $g$ pairs $(q_i,p_i)$. When the other coordinates can be eliminated along a given flow, one can describe the dynamics by a single scalar equation of order $2g$. Here we consider the second member of the degenerate Painlev\'e III hierarchy of type $D_7$. This example also illustrates how the construction applies to different divisors. The support of the divisor is unchanged, and the multiplicity at infinity increases from two to three. We follow the convention of \cite{marchal2024hamiltonianrepresentationisomonodromicdeformations,MarchalP1Hierarchy}\footnote{Under a different convention for Painlev\'e hierarchies \cite{Boalch2012}, one fixes the divisor and varies the rank of the system.}. We specialize the general construction to
\[
 r_\infty=3,\qquad n=1,\qquad r_1=2.
\]
Thus \(m=r_\infty-2=1\), \(d=r_1=2\), and \(g=m+d-1=2\). After removing the scalar connection, we fix
\[
 \check t_{\infty,3}=2,\qquad \check t_{\infty,1}=0,
 \qquad W(\zeta)=\zeta,
 \qquad \check\theta_{1,1}=\tau_{1,1}\ne0,
 \qquad \check\theta_{1,0}=\theta_{1,0}.
\]
Thus $Y_1$ and $\tau_{1,1}$ are the essential times, while $\theta_{1,0}$ is fixed.
The finite formal data are $(\tau_{1,1},\theta_{1,0})$ and their opposites.
Since the leading eigenvalues at the finite irregular pole are distinct,
no nonresonance condition on $\theta_{1,0}$ is required. The Katz invariants are $1$ at $Y_1$ and $3/2$ at infinity, giving the
singularity pattern $\frac52+2$. The fixed functions and polynomials of \autoref{red:ham-transform} specialize to
\begin{equation}
\begin{aligned}
 \check B(\zeta)&=-\frac{2}{\zeta-Y_1},&
 \check F(\zeta)&=\zeta+\frac{\tau_{1,1}^2}{(\zeta-Y_1)^4}
                  +\frac{2\tau_{1,1}\theta_{1,0}}{(\zeta-Y_1)^3}, \\
 \check Q(\zeta)&=(\zeta-\check q_1)(\zeta-\check q_2),&
 \check D(\zeta)&=(\zeta-Y_1)^2.
\end{aligned}
\label{eq:gtwo-fixed}
\end{equation}
There are no polynomial accessory coefficients because $m=1$. Consequently,
\begin{equation}
\begin{aligned}
 \check J(\zeta)&=\frac{\check H_{1,1}}{\zeta-Y_1}
                       +\frac{\check H_{1,2}}{(\zeta-Y_1)^2},\\
 \check L_{2,1}(\zeta)&=\check F(\zeta)+\check J(\zeta)
                    -\sum_{i=1}^2\frac{\check p_i}{\zeta-\check q_i}, \qquad
 \check L_{2,2}(\zeta)=\check B(\zeta)
                    +\sum_{i=1}^2\frac{1}{\zeta-\check q_i}.
\end{aligned}
\label{eq:gtwo-oper}
\end{equation}
For $\{i,j\}=\{1,2\}$, the apparent-singularity conditions read
\begin{equation}
\begin{aligned}
 \check R_i&=\check p_i^2+\frac{2\check p_i}{\check q_i-Y_1}
             -\check F(\check q_i)
             +\frac{\check p_j-\check p_i}{\check q_i-\check q_j},\\
 (\check q_i-Y_1)\check H_{1,1}+\check H_{1,2}
      &=(\check q_i-Y_1)^2\check R_i.
\end{aligned}
\label{eq:gtwo-interpolation}
\end{equation}
The determinant of this two-by-two system is $\check q_1-\check q_2$.
It follows that
\begin{equation}
\begin{aligned}
 \check H_{1,1}
 &=\frac{(\check q_1-Y_1)^2\check R_1
            -(\check q_2-Y_1)^2\check R_2}{\check q_1-\check q_2},\\
 \check H_{1,2}
 &=\frac{(\check q_1-Y_1)(\check q_2-Y_1)}{\check q_1-\check q_2}
       \bigl((\check q_2-Y_1)\check R_2-(\check q_1-Y_1)\check R_1\bigr).
\end{aligned}
\label{eq:gtwo-accessory}
\end{equation}
These are exactly the two Laurent coefficients supplied by the general
interpolation formula. In particular, they are uniquely determined; the additional constraint for $m=0$ does not occur. \autoref{reducedHamiltoniantheorem} gives
\begin{equation}
 H_{Y_1}=\check H_{1,1},\qquad
 H_{\tau_{1,1}}=\frac{\check H_{1,2}}{\tau_{1,1}}.
 \label{eq:gtwo-hamiltonians}
\end{equation}
Using \eqref{eq:gtwo-interpolation} to collect the terms linear in the
momenta gives the following explicit expressions, involving only the
functions already defined in \eqref{eq:gtwo-fixed}:
\begin{equation}
\begin{aligned}
 H_{Y_1}
 &=\sum_{i=1}^2\frac{\check D(\check q_i)}{\check Q'(\check q_i)}
             \bigl(\check p_i^2-\check F(\check q_i)\bigr)
             +\check p_1+\check p_2,\\
 H_{\tau_{1,1}}
 &=-\frac{(\check q_1-Y_1)(\check q_2-Y_1)}{\tau_{1,1}}
    \sum_{i=1}^2
    \frac{(\check q_i-Y_1)\bigl(\check p_i^2-\check F(\check q_i)\bigr)
                  +\check p_i}{\check Q'(\check q_i)}.
\end{aligned}
\label{eq:gtwo-explicit-hamiltonians}
\end{equation}
Here $\check Q'(\check q_i)=\check q_i-\check q_j$ for
$\{i,j\}=\{1,2\}$. Both Hamiltonians are invariant under interchange of the
two apparent pairs. Their equations are
\begin{equation}
 \partial_T\check q_i=\partial_{\check p_i}H_T,\qquad
 \partial_T\check p_i=-\partial_{\check q_i}H_T,
 \qquad T\in\{Y_1,\tau_{1,1}\}.
 \label{eq:gtwo-hamilton-equations}
\end{equation}
In particular, the position equations are
\begin{equation}
\begin{aligned}
 \partial_{Y_1}\check q_i
 &=1+\frac{2(\check q_i-Y_1)^2\check p_i}{\check q_i-\check q_j}, \qquad
 \partial_{\tau_{1,1}}\check q_i
 =-\frac{(\check q_1-Y_1)(\check q_2-Y_1)
             \bigl(2(\check q_i-Y_1)\check p_i+1\bigr)}
            {\tau_{1,1}(\check q_i-\check q_j)}.
\end{aligned}
\label{eq:gtwo-positions}
\end{equation}
All phase-space derivatives are taken at fixed essential times. Conversely,
when taking explicit time derivatives of the Hamiltonians, we hold $\check q_i$ and $\check p_i$
fixed. In particular, differentiating with respect to $Y_1$ also differentiates
every occurrence of $\check q_i-Y_1$. For a deformation vector $\mathcal L_{\boldsymbol\alpha}$ on the reduced base, the infinity normalization
and trace removal give $u=v=C_{\boldsymbol\alpha}=c_{\boldsymbol\alpha,0}=0$.
We then have
\begin{equation}
 \bigl(\check A_{\boldsymbol\alpha}\bigr)_{1,2}(Y_1)
       =-\mathcal L_{\boldsymbol\alpha}[Y_1],\qquad
 \partial_\zeta\bigl(\check A_{\boldsymbol\alpha}\bigr)_{1,2}(Y_1)
       =-\frac{\mathcal L_{\boldsymbol\alpha}[\tau_{1,1}]}{\tau_{1,1}}.
 \label{eq:gtwo-auxiliary-conditions}
\end{equation}
Solving them yields, for $\{i,j\}=\{1,2\}$,
\begin{equation}
 \mu_i=
 \frac{(\check q_i-Y_1)^2}{\check q_i-\check q_j}
        \mathcal L_{\boldsymbol\alpha}[Y_1]
 -\frac{(\check q_1-Y_1)(\check q_2-Y_1)(\check q_i-Y_1)}
        {\tau_{1,1}(\check q_i-\check q_j)}
        \mathcal L_{\boldsymbol\alpha}[\tau_{1,1}].
 \label{eq:gtwo-residues}
\end{equation}
Thus \autoref{AuxiliaryMatrixProp} gives the complete auxiliary matrix:
\begin{equation}
\begin{aligned}
 (\check A_{\boldsymbol\alpha})_{1,2}
     &=\sum_{i=1}^2\frac{\mu_i}{\zeta-\check q_i}, \qquad
 (\check A_{\boldsymbol\alpha})_{1,1}
     =-\sum_{i=1}^2\frac{\mu_i\check p_i}{\zeta-\check q_i},\\
 (\check A_{\boldsymbol\alpha})_{2,1}
     &=\partial_\zeta(\check A_{\boldsymbol\alpha})_{1,1}
              +(\check A_{\boldsymbol\alpha})_{1,2}\check L_{2,1}, \qquad
 (\check A_{\boldsymbol\alpha})_{2,2}
     =(\check A_{\boldsymbol\alpha})_{1,1}
       +\partial_\zeta(\check A_{\boldsymbol\alpha})_{1,2}
       +(\check A_{\boldsymbol\alpha})_{1,2}\check L_{2,2}.
\end{aligned}
\label{eq:gtwo-auxiliary}
\end{equation}
For clarity, the upper-right entries in the coordinate directions are
\begin{equation}
\begin{aligned}
 (\check A_{\partial_{Y_1}})_{1,2}(\zeta)
 &=\frac{(\check q_1+\check q_2-2Y_1)(\zeta-Y_1)
                      -(\check q_1-Y_1)(\check q_2-Y_1)}{\check Q(\zeta)},\\
 (\check A_{\partial_{\tau_{1,1}}})_{1,2}(\zeta)
 &=-\frac{(\check q_1-Y_1)(\check q_2-Y_1)(\zeta-Y_1)}
                 {\tau_{1,1}\check Q(\zeta)}.
\end{aligned}
\label{eq:gtwo-auxiliary-coordinate}
\end{equation}
The momentum equations can also be written directly in the notation of the
general deformation formula:
\begin{equation}
\begin{aligned}
 \mathcal L_{\boldsymbol\alpha}[\check p_i]
 ={}&\mu_i\left(
 1+\frac{2\check p_i-\check H_{1,1}}{(\check q_i-Y_1)^2}
  -\frac{2\check H_{1,2}}{(\check q_i-Y_1)^3}
  -\frac{6\tau_{1,1}\theta_{1,0}}{(\check q_i-Y_1)^4}
  -\frac{4\tau_{1,1}^2}{(\check q_i-Y_1)^5}\right)
 +\frac{(\mu_i+\mu_j)(\check p_j-\check p_i)}
                {(\check q_i-\check q_j)^2},
\end{aligned}
\label{eq:gtwo-momenta}
\end{equation}
for $\{i,j\}=\{1,2\}.$ The action on phase coordinates denotes the isomonodromic
lift. Substituting the two coordinate vectors into
\eqref{eq:gtwo-residues} and the resulting $\mu_i$ into \eqref{eq:gtwo-momenta} recovers
$-\partial_{\check q_i}H_{Y_1}$ and
$-\partial_{\check q_i}H_{\tau_{1,1}}$, respectively.

\begin{proposition}[Compatibility of the two deformations]
The matrices \eqref{eq:gtwo-oper} and \eqref{eq:gtwo-auxiliary} define a
compatible system
\[
 \partial_\zeta\check\Psi=\check L\check\Psi,\qquad
 \partial_{Y_1}\check\Psi=\check A_{\partial_{Y_1}}\check\Psi,\qquad
 \partial_{\tau_{1,1}}\check\Psi
       =\check A_{\partial_{\tau_{1,1}}}\check\Psi
\]
along solutions of \eqref{eq:gtwo-hamilton-equations}. 
\end{proposition}
A direct computation gives the result. The representative without apparent poles is recovered using the inverse of the oper gauge. Its first row is
\begin{equation}
\begin{aligned}
 \check{\tilde L}_{1,2}(\zeta)&=\frac{\check Q(\zeta)}{\check D(\zeta)}, \qquad
 \check{\tilde L}_{1,1}(\zeta)
 =\frac{1}{\check D(\zeta)}
   \sum_{i=1}^2\check D(\check q_i)\check p_i
       \frac{\check Q(\zeta)}{(\zeta-\check q_i)\check Q'(\check q_i)}.
\end{aligned}
\label{eq:gtwo-normalized-first-row}
\end{equation}
Indeed, the numerator in the second expression is the unique polynomial of degree
at most one with values $\check D(\check q_i)\check p_i$ at the apparent
points. The other entries follow directly from the oper-gauge identity:
\begin{equation}
\begin{aligned}
 \check{\tilde L}_{2,2}&=-\check{\tilde L}_{1,1}, \qquad
 \check{\tilde L}_{2,1}
 =\frac{\check L_{2,1}
          -(\check{\tilde L}_{1,1})^2
          -\partial_\zeta\check{\tilde L}_{1,1}
          +\check{\tilde L}_{1,1}\check L_{2,2}}
        {\check{\tilde L}_{1,2}}.
\end{aligned}
\label{eq:gtwo-normalized-second-row}
\end{equation}
The apparent-singularity conditions ensure that the apparent poles in the
last expression are removable. Thus this gives an explicit rational
representative with poles only at $Y_1$ and infinity. Writing the original
oper gauge in the reduced variables,
\[
 G(\zeta)=\begin{pmatrix}1&0\\
      \check{\tilde L}_{1,1}(\zeta)&\check{\tilde L}_{1,2}(\zeta)
      \end{pmatrix},
 \qquad \check\Psi=G\check{\tilde\Psi},
\]
one obtains both normalized auxiliary matrices from
\begin{equation}
 \check{\tilde A}_{\partial_T}
     =G^{-1}\check A_{\partial_T}G-G^{-1}\partial_TG,
 \qquad T\in\{Y_1,\tau_{1,1}\}.
 \label{eq:gtwo-normalized-auxiliary}
\end{equation}
This system is locally equivalent to Kawakami's ramified Garnier system of
singularity pattern $\frac52+2$ in \cite{Kawakami2017RamifiedIII}. Let us establish this in detail. Let $(q_i,p_i)$, $(t_1,t_2)$ and $\theta_1^\infty$
denote Kawakami's coordinates, times and parameter for the
$\frac52+2$ system. We denote our coordinates by
$(\check q_i,\check p_i)$. We use the reference's notation for its Hamiltonians:
\begin{equation}
\begin{aligned}
 H^{\frac52+2}_{\mathrm{Gar},t_1}
 &=p_1^2-(q_1^2+t_1)p_1-\theta_1^\infty q_1
                   -2p_2q_2q_1-t_2p_2-q_2,\\
 t_2H^{\frac52+2}_{\mathrm{Gar},t_2}
 &=p_2^2q_2^2+\theta_1^\infty p_2q_2
      +t_2p_2(p_1-q_1^2-t_1)-p_1q_2-t_2q_1.
\end{aligned}
\label{eq:gtwo-kawakami-hamiltonians}
\end{equation}
Kawakami's convention is $\partial_{t_j}q_i=
\partial_{p_i}H^{\frac52+2}_{\mathrm{Gar},t_j}$ and
$\partial_{t_j}p_i=-\partial_{q_i}H^{\frac52+2}_{\mathrm{Gar},t_j}$.
The identification of the deformation parameters and spectral coordinate is
\begin{equation}
 Y_1=-t_1,\qquad \tau_{1,1}=\frac{t_2}{2},\qquad
 \theta_{1,0}=-\frac{\theta_1^\infty}{2},\qquad
 \zeta=x-t_1.
\label{eq:gtwo-kawakami-times}
\end{equation}
The apparent positions are determined by
\begin{equation}
 \check Q(\zeta)=(\zeta-Y_1)^2-p_1(\zeta-Y_1)+t_2p_2.
 \label{eq:gtwo-kawakami-roots}
\end{equation}
Choose a local ordering of the distinct roots, both different from $Y_1$.
The conjugate momenta are
\begin{equation}
 \check p_i=-q_1
       -\frac{p_2q_2+\theta_1^\infty/2}{\check q_i-Y_1}
       +\frac{t_2}{2(\check q_i-Y_1)^2},\qquad i=1,2.
 \label{eq:gtwo-kawakami-momenta}
\end{equation}
These formulas define a locally invertible canonical transformation. In fact, they satisfy the stronger identity
\begin{equation}
\begin{aligned}
 \sum_{i=1}^2\check p_i\,d\check q_i
        -H_{Y_1}\,dY_1-H_{\tau_{1,1}}\,d\tau_{1,1}
 =&\sum_{i=1}^2p_i\,dq_i
        -H^{\frac52+2}_{\mathrm{Gar},t_1}\,dt_1
        -H^{\frac52+2}_{\mathrm{Gar},t_2}\,dt_2\\
 &
   -d\left(q_1p_1+q_2p_2+\frac{\theta_1^\infty}{2}\log p_2
               +\frac{p_1}{2p_2}
               +\frac{(\theta_1^\infty)^2}{4}\log t_2\right).
\end{aligned}
\label{eq:gtwo-one-form}
\end{equation}
All logarithms are local and $\theta_1^\infty$ is held fixed. In particular,
the identity establishes the equivalence of the two Hamiltonian systems, including the terms
arising from the time dependence of the canonical transformation. This follows from
comparing coefficients in \eqref{eq:gtwo-kawakami-roots}:
\[
 \check q_1+\check q_2-2Y_1=p_1,\qquad
 (\check q_1-Y_1)(\check q_2-Y_1)=t_2p_2.
\]
Consequently, \eqref{eq:gtwo-kawakami-momenta} implies
\begin{equation}
\begin{aligned}
 \sum_{i=1}^2\check p_i\,d(\check q_i-Y_1)
 ={}&-q_1\,dp_1-q_2\,dp_2
       -\frac{\theta_1^\infty}{2}\,d\log p_2
       -\frac12\,d\left(\frac{p_1}{p_2}\right)\\
 &+\frac{-p_2q_2-\theta_1^\infty/2+p_1/(2p_2)}{t_2}\,dt_2.
\end{aligned}
\label{eq:gtwo-canonical-calculation}
\end{equation}
At fixed times, taking an exterior derivative proves preservation of
$\sum_i d\check q_i\wedge d\check p_i$ and hence local invertibility.
Substitution in \eqref{eq:gtwo-explicit-hamiltonians} gives
\begin{equation}
\begin{aligned}
 H^{\frac52+2}_{\mathrm{Gar},t_1}
   &=\check p_1+\check p_2-H_{Y_1}, \qquad
 H^{\frac52+2}_{\mathrm{Gar},t_2}
   =\frac12H_{\tau_{1,1}}
     -\frac{-p_2q_2-\theta_1^\infty/2+p_1/(2p_2)}{t_2}
     -\frac{(\theta_1^\infty)^2}{4t_2}.
\end{aligned}
\label{eq:gtwo-hamiltonian-comparison}
\end{equation}
Using $d\check q_i=d(\check q_i-Y_1)-dt_1$, these two identities and
\eqref{eq:gtwo-canonical-calculation} give \eqref{eq:gtwo-one-form}.
The last term in the second expression of
\eqref{eq:gtwo-hamiltonian-comparison} depends only on time; it is retained
so that the one-form identity is exact. 

In the same variables, Kawakami's linear system is
\begin{equation}
\begin{aligned}
 \partial_x\Phi
 &=\begin{pmatrix}
 q_1+p_2q_2/x & x+p_1-q_1^2-t_1+q_2/x\\
 1-p_1/x+t_2p_2/x^2 & -q_1-(p_2q_2+\theta_1^\infty)/x+t_2/x^2
 \end{pmatrix}\Phi,\\
 \partial_{t_1}\Phi
 &=\begin{pmatrix}-q_1&-x\\-1&q_1\end{pmatrix}\Phi,\qquad
 \partial_{t_2}\Phi
 =\begin{pmatrix}0&-q_2/t_2\\-p_2/x&-1/x\end{pmatrix}\Phi.
\end{aligned}
\label{eq:gtwo-kawakami-lax}
\end{equation}
Define the transformed horizontal section directly by
\begin{equation}
 \check{\tilde\Psi}(\zeta;Y_1,\tau_{1,1})
 =e^{t_2/(2x)}x^{\theta_1^\infty/2}
       \begin{pmatrix}0&1\\1&-q_1\end{pmatrix}\Phi(x;t_1,t_2),
 \label{eq:gtwo-wave-transformation}
\end{equation}
 The scalar factor removes the trace $t_2/x^2-\theta_1^\infty/x$ of the spatial matrix. The matrix independent of $x$
interchanges the components and normalizes the diagonal constant
terms at infinity. Its dependence on $t_1,t_2$ must be included in the
time-gauge transformation. The first row of the transformed matrix is
\begin{equation}
\begin{aligned}
 \check{\tilde L}_{1,2}(\zeta)
   &=1-\frac{p_1}{\zeta-Y_1}
          +\frac{t_2p_2}{(\zeta-Y_1)^2}, \qquad
 \check{\tilde L}_{1,1}(\zeta)
   =\frac{-p_2q_2-\theta_1^\infty/2-q_1p_1}{\zeta-Y_1}
          +\frac{t_2(1/2+q_1p_2)}{(\zeta-Y_1)^2}.
\end{aligned}
\label{eq:gtwo-transformed-first-row}
\end{equation}
The first expression gives \eqref{eq:gtwo-kawakami-roots}; evaluating the second
at the apparent positions gives \eqref{eq:gtwo-kawakami-momenta}. Its
numerator has degree at most one, so it agrees with the interpolation formula
\eqref{eq:gtwo-normalized-first-row}. The lower-left entry obtained by the
same transformation is
\begin{equation}
\begin{aligned}
 \check{\tilde L}_{2,1}(\zeta)
 ={}&\zeta+p_1
    +\frac{q_2+2q_1p_2q_2+\theta_1^\infty q_1+q_1^2p_1}{\zeta-Y_1} 
   -\frac{t_2(q_1+q_1^2p_2)}{(\zeta-Y_1)^2}.
\end{aligned}
\label{eq:gtwo-transformed-lower-left}
\end{equation}
Substitution in the oper-gauge identity recovers
\eqref{eq:gtwo-oper} and \eqref{eq:gtwo-accessory}; equivalently,
\eqref{eq:gtwo-transformed-lower-left} equals
\eqref{eq:gtwo-normalized-second-row}. For the time matrices, Hamilton's equations give
\[
 \partial_{t_1}q_1=2p_1-q_1^2-t_1,\qquad
 \partial_{t_2}q_1=p_2-q_2/t_2.
\]
Using these derivatives in \eqref{eq:gtwo-wave-transformation} and applying
the chain rule at fixed $\zeta$ yields
\begin{equation}
\begin{aligned}
 \check{\tilde A}_{\partial_{Y_1}}(\zeta)
 &=\begin{pmatrix}0&1\\\zeta+2p_1&0\end{pmatrix}
          -\check{\tilde L}(\zeta), \qquad
 \check{\tilde A}_{\partial_{\tau_{1,1}}}(\zeta)
 =2\begin{pmatrix}
 -\dfrac{1/2+q_1p_2}{\zeta-Y_1}&-\dfrac{p_2}{\zeta-Y_1}\\[4pt]
 -p_2+\dfrac{q_1+q_1^2p_2}{\zeta-Y_1}&
 \dfrac{1/2+q_1p_2}{\zeta-Y_1}
 \end{pmatrix}.
\end{aligned}
\label{eq:gtwo-transformed-time-matrices}
\end{equation}
The term $-\check{\tilde L}$ in the first expression comes from
$x=\zeta-Y_1$. Applying $G$ to these time matrices, including
$\partial_TG$, gives exactly \eqref{eq:gtwo-auxiliary}. This establishes
agreement of the spatial matrix and both deformation matrices, as well as
the Hamiltonian equivalence proved above. The scalar factor in
\eqref{eq:gtwo-wave-transformation} is understood locally; it is not in
general a single-valued rational gauge.

\section{Two Ramified Poles and Doubly Degenerate Painlev\'e III}
\label{sec:d8-extension}

The finite irregular poles considered in the previous sections have semisimple leading
coefficients with distinct eigenvalues. We now replace this hypothesis at a
single finite double pole by the ramification condition used at infinity.
Both poles are then ramified, and the corresponding fixed-time fibre has $g=1$.
We follow the same construction: a representative normalized at infinity,
apparent Darboux coordinates, oper and auxiliary matrices, Hamiltonian
compatibility, and removal of scalar and affine deformation directions.
This provides the reduced system of $\mathrm{PIII}(D_8)$ as we shall see.

\subsection{Connection space, formal data, and apparent coordinates}
\label{subsec:d8-data}
Take $\mathcal R=\{\infty,X_1\}$ and $\mathbf r=(2,2)$, and write
\begin{equation}
 \widehat L(\lambda)=\widehat L^{[\infty,1]}
 +\frac{\widehat L^{[X_1,0]}}{\lambda-X_1}
 +\frac{\widehat L^{[X_1,1]}}{(\lambda-X_1)^2},\qquad x=\lambda-X_1.
 \label{eq:d8-connection}
\end{equation}
Our goal is to adapt the above results for this specific setup.

\begin{definition}[The two-ramified-pole locus]
\label{def:d8-space}
Let $N_\infty$ and $N_1$ be the traceless parts of
$\widehat L^{[\infty,1]}$ and $\widehat L^{[X_1,1]}$, respectively. We consider
simultaneous constant-conjugacy classes satisfying
\begin{equation}
\begin{gathered}
 N_\infty^2=N_1^2=0,\qquad N_\infty\ne0,\quad N_1\ne0,\qquad
 \gamma_\infty:=\operatorname{Tr}(N_\infty\widehat L^{[X_1,0]})\ne0,
 \qquad
 \gamma_1:=\operatorname{Tr}(N_1\widehat L^{[X_1,0]})\ne0.
\end{gathered}
\label{eq:d8-nondegeneracy}
\end{equation}
The scalar residue $S_{1,0}:=\operatorname{Tr}\widehat L^{[X_1,0]}$ is fixed.
The irregular times are specified locally by
\begin{equation}
\begin{aligned}
 t_{\infty,2} =-\operatorname{Tr}\widehat L^{[\infty,1]}, \qquad
 t_{X_1,2}=\operatorname{Tr}\widehat L^{[X_1,1]},\qquad 
 t_{\infty,1}^{2}=4\gamma_\infty, \qquad
 t_{X_1,1}^{2}=4\gamma_1.
\end{aligned}
\label{eq:d8-times}
\end{equation}
\end{definition}
The finite times $t_{X_1,2},t_{X_1,1}$ are coefficients of a ramified formal
type, rather than the two eigenvalue times of an unramified pole.
Nonzero nilpotent leading coefficients alone do not imply
\eqref{eq:d8-nondegeneracy}; the two trace pairings are essential in this setting.
The local deformation base has coordinates
\[
 (t_{\infty,2},t_{\infty,1},t_{X_1,2},t_{X_1,1},X_1),
 \qquad t_{\infty,1}t_{X_1,1}\ne0.
\]
As in the previous construction, put
\begin{equation}
\begin{aligned}
 P_1(\lambda)&=-t_{\infty,2}+\frac{S_{1,0}}{x}+
                                      \frac{t_{X_1,2}}{x^2},\\
 \varphi(\lambda)&=-\frac{t_{\infty,2}}2\lambda
                 -\frac{t_{X_1,2}}{2x}+\frac{S_{1,0}}2\log x,
 \qquad \partial_\lambda\varphi=\frac12P_1,\\
 \overline L&=\widetilde L-\frac12P_1I_2,
 \qquad \overline p=p-\frac12P_1(q).
\end{aligned}
\label{eq:d8-trace}
\end{equation}
Here $\widetilde L$ denotes the representative normalized at infinity,
and $p=\widetilde L_{1,1}(q)$, as in \autoref{apparentsingulaties}.
Factoring out $e^{\varphi}$ removes the scalar connection locally.

\begin{proposition}[Normalized representative and Darboux chart]
\label{prop:d8-representative} The normalized representative is
\begin{equation}
\begin{aligned}
 \widetilde L&=\frac12P_1I_2+\overline L,\\[-2pt]
 \overline L(\lambda)&=
 \begin{pmatrix}
 \dfrac{(q-X_1)^2\overline p}{x^2}&\dfrac{\lambda-q}{x^2}\\[7pt]
 \displaystyle\gamma_\infty+
 \frac{(q-X_1)^2\overline p^{2}-\gamma_1/(q-X_1)}{x}
 +\frac{(q-X_1)^3\overline p^{2}}{x^2}
 &-\dfrac{(q-X_1)^2\overline p}{x^2}
 \end{pmatrix}.
\end{aligned}
\label{eq:d8-normalized}
\end{equation}
It is unique in each simultaneous-conjugacy class, with the conjugating
matrix unique up to a nonzero scalar. The fixed-time symplectic form, in the
convention of \autoref{remarkonapparent}, is
\begin{equation}
 \omega=dq\wedge dp=dq\wedge d\overline p.
 \label{eq:d8-symplectic}
\end{equation}
The fixed-time fibre is two-dimensional, and the generic spectral curve has
genus one.
\end{proposition}
\begin{proof}
Normalize the constant traceless coefficient to $\gamma_\infty E_{21}$ and
the traceless residue to a matrix with zero diagonal and upper-right entry $1$, as in
\autoref{representative}. The upper-right entry is then $(\lambda-q)/x^2$.
The diagonal numerator of the double-pole coefficient is fixed by
$\overline L_{1,1}(q)=\overline p$. Nilpotency determines its lower-left
entry, and its trace pairing with the residue gives the remaining coefficient
in \eqref{eq:d8-normalized}. The residual constant centralizer is scalar. For the symplectic statement, we adapt the fibrewise residue
calculation of \cite[Theorem~4.3]{Komyo2024} to the present
two-pole configuration. First, observe that
\eqref{eq:d8-nondegeneracy} is precisely the local ramification
condition of \cite[Definition~2.6]{Komyo2024}. Indeed, writing
the traceless part of the local connection matrix, in a local
coordinate $u$ vanishing at the pole, as
\[
 \frac{1}{u^2}\left(N+uB_0+O(u^2)\right)du,
 \qquad
 B_0=B-\frac12\operatorname{Tr}(B)I_2,
\]
we have, since $N$ and $B_0$ are traceless and $N^2=0$,
\[
 (N+uB_0+O(u^2))^2
 =u(NB_0+B_0N)+O(u^2)
 =u\operatorname{Tr}(NB)I_2+O(u^2).
\]
Thus the required ramification condition holds at both poles. Although the deformation space in \cite{Komyo2024} is described
with three marked positions normalized to $0,1,\infty$, the
fibrewise residue calculation in the proof of Theorem~4.3
therein applies equally to the present configuration.
Indeed, with the pole positions and formal data fixed, the
contributions of the ramified poles to the symplectic form
vanish by the same local calculation, leaving only the
contribution of the apparent singularity.
Following \autoref{remarkonapparent}, put
$D(\lambda)=(\lambda-X_1)^2$. After the same elementary
modification at infinity, the dual parameter in the
Diarra--Loray convention is $\zeta_1=-D(q)p$. Consequently, the fixed-time symplectic form is
\[
 \omega=d\left(\frac{\zeta_1}{D(q)}\right)\wedge dq
       =dq\wedge dp
       =dq\wedge d\overline p,
\]
where the last equality follows from \eqref{eq:d8-trace}.
The deformation of the ramified pole position is treated
explicitly below. The dimension can also be read off before normalization: three traceless coefficients, two nilpotency equations, and quotient by $\mathrm{PGL}_2$
give dimension $9-2-3=4$; fixing $\gamma_\infty,\gamma_1$ leaves dimension
$2$. Finally,
\begin{equation}
 -\det\overline L=
 \frac{\gamma_\infty}{x}
 +\frac{(q-X_1)^2\overline p^{2}-\gamma_1/(q-X_1)
                         -\gamma_\infty(q-X_1)}{x^2}
 +\frac{\gamma_1}{x^3}.
 \label{eq:d8-spectral}
\end{equation}
Multiplying $y^2=-\det\overline L$ by $x^4$ gives a cubic with a root
at $0$ and two further roots. Generically, the three roots are distinct, giving a curve of genus
one. Smoothness of this spectral curve is not required for the Hamiltonian
formulas below.
\end{proof}

\begin{proposition}[Formal types at the two ramified poles]
\label{prop:d8-formal}
In the double-cover coordinates $z=\sqrt{x}$ at infinity and $w=\sqrt{x}$ at
$X_1$, there are formal meromorphic gauges with normal forms, expressed as
coefficients of $\partial_\lambda$,
\begin{equation}
\begin{aligned}
 D_\infty&=-\frac{t_{\infty,2}}2I_2
       -\frac{t_{\infty,1}}{2\sqrt{x}}\sigma_3
       +\frac{S_{1,0}/2+1/4}{x}I_2,\\
 D_{X_1}&=\frac{t_{X_1,2}}{2x^2}I_2
       +\frac{t_{X_1,1}}{2x^{3/2}}\sigma_3
       +\frac{S_{1,0}/2-1/4}{x}I_2.
\end{aligned}
\label{eq:d8-formal-normal}
\end{equation}
Equivalently, the irregular types and common logarithmic coefficients are
\begin{equation}
\begin{aligned}
 Q_\infty(z)&=-\frac{t_{\infty,2}}2z^2I_2-t_{\infty,1}z\sigma_3,
 &\kappa_\infty&=\frac{S_{1,0}}2+\frac14,\\
 Q_{X_1}(w)&=-\frac{t_{X_1,2}}{2w^2}I_2-\frac{t_{X_1,1}}w\sigma_3,
 &\kappa_{X_1}&=\frac{S_{1,0}}2-\frac14.
\end{aligned}
\label{eq:d8-formal-types}
\end{equation}
There is no independent continuous traceless formal-monodromy exponent.
\end{proposition}
The proof, including the all-orders formal recursion, is given in
Appendix~\ref{app:d8-formal}. The quarter-shifts are contributions of the
chosen sheared frames and remain after trace removal. Changing from
$\sqrt{x}$ to $\sqrt\lambda$ at infinity affects only a regular formal
factor and a constant normalization.

\subsection{Oper representation and Hamiltonian deformations}
\label{subsec:d8-hamiltonians}
The oper gauge remains
\[
 G=\begin{pmatrix}1&0\\\widetilde L_{1,1}&\widetilde L_{1,2}\end{pmatrix},
 \qquad \Psi=G\widetilde\Psi,\qquad
 L=(\partial_\lambda G+G\widetilde L)G^{-1}.
\]
We use $\overline H_{1,k}$ for the accessory coefficients after trace removal.
They are the counterparts of $H_{1,k}$ in \autoref{ExplicitLoper}, with the
finite-pole fixed part now cubic rather than quartic.

\begin{proposition}[Oper matrix and accessory interpolation]
\label{prop:d8-oper}
The two accessory coefficients are
\begin{equation}
\begin{aligned}
 \overline H_{1,1}&=\overline p+\gamma_\infty, \qquad
 \overline H_{1,2}=(q-X_1)^2\overline p^{2}
              +(q-X_1)\overline p
              -\frac{\gamma_1}{q-X_1}-\gamma_\infty(q-X_1).
\end{aligned}
\label{eq:d8-accessory}
\end{equation}
The full oper matrix has first row $(0,1)$ and second row
\begin{equation}
\begin{aligned}
 L_{2,2}&=P_1+\frac1{\lambda-q}-\frac2x,\\
 L_{2,1}&=\frac{\gamma_1}{x^3}
       +\frac{\overline H_{1,2}}{x^2}
       +\frac{\overline H_{1,1}}x-\frac{\overline p}{\lambda-q}
       +\frac12\partial_\lambda P_1-\frac14P_1^2
       -\frac12P_1\left(\frac1{\lambda-q}-\frac2x\right).
\end{aligned}
\label{eq:d8-oper}
\end{equation}
\end{proposition}
\begin{proof}
For the scalar equation associated with the trace-free connection, the asymptotics at infinity give
$\overline H_{1,1}-\overline p=\gamma_\infty$.
At $q$, the exponents are $0$ and $2$. The absence of a logarithm gives
\[
 \frac{\gamma_1}{(q-X_1)^3}
 +\frac{\overline H_{1,2}}{(q-X_1)^2}
 +\frac{\overline H_{1,1}}{q-X_1}
 =\overline p^{2}+\frac{2\overline p}{q-X_1}.
\]
These two conditions yield \eqref{eq:d8-accessory}. They also follow by
substitution in the oper-gauge identity \eqref{LInTermsOfTdL}.
If $\psi''=V\psi'+U\psi$, multiplication of $\psi$ by $e^\varphi$ changes
its coefficients to $V+P_1$ and
$U+P_1'/2-P_1V/2-P_1^2/4$. This proves \eqref{eq:d8-oper}.
In particular, the residue of $L_{2,1}$ at $q$ is $-p$.
\end{proof}

Let
\begin{equation}
 \mathcal L_{\boldsymbol\alpha}
 =\sum_{k=1}^2\alpha_{\infty,k}\partial_{t_{\infty,k}}
  +\sum_{k=1}^2\alpha_{X_1,k}\partial_{t_{X_1,k}}
  +\alpha_{X_1}\partial_{X_1}.
 \label{eq:d8-vector}
\end{equation}
The coefficients of this vector field depend only on the base parameters. Its action on $q$ and $p$ is understood via its
isomonodromic lift. Spectral arguments are held fixed when
it acts on matrices or on $\varphi$.

\begin{proposition}[Auxiliary interpolation]
\label{prop:d8-auxiliary}
In the notation of \autoref{AuxiliaryMatrixProp}, the coefficients of
$(A_{\boldsymbol\alpha})_{1,2}$ are determined by
\begin{equation}
\begin{aligned}
 \nu_{\infty,-1}
 &=\frac{\mathcal L_{\boldsymbol\alpha}[\gamma_\infty]}{\gamma_\infty}
   =\frac{2\alpha_{\infty,1}}{t_{\infty,1}},&
 \nu_{1,1}
 &=-\frac{\mathcal L_{\boldsymbol\alpha}[\gamma_1]}{\gamma_1}
   =-\frac{2\alpha_{X_1,1}}{t_{X_1,1}},\\
 \mu&=(q-X_1)^2(\nu_{\infty,-1}-\nu_{1,1}),&
 \nu_{\infty,0}
 &=(q-X_1)(\nu_{\infty,-1}-\nu_{1,1})
       -X_1\nu_{\infty,-1}-\alpha_{X_1}.
\end{aligned}
\label{eq:d8-auxiliary-coefficients}
\end{equation}
The full auxiliary matrix is specified by
\begin{equation}
\begin{aligned}
 (A_{\boldsymbol\alpha})_{1,2}
 &=\nu_{\infty,-1}\lambda+\nu_{\infty,0}
                                      +\frac\mu{\lambda-q},\\
 (A_{\boldsymbol\alpha})_{1,1}
 &=(\mathcal L_{\boldsymbol\alpha}\varphi)(\lambda)
   -\frac12P_1(\lambda)(A_{\boldsymbol\alpha})_{1,2}(\lambda)
   -\frac{\mu\overline p}{\lambda-q},\\
 (A_{\boldsymbol\alpha})_{2,1}
 &=\partial_\lambda(A_{\boldsymbol\alpha})_{1,1}
                         +(A_{\boldsymbol\alpha})_{1,2}L_{2,1},\\
 (A_{\boldsymbol\alpha})_{2,2}
 &=(A_{\boldsymbol\alpha})_{1,1}
       +\partial_\lambda(A_{\boldsymbol\alpha})_{1,2}
       +(A_{\boldsymbol\alpha})_{1,2}L_{2,2},
\end{aligned}
\label{eq:d8-auxiliary}
\end{equation}
where
\begin{equation}
 (\mathcal L_{\boldsymbol\alpha}\varphi)(\lambda)
 =-\frac{\alpha_{\infty,2}}2\lambda-\frac{\alpha_{X_1,2}}{2x}
  -\frac{\alpha_{X_1}}2
       \left(\frac{S_{1,0}}x+\frac{t_{X_1,2}}{x^2}\right).
 \label{eq:d8-primitive-derivative}
\end{equation}
The scalar normalization is chosen so that
$\operatorname{Tr}(\widetilde A_{\boldsymbol\alpha}
 -(\mathcal L_{\boldsymbol\alpha}\varphi)I_2)=0$.
\end{proposition}
\begin{proof}
The two formal types prescribe
\[
 (A_{\boldsymbol\alpha})_{1,2}
 =\nu_{\infty,-1}\lambda+O(1)\quad(\lambda\to\infty),\qquad
 (A_{\boldsymbol\alpha})_{1,2}
 =-\alpha_{X_1}+\nu_{1,1}x+O(x^2)\quad(x\to0).
\]
The only additional pole is a simple pole at the apparent point.
Inserting the first line of \eqref{eq:d8-auxiliary} in the two finite
conditions gives \eqref{eq:d8-auxiliary-coefficients}.
For the scalar equation associated with the trace-free connection, the first diagonal entry is
$-\mu\overline p/(\lambda-q)$ in the stated normalization.
Restoring $e^\varphi$ gives the second line of \eqref{eq:d8-auxiliary};
differentiating the first-row time equation gives its last two lines.
The normalization and the full compatibility check are detailed in
Appendix~\ref{app:d8-compatibility}.
\end{proof}

\begin{theorem}[Unreduced Hamiltonian system]
\label{thm:d8-unreduced}
On $q\ne X_1$, compatibility of \eqref{eq:d8-oper} and
\eqref{eq:d8-auxiliary} is equivalent to Hamilton's equations for
\begin{equation}
\begin{aligned}
 \mathrm{Ham}^{(\boldsymbol\alpha)}
 ={}&\nu_{\infty,-1}
       \bigl(\overline H_{1,2}-(q-X_1)\overline p\bigr)
       -\nu_{1,1}\overline H_{1,2}
       +\alpha_{X_1}\overline p
       -(\mathcal L_{\boldsymbol\alpha}\varphi)(q),\\
 \mathcal L_{\boldsymbol\alpha}[q]
 &=\partial_p\mathrm{Ham}^{(\boldsymbol\alpha)},\qquad
 \mathcal L_{\boldsymbol\alpha}[p]
 =-\partial_q\mathrm{Ham}^{(\boldsymbol\alpha)}.
\end{aligned}
\label{eq:d8-general-hamiltonian}
\end{equation}
In the trace-shifted coordinates, the equations are explicitly
\begin{equation}
\begin{aligned}
 \mathcal L_{\boldsymbol\alpha}[q]
 &=\alpha_{X_1}
   +2(\nu_{\infty,-1}-\nu_{1,1})(q-X_1)^2\overline p
   -\nu_{1,1}(q-X_1),\\
 \mathcal L_{\boldsymbol\alpha}[\overline p]
 &=-(\nu_{\infty,-1}-\nu_{1,1})
       \left(2(q-X_1)\overline p^{2}
                   +\frac{\gamma_1}{(q-X_1)^2}-\gamma_\infty\right)
       +\nu_{1,1}\overline p.
\end{aligned}
\label{eq:d8-evolutions}
\end{equation}
\end{theorem}
\begin{proof}
The double-pole coefficient of the $(2,2)$ entry of the
compatibility equation at $\lambda=q$ gives the evolution
of $q$. Substituting this evolution into the simple-pole
coefficient of the $(2,1)$ entry gives the evolution of
$\overline p$. Together, these yield
\eqref{eq:d8-evolutions}. The residual-matrix identity in
\autoref{app:d8-compatibility} proves that these conditions also make
the entire compatibility equation vanish.
For the relative position $q-X_1$, the first two terms of
\eqref{eq:d8-general-hamiltonian} generate these evolutions.
Returning to $q$ adds $\alpha_{X_1}\overline p$, and restoring the scalar
connection subtracts $(\mathcal L_{\boldsymbol\alpha}\varphi)(q)$.
The latter derivative is evaluated at a fixed spectral argument before
substitution of $q$. This is the time-dependent canonical correction of
\autoref{red:prop-ham-transform}; it is verified directly by the one-form identity below.
\end{proof}
With $S_{1,0}$ fixed, define the Hamiltonian one-form on the deformation base by
\begin{equation}
\begin{aligned}
 \mathcal H={}&\overline p\,dX_1
 +\bigl(\overline H_{1,2}-(q-X_1)\overline p\bigr)
                      \frac{d\gamma_\infty}{\gamma_\infty}
 +\overline H_{1,2}\frac{d\gamma_1}{\gamma_1}
 -(d_{\mathcal B}\varphi)(q).
\end{aligned}
\label{eq:d8-hamiltonian-oneform}
\end{equation}
Here $d_{\mathcal B}$ differentiates only base parameters at fixed spectral
argument. Evaluation on a base vector gives
$\mathcal H(\mathcal L_{\boldsymbol\alpha})=
\mathrm{Ham}^{(\boldsymbol\alpha)}$.
The full exterior differential satisfies
\begin{equation}
\begin{aligned}
 p\,dq-\mathcal H={}&\overline p\,d(q-X_1)
 -\bigl(\overline H_{1,2}-(q-X_1)\overline p\bigr)
                         \frac{d\gamma_\infty}{\gamma_\infty}
 -\overline H_{1,2}\frac{d\gamma_1}{\gamma_1}
 +d\bigl(\varphi(q)\bigr).
\end{aligned}
\label{eq:d8-oneform-identity}
\end{equation}
In particular, this identity fixes all scalar and moving-pole corrections.

\subsection[Reduction to one essential time]{Reduction to one essential time and identification with $\mathrm{PIII}(D_8)$}
\label{subsec:d8-reduction}
The scalar directions are $\partial_{t_{\infty,2}}$ and
$\partial_{t_{X_1,2}}$. They fix $q,\overline p$.
For the affine normalization, use precisely the variables of \autoref{sec3.2}:
\begin{equation}
\begin{gathered}
 a=\gamma_\infty=\left(\frac{t_{\infty,1}}2\right)^2,
 \qquad b=-aX_1,\qquad \zeta=a\lambda+b,\qquad Y_1=0,\\
 \check q=a(q-X_1),\qquad \check p=a^{-1}\overline p,
 \qquad t=\gamma_\infty\gamma_1
             =\frac{t_{\infty,1}^2t_{X_1,1}^2}{16}.
\end{gathered}
\label{eq:d8-reduction}
\end{equation}
Here $a,b$ are the affine parameters, not coefficients of the
scalar connection. Since $m=0$, the constant matrix $D_a$ is the
identity, and $\check{\widetilde L}(\zeta)=a^{-1}\overline L(\lambda)$.
The normalized odd times satisfy
\[
 \check t_{\infty,1}=a^{-1/2}t_{\infty,1}=2,\qquad
 \check t_{X_1,1}=a^{1/2}t_{X_1,1}=2\sqrt t.
\]
The half-weight at the finite pole is a consequence of its ramified type.
We use its square $t=\check t_{X_1,1}^2/4$ as the essential time; this is a
local reparameterization on the nondegenerate locus.

\begin{theorem}[Reduced system]
\label{thm:d8-reduced}
The scalar directions and the two affine directions form a rank-four
normalization distribution on the five-dimensional deformation base.
Its local quotient has coordinate $t$ in \eqref{eq:d8-reduction}.
The coordinates $\check q,\check p$ are constant along the isomonodromic
lifts of the normalization directions and are canonical on each fibre. Their essential deformation is
Hamiltonian with
\begin{equation}
 \check H_{1,1}=\check p+1,\qquad
 \check H_{1,2}=\check q^2\check p^2+\check q\check p
                         -\frac t{\check q}-\check q,
 \qquad
 H_t=\frac{\check H_{1,2}}t.
 \label{eq:d8-reduced-hamiltonian}
\end{equation}
Explicitly,
\begin{equation}
 t\partial_t\check q=2\check q^2\check p+\check q,
 \qquad
 t\partial_t\check p=-2\check q\check p^2-\check p+1
                                        -\frac t{\check q^2}.
 \label{eq:d8-reduced-equations}
\end{equation}
Eliminating $\check p$ gives
\begin{equation}
 \partial_t^2\check q
 =\frac{(\partial_t\check q)^2}{\check q}
       -\frac{\partial_t\check q}{t}
       +\frac{2\check q^2}{t^2}-\frac2t,
 \label{eq:d8-scalar}
\end{equation}
which is the doubly degenerate Painlev\'e III equation.
\end{theorem}
\begin{proof}
After trace removal, the analogues of the affine fields in \eqref{red:affine-fields}, with the half-weight at the ramified finite pole, are
\[
 D=\frac12t_{\infty,1}\partial_{t_{\infty,1}}
   -\frac12t_{X_1,1}\partial_{t_{X_1,1}}-X_1\partial_{X_1},
 \qquad T=-\partial_{X_1}.
\]
Their lifts, obtained from \eqref{eq:d8-evolutions}, satisfy
$D[q]=-q$, $D[\overline p]=\overline p$, $T[q]=-1$ and
$T[\overline p]=0$. Consequently, they annihilate
$t,\check q,\check p$. The inverse base coordinates are
\[
 X_1=-b/a,\qquad \gamma_\infty=a,\qquad \gamma_1=t/a,
 \qquad t_{\infty,1}=2\sqrt a,\qquad t_{X_1,1}=2\sqrt{t/a}.
\]
Thus the two scalar times, $a,b,t$ form a local coordinate system.
In these coordinates $D=a\partial_a$ and $T=a\partial_b$;
in particular, $[D,T]=T$. This proves the quotient statement. The accessory coefficient obeys
$\overline H_{1,2}=\check H_{1,2}$, and
\[
 \overline p\,d(q-X_1)=\check p\,d\check q
                      -\check q\check p\,\frac{da}{a},\qquad
 \frac{d\gamma_1}{\gamma_1}=\frac{dt}{t}-\frac{da}{a}.
\]
Inserting these formulas in \eqref{eq:d8-oneform-identity} cancels all
$da$ terms and gives the exact identity
\begin{equation}
 p\,dq-\mathcal H
   =\check p\,d\check q-H_t\,dt+d\bigl(\varphi(q)\bigr).
 \label{eq:d8-reduced-oneform}
\end{equation}
This proves the Hamiltonian statement, including its canonical correction.
Hamilton's equations give \eqref{eq:d8-reduced-equations}; substituting
$\check p=(t\partial_t\check q-\check q)/(2\check q^2)$ gives
\eqref{eq:d8-scalar}.
\end{proof}
The reduction removes deformation directions, not phase coordinates.
The fixed scalar residue $S_{1,0}$ is factored out with the scalar connection;
it is not varied to zero along an isomonodromic deformation.
For comparison with the classical convention, put
$t=\tau^2/4$ and $\check q(t)=\tau y(\tau)/2$. Then
\[
 y_{\tau\tau}=\frac{y_\tau^2}{y}-\frac{y_\tau}{\tau}
                              +\frac{4y^2-4}{\tau},
\]
so the classical parameters are $(\alpha_{\mathrm{III}},\beta_{\mathrm{III}},
\gamma_{\mathrm{III}},\delta_{\mathrm{III}})=(4,-4,0,0)$. The reduced oper pair is entirely explicit:
\begin{equation}
\begin{aligned}
 \check L(\zeta)
 &=\begin{pmatrix}
 0&1\\[2pt]
 \dfrac t{\zeta^3}+\dfrac{\check H_{1,2}}{\zeta^2}
       +\dfrac{\check p+1}{\zeta}-\dfrac{\check p}{\zeta-\check q}
 &\dfrac1{\zeta-\check q}-\dfrac2\zeta
 \end{pmatrix},\\[4pt]
 \check A_{\partial_t}(\zeta)
 &=\frac1{t(\zeta-\check q)}
 \begin{pmatrix}
 -\check q^2\check p&\check q\zeta\\[2pt]
 \check q\left(1+\dfrac{\check H_{1,2}}\zeta+
                                      \dfrac t{\zeta^2}\right)
 &-\check q^2\check p-\check q
 \end{pmatrix}.
\end{aligned}
\label{eq:d8-reduced-oper}
\end{equation}
Its representative without apparent poles is
\begin{equation}
\begin{aligned}
 \check{\widetilde L}(\zeta)
 &=\begin{pmatrix}
 \dfrac{\check q^2\check p}{\zeta^2}&\dfrac{\zeta-\check q}{\zeta^2}\\[6pt]
 1+\dfrac{\check q^2\check p^2-t/\check q}{\zeta}
        +\dfrac{\check q^3\check p^2}{\zeta^2}
 &-\dfrac{\check q^2\check p}{\zeta^2}
 \end{pmatrix},\ \qquad
 \check{\widetilde A}_{\partial_t}(\zeta)
 =\frac1t\begin{pmatrix}
 -\dfrac{\check q^2\check p}{\zeta}&\dfrac{\check q}{\zeta}\\[6pt]
 \check q-\dfrac{\check q^3\check p^2}{\zeta}
 &\dfrac{\check q^2\check p}{\zeta}
 \end{pmatrix}.
\end{aligned}
\label{eq:d8-reduced-geometric}
\end{equation}
The gauge between the two pairs is the oper gauge. The derivative of that gauge in the time equation is the total derivative
along \eqref{eq:d8-reduced-equations}. Finally, for comparison with Section~4.7 of \cite{AIF_2009__59_7_2611_0}, we keep the position and time and use the momentum $\check q^2\check p$ of that reference. In that reference's
operator convention, the spatial and auxiliary matrices become
\begin{equation}
 C(\zeta)=\frac1{\zeta^2}\begin{pmatrix}0&0\\-\check q&0\end{pmatrix}
 +\frac1\zeta\begin{pmatrix}\check q\check p&-t/\check q\\1&-\check q\check p\end{pmatrix}
 +\begin{pmatrix}0&1\\0&0\end{pmatrix},\qquad
 B(\zeta)=\begin{pmatrix}0&1/\check q\\\check q/(t\zeta)&0\end{pmatrix}.
 \label{eq:d8-literature}
\end{equation}
The explicit wave transformation and Hamiltonian comparison are proved in \autoref{app:d8-comparison}. Thus both the nonlinear equation and the
full Lax pair agree with the doubly degenerate Painlev\'e III system.

\appendix
\renewcommand{\theequation}{\thesection-\arabic{equation}}

\section{Proof of \autoref{ExplicitLoper}} \label{AppendixA}
We begin with $L_{2,2}$, which follows directly from the explicit formula for $\widetilde L_{1,2}$. We denote the trace of the normalized matrix by
\begin{align}
P_1(\lambda):=\operatorname{Tr}\widetilde L(\lambda) = -\sum_{j=1}^{r_\infty-1}t_{\infty,2j}\lambda^{j-1}+ \sum_{s=1}^{n}\sum_{k=0}^{r_s-1} \frac{S_{s,k}}{(\lambda-X_s)^{k+1}},
\end{align}
with $S_{s,k}=t_{X_s^{(1)},k}+t_{X_s^{(2)},k}$ and $\tau=\sum_{s=1}^{n}S_{s,0}$. Since
\begin{align}
\widetilde L_{1,2}(\lambda) = \frac{\prod_{i=1}^{g}(\lambda-q_i)}{\prod_{s=1}^{n}(\lambda-X_s)^{r_s}},    
\end{align}
the companion gauge gives the explicit formula
\begin{align}
    L_{2,2} (\lambda)=P_1(\lambda) +\sum_{i=1}^{g}\frac1{\lambda-q_i}-\sum_{s=1}^{n}\frac{r_s}{\lambda-X_s}.
\end{align}
This determines $L_{2,2}$ completely. Turning our attention to the entry $[2,1]$, we use the local horizontal sections through a Riccati identity. Let \(\psi_1,\psi_2\) be the first components of two independent local horizontal sections, and set $ Y_i=\frac{\psi_i'}{\psi_i},\,\, \Delta=Y_1-Y_2$, and
$M=\frac{Y_1+Y_2}{2}$. We have from the system
\begin{align}
    \psi_i''= L_{2,2} \psi_i'+L_{2,1}\psi_i, \qquad \text{giving} \qquad Y_i'+Y_i^2=L_{2,2}Y_i+L_{2,1}.
\end{align}
Subtracting the equation for $i=2$ from that for $i=1$ gives $\Delta'+(Y_1+Y_2)\Delta= L_{2,2}\Delta$. So,
\begin{align} \label{Firsteqforsecondline}
    L_{2,2}=2M+\frac{\Delta'}{\Delta}, \qquad \text{and consequently} \qquad L_{2,1}=Y_1'-Y_1Y_2-Y_1\frac{\Delta'}{\Delta}. 
\end{align}
Alternatively, one has 
\begin{align} \label{secondeqseconfline}
    M'+M^2+\frac{\Delta^2}{4}=L_{2,2}M+L_{2,1}, \qquad \text{giving} \qquad L_{2,1}=M'-M^2+\frac{\Delta^2}{4} -M\frac{\Delta'}{\Delta}.
\end{align}
The two formulas for $L_{2,1}$ are useful at different poles. These identities also follow from the Wronskian
\begin{align}
    W=\psi_1\psi_2'-\psi_1'\psi_2=-\psi_1\psi_2\Delta, \qquad \frac{W'}W= L_{2,2}.
\end{align}
This is the mechanism used in the companion-gauge computations \cite{marchal2024hamiltonianrepresentationisomonodromicdeformations}. At a finite true pole \(X_s\), let \(z=\lambda-X_s\), \(r=r_s\), and use the abbreviation $t_{i,k}=t_{X_s^{(i)},k}$ throughout this proof. The local formal scalar sections have the form
\begin{align}
    \psi_i(z) = a_i(z)z^{t_{i,0}} \exp\left( -\sum_{k=1}^{r-1}\frac{t_{i,k}}{kz^k} \right), \qquad a_i(0)\neq0.
\end{align}
Here \(a_i\) is a formal power series with nonzero constant term giving the regular part of the local diagonalization. Its logarithmic derivative is regular. The oper gauge transformation preserves the first component of each solution. Thus, we have
\begin{align}
Y_i=T_i+\eta_i, \qquad T_i(z)=\sum_{k=0}^{r-1}\frac{t_{i,k}}{z^{k+1}}, \qquad \eta_i=\frac{a_i'}{a_i}=O(1).    
\end{align}
The leading exponents are distinct here, so
\begin{align}
    \Delta =(t_{1,r-1}-t_{2,r-1})z^{-r}(1+O(z)), \qquad \text{and} \qquad \frac{\Delta'}{\Delta} =-\frac r z+O(1).
\end{align}
Substitution into the formula for $L_{2,1}$ in \eqref{Firsteqforsecondline} gives
\begin{align}
    L_{2,1} &=(T_1'+\eta_1') -(T_1+\eta_1)(T_2+\eta_2) -(T_1+\eta_1)\left(-\frac r z+O(1)\right)  \nonumber  \\
&=-T_1T_2+T_1'+\frac r zT_1+O(z^{-r}).
\end{align}
The error estimate follows because every term involving an unknown regular factor has pole order at most \(r\). Now compute the derivative contribution explicitly:
\begin{align}
T_1' =-\sum_{k=0}^{r-1}(k+1)t_{1,k}z^{-k-2}, \qquad \text{and} \qquad \frac r zT_1 =\sum_{k=0}^{r-1}r\,t_{1,k}z^{-k-2}.    
\end{align}
Therefore, one has
\begin{align}
    T_1'+\frac r zT_1 = \sum_{k=0}^{r-1}(r-k-1)t_{1,k}z^{-k-2}.
\end{align}
The coefficient with \(k=r-1\), which would have produced a pole of order \(r+1\), is zero. Every remaining term has pole order at most \(r\). Hence only the product term contributes to the coefficients of pole order greater than $r$. Expanding this product gives
\begin{align}
    T_1T_2 = \sum_{a=0}^{r-1}\sum_{b=0}^{r-1} t_{1,a}t_{2,b}\,z^{-a-b-2}, \qquad \text{and we set} \qquad
    \Pi_{s,j} = \sum_{\substack{a+b=j-2\\0\leq a,b\leq r_s-1}} t_{X_s^{(1)},a}\,t_{X_s^{(2)},b}.
\end{align}
It follows that
\begin{align}
    L_{2,1}(\lambda) = -\sum_{j=r_s+1}^{2r_s} \frac{\Pi_{s,j}}{(\lambda-X_s)^j} +O\bigl((\lambda-X_s)^{-r_s}\bigr).
\end{align}
This explains precisely why the coefficients of orders \(2r_s,\ldots,r_s+1\) are fixed, whereas the lower \(r_s\) coefficients remain undetermined at this stage. For example, at a simple pole,
\begin{align}
    L_{2,1}(\lambda) = -\frac{t_{X_s^{(1)},0}t_{X_s^{(2)},0}} {(\lambda-X_s)^2} +\frac{H_{s,1}}{\lambda-X_s} +O(1).
\end{align}
At a double pole, we obtain
\begin{align}
     L_{2,1}(\lambda) ={}&-\frac{t_{X_s^{(1)},1}t_{X_s^{(2)},1}} {(\lambda-X_s)^4} -\frac{ t_{X_s^{(1)},1}t_{X_s^{(2)},0} +t_{X_s^{(1)},0}t_{X_s^{(2)},1}} {(\lambda-X_s)^3} \nonumber \\
&+\frac{H_{s,2}}{(\lambda-X_s)^2} +\frac{H_{s,1}}{\lambda-X_s}+O(1).
\end{align}
At infinity, the scalar logarithmic prefactor is needed to obtain the last fixed coefficient correctly. Recall that the logarithmic exponent of the diagonalized vector system is
\begin{align}
\kappa_\infty=\frac14+\frac{\tau}{2}.
\end{align}
Passing through the inverse shearing contributes \(\lambda^{-1/2}\) to the first scalar component. Its exponent is
\begin{align}
    \beta=\kappa_\infty-\frac12=\frac{\tau}{2}-\frac14.
\end{align}
On the cover \(z=\sqrt\lambda\), we may choose the two formal scalar sections as
\begin{align}
    \psi_\pm(\lambda) = c_\pm\lambda^\beta a(\pm z) \exp\left( -\sum_{k=1}^{2m+2}\frac{t_{\infty,k}}k(\pm z)^k \right), \qquad  a(z)=1+ \sum_{k\geq1} a_kz^{-k}.
\end{align}
Set $m=r_\infty-2$. The multiplicative constants do not affect logarithmic derivatives. We separate the derivatives of the exponential factors into their even and odd parts:
\begin{align}
    E(\lambda) =-\frac12\sum_{j=1}^{m+1}
t_{\infty,2j}\lambda^{j-1}, \qquad 
O(\lambda)
=-\frac12\sum_{j=0}^{m}
t_{\infty,2j+1}\lambda^{j-\frac12}.
\end{align}
As before, we obtain
\begin{align}
    Y_\pm = E\pm O+\frac{\beta}{\lambda} +\partial_\lambda\log a(\pm z).
\end{align}
It is useful to check the first terms of the regular contribution:
\[
\log a(z)
=a_1z^{-1}
+\left(a_2-\frac{a_1^2}{2}\right)z^{-2}
+O(z^{-3}),
\]
so, using \(\partial_\lambda=(2z)^{-1}\partial_z\),
\[
\partial_\lambda\log a(z)
=
-\frac{a_1}{2}\lambda^{-3/2}
-\left(a_2-\frac{a_1^2}{2}\right)\lambda^{-2}
+O(\lambda^{-5/2}).
\]
The term of order \(\lambda^{-3/2}\) changes sign under \(z\mapsto-z\). Consequently,
\begin{align}
    M=E+\frac{\beta}{\lambda}+O(\lambda^{-2}), \qquad \Delta=2O+O(\lambda^{-3/2}).
\end{align}
The stronger error \(O(\lambda^{-2})\) in \(M\) is a consequence of this parity cancellation. Since \(t_{\infty,2m+1}\neq0\),
\begin{align}
\Delta = -t_{\infty,2m+1}\lambda^{m-\frac12} \left(1+O(\lambda^{-1})\right), \qquad \text{and hence} \qquad  \frac{\Delta'}{\Delta}
=
\frac{m-\frac12}{\lambda}+O(\lambda^{-2}).
\end{align}
We now expand the four terms in \eqref{secondeqseconfline}, retaining every contribution down to order \(\lambda^{m-1}\):
\begin{align}
    M'=&E'+O(\lambda^{m-2}), \qquad  -M^2 =-E^2-\frac{2\beta E}{\lambda} +O(\lambda^{m-2}), \nonumber \\
\frac{\Delta^2}{4} =&O^2+O(\lambda^{m-2}), \qquad -M\frac{\Delta'}{\Delta} = -\left(m-\frac12\right)\frac{E}{\lambda} +O(\lambda^{m-2}).
\end{align}
It follows that
\begin{align}
    L_{2,1} = -E^2+O^2 +E' -\left(2\beta+m-\frac12\right)\frac{E}{\lambda} +O(\lambda^{m-2}).
\end{align}
Write the leading coefficient of \(E\) as
\begin{align}
    E=e_m\lambda^m+O(\lambda^{m-1}), \qquad e_m=-\frac12t_{\infty,2m+2}.
\end{align}
The coefficient of \(\lambda^{m-1}\) in the derivative correction is
\begin{align}
    m e_m-\left(2\beta+m-\frac12\right)e_m &=\left(\frac12-2\beta\right)e_m \nonumber   \\
&=(1-\tau)\left(-\frac12t_{\infty,2m+2}\right) \nonumber   \\
&=\frac{\tau-1}{2}t_{\infty,2m+2}.
\end{align}
Thus
\begin{align}
    L_{2,1}(\lambda) = -\bigl(E(\lambda)^2-O(\lambda)^2\bigr) +\frac{\tau-1}{2}t_{\infty,2m+2}\lambda^{m-1} +O(\lambda^{m-2}).
\end{align}
To write the coefficients explicitly, observe that
\begin{align}
    E+O=-\frac12\sum_{a=1}^{2m+2} t_{\infty,a}\lambda^{a/2-1}, \qquad 
E-O=-\frac12\sum_{b=1}^{2m+2} (-1)^b t_{\infty,b}\lambda^{b/2-1}.
\end{align}
Their product has only integer powers, because the mixed-parity terms cancel. Define
\begin{align}
    \Pi_{\infty,k} = \frac14 \sum_{\substack{a+b=2k+4\\1\leq a,b\leq2m+2}} (-1)^b t_{\infty,a}t_{\infty,b}.
\end{align}
This gives
\begin{align}
    L_{2,1}(\lambda)= -\sum_{k=m-1}^{2m}\Pi_{\infty,k}\lambda^k +\frac{\tau-1}{2}t_{\infty,2m+2}\lambda^{m-1} +O(\lambda^{m-2}).
\end{align}
For instance,
\begin{align}
    \Pi_{\infty,2m}=\frac14t_{\infty,2m+2}^2,
\end{align}
and, for \(m\geq1\),
\begin{align}
    \Pi_{\infty,2m-1} =\frac12t_{\infty,2m+2}t_{\infty,2m} -\frac14t_{\infty,2m+1}^2.
\end{align}
At an apparent point \(q_i\), the original matrix \(\widetilde L\) is holomorphic and its entry $\widetilde L_{1,2}$ has a simple zero there. Hence
\begin{align}
    L_{2,2}(\lambda)=\frac1{\lambda-q_i}+O(1), \qquad L_{2,1}(\lambda)=-\frac{p_i}{\lambda-q_i}+O(1).
\end{align}
In particular, there is no double pole at an apparent point. We can now assemble the global rational contribution. For \(r_\infty\geq3\) (equivalently, \(m\geq1\)), the result is
\begin{align}
L_{2,1}(\lambda)={}&
-\sum_{k=m-1}^{2m}\Pi_{\infty,k}\lambda^k
+\frac{\tau-1}{2}t_{\infty,2m+2}\lambda^{m-1} -\sum_s\sum_{j=r_s+1}^{2r_s} \nonumber
\frac{\Pi_{s,j}}{(\lambda-X_s)^j}\\
&+\sum_{k=0}^{m-2}H_{\infty,k}\lambda^k
+\sum_s\sum_{k=1}^{r_s}
\frac{H_{s,k}}{(\lambda-X_s)^k}
-\sum_i\frac{p_i}{\lambda-q_i}.
\end{align}
The polynomial sum involving \(H_{\infty,k}\) is empty when \(m=1\). The number of undetermined coefficients is
\begin{align}
    (m-1)+\sum_s r_s=m+d-1=g.
\end{align}
For \(r_\infty=2\), or \(m=0\), the expansion reads
\begin{align} 
    L_{2,1}(\lambda) =-\frac14t_{\infty,2}^2 +\frac{\chi}{\lambda} +O(\lambda^{-2}), \qquad \text{where} \qquad  \chi=
\frac14t_{\infty,1}^2 +\frac{\tau-1}{2}t_{\infty,2}.
\end{align}
The global expression is
\begin{align}
    L_{2,1}(\lambda)= -\frac14t_{\infty,2}^2 -\sum_s\sum_{j=r_s+1}^{2r_s} \frac{\Pi_{s,j}}{(\lambda-X_s)^j} +\sum_s\sum_{k=1}^{r_s} \frac{H_{s,k}}{(\lambda-X_s)^k} -\sum_i\frac{p_i}{\lambda-q_i}.
\end{align}
The coefficient of \(\lambda^{-1}\) in the expansion of $L_{2,1}$ at infinity is $\sum_s H_{s,1}-\sum_i p_i$. Consequently,
\begin{align}
    \sum_sH_{s,1}=\sum_i p_i+\chi.
\end{align}
There are \(d\) coefficients and one relation, leaving \(d-1=g\) independent accessory coefficients. The prescribed \(\chi/\lambda\) asymptotic is implemented by this relation on residues. The remaining coefficients are determined by the apparent-singularity conditions. In fact, we may write the expressions above as
\begin{align}
    L_{2,1}=F+J-\sum_i\frac{p_i}{\lambda-q_i}, \qquad L_{2,2}=B+\sum_i\frac1{\lambda-q_i},
\end{align}
where \(F\) contains the already determined terms, $B=P_1-\sum_s\frac{r_s}{\lambda-X_s}$, and \(J\) contains the accessory coefficients.

\section{Proof of \autoref{AuxiliaryMatrixProp}} \label{appendixB}
For the reader's convenience, we recall that we work in the oper gauge
\begin{align}
    \partial_\lambda\Psi=L\Psi, \qquad L=\begin{pmatrix}0&1\\ L_{2,1} & L_{2,2} \end{pmatrix},
\qquad \mathcal{L}_{\boldsymbol{\alpha}}\Psi=A_{\boldsymbol{\alpha}}  \Psi,
\end{align}
Throughout the proof, we fix as before $m=r_\infty-2,\,\, d=\sum_s r_s$, and $g=m+d-1$. We also set $Q(\lambda)=\prod_{i=1}^g(\lambda-q_i)$, and $ \mathcal D(\lambda)=\prod_s(\lambda-X_s)^{r_s}$. To shorten the notation in the proof, we set 
\begin{align}
    t_{s,i,k}=t_{X_s^{(i)},k}, \qquad \mathcal{L}_{\boldsymbol{\alpha}} t_{\infty,k}=\alpha_{\infty,k}, \qquad \mathcal{L}_{\boldsymbol{\alpha}} t_{s,i,k}=\alpha_{s,i,k}, \qquad \mathcal{L}_{\boldsymbol{\alpha}} X_s=\xi_s.
\end{align}
Note that all monodromy data remain constant along the deformation directions. We use local fundamental matrices compatible with the isomonodromic deformation: their connection matrices are constant along $\mathcal{L}_{\boldsymbol{\alpha}}$. As discussed when evaluating the compatibility condition, only the first row of \(A_{\boldsymbol{\alpha}}\) needs to be reconstructed. Write for simplicity
\begin{align}
  h=\left[A_{\boldsymbol{\alpha}}(\lambda)\right]_{1,1}, \qquad f=\left[A_{\boldsymbol{\alpha}}(\lambda)\right]_{1,2}.
\end{align}
In fact, the construction reduces to finding two rational functions \(f\) and \(h\) since, in the companion gauge,
\begin{align}
A_{\boldsymbol{\alpha}}= \begin{pmatrix} h&f\\ h'+f L_{2,1} &h+f'+fL_{2,2} \end{pmatrix}.
\end{align}
Here $h'=\partial_\lambda h$ and $f'=\partial_\lambda f$. For two independent local scalar horizontal sections, we introduce
\begin{align}
    Y_i=\frac{\psi_i'}{\psi_i}, \qquad Z_i=\frac{\mathcal{L}_{\boldsymbol{\alpha}}
    \psi_i}{\psi_i}.
\end{align}
The entries of the first row satisfy
\begin{align} \label{auxiliaryentries}
    f=\frac{Z_1-Z_2}{Y_1-Y_2}, \qquad h=\frac{Z_1+Z_2}{2} -f\frac{Y_1+Y_2}{2}.
\end{align}

These are the Wronskian identities of \cite{marchal2024hamiltonianrepresentationisomonodromicdeformations}. We now expand them at each type of point. At a finite pole \(X_s\), put $z=\lambda-X_s, \,\,r=r_s$. The scalar formal sections have the form
\begin{align}
    \psi_i(z) = a_i(z)z^{t_{s,i,0}} \exp\left( -\sum_{k=1}^{r-1}\frac{t_{s,i,k}}{kz^k} \right), \qquad a_i(0)\neq0.
\end{align}
As before, set $T_i(z)=\sum_{k=0}^{r-1}t_{s,i,k}z^{-k-1}$. Then $Y_i=T_i+O(1)$. A direct computation shows that 
\begin{align}
    Z_i = -\xi_sT_i -\sum_{k=1}^{r-1}\frac{\alpha_{s,i,k}}{kz^k} +O(1).
\end{align}
Now we introduce the differences
\begin{align}
    \Delta t_{s,k}=t_{s,1,k}-t_{s,2,k}, \qquad \Delta\alpha_{s,k}=\alpha_{s,1,k}-\alpha_{s,2,k}.
\end{align}
Then
\begin{align}
    Y_1-Y_2 = \sum_{k=0}^{r-1}\Delta t_{s,k}z^{-k-1}+O(1), \qquad Z_1-Z_2 = -\xi_s\sum_{k=0}^{r-1}\Delta t_{s,k}z^{-k-1} -\sum_{k=1}^{r-1}\frac{\Delta\alpha_{s,k}}{kz^k} +O(1).
\end{align}
Since \(\Delta t_{s,r-1}\neq0\), \(f\) is regular at \(X_s\), with $f(X_s)=-\xi_s$. Write its Taylor expansion as 
\begin{align}
    f(\lambda) = -\xi_s+\sum_{j=1}^{r-1}\nu_{s,j}z^j+O(z^r).
\end{align}
The identity \(f(Y_1-Y_2)=Z_1-Z_2\) becomes
\begin{align}
    \left(\sum_{j=1}^{r-1}\nu_{s,j}z^j\right) \left(\sum_{\ell=0}^{r-1}\Delta t_{s,\ell}z^{-\ell-1}\right) = -\sum_{k=1}^{r-1}\frac{\Delta\alpha_{s,k}}{kz^k} +O(1).
\end{align} 
To obtain the coefficient of \(z^{-k}\), we require $j-\ell-1=-k,\,\,\text{that is,}\,\,\, \ell=k+j-1$. Therefore, 
\begin{align}
    \sum_{j=1}^{r-k} \Delta t_{s,k+j-1}\nu_{s,j} = -\frac{\Delta\alpha_{s,k}}k, \qquad k=r-1,\ldots,1.
\end{align}
This is a triangular system. Its first two equations, valid for $r\geq2$ and $r\geq3$, respectively, are
\begin{align}
    \Delta t_{s,r-1}\nu_{s,1} = -\frac{\Delta\alpha_{s,r-1}}{r-1}, \qquad  \Delta t_{s,r-2}\nu_{s,1} +\Delta t_{s,r-1}\nu_{s,2} = -\frac{\Delta\alpha_{s,r-2}}{r-2},
\end{align}
so for $r\geq2$ we have
\begin{align}
    \nu_{s,1} = -\frac{\Delta\alpha_{s,r-1}} {(r-1)\Delta t_{s,r-1}}.
\end{align}
Thus, at a simple pole, the only prescribed coefficient is \(f(X_s)=-\xi_s\). At a double pole,  $f(X_s)=-\xi_s$, and $f'(X_s)=-\frac{\Delta\alpha_{s,1}}{\Delta t_{s,1}}$. At a pole of order \(r_s\), the equations for the coefficients determine the Taylor coefficients through degree \(r_s-1\). 

\medskip

At infinity, the scalar formal sections have the asymptotics
\begin{align}
    \psi_\pm(\lambda) = c_\pm\lambda^\beta \bigl(1+O(\lambda^{-1/2})\bigr) \exp\left( -\sum_{k=1}^{2m+2} \frac{t_{\infty,k}}k(\pm\sqrt\lambda)^k \right).
\end{align}
In this case, we obtain
\begin{align}
 Y_\pm =&  -\frac12\sum_{k=1}^{2m+2} (\pm1)^k t_{\infty,k}\lambda^{k/2-1} +\frac{\beta}{\lambda} +O(\lambda^{-3/2}), \nonumber \\
 Z_\pm =& -\sum_{k=1}^{2m+2} \frac{(\pm1)^k\alpha_{\infty,k}}k\lambda^{k/2} +O(1).
\end{align}
Subtracting eliminates all the even times 
\begin{align}
    Y_+-Y_- = -\sum_{j=0}^{m}t_{\infty,2j+1}\lambda^{j-1/2}
+O(\lambda^{-3/2}), \nonumber \\ 
Z_+-Z_- = -2\sum_{j=0}^{m} \frac{\alpha_{\infty,2j+1}}{2j+1}\lambda^{j+1/2} +O(1).
\end{align}
We proceed by defining the polynomials
\begin{align}
    T_\infty(\lambda) =\sum_{j=0}^{m}t_{\infty,2j+1}\lambda^j, \qquad
B_{\boldsymbol\alpha}(\lambda) =\sum_{j=0}^{m} \frac{\alpha_{\infty,2j+1}}{2j+1}\lambda^j \,
\end{align}
in terms of which we write
\begin{align}
Y_+-Y_-=-\lambda^{-1/2}T_\infty+O(\lambda^{-3/2}), \qquad
Z_+-Z_-=-2\lambda^{1/2}B_{\boldsymbol\alpha}+O(1).
\end{align}
Their quotient first shows \(f=O(\lambda)\). Multiplying the identity \(f(Y_+-Y_-)=Z_+-Z_-\) by \(-\lambda^{1/2}\) gives $fT_\infty-2\lambda B_{\boldsymbol\alpha}=O(\lambda^{1/2})$. The left-hand side is rational in \(\lambda\). Its Laurent expansion has integer powers, so this estimate improves to \(O(1)\). Therefore
\begin{align}
    fT_\infty=2\lambda B_{\boldsymbol\alpha}+O(1), \qquad f=\frac{2\lambda B_{\boldsymbol\alpha}}{T_\infty}+O(\lambda^{-m}).
\end{align}
To obtain explicit formulas for the prescribed coefficients at infinity, write
\begin{align}
    f(\lambda) = \sum_{k=-1}^{m-1}\nu_{\infty,k}\lambda^{-k} +O(\lambda^{-m}).
\end{align}
Let \(K=2m+1\). Comparing the coefficients of \(\lambda^{m+1},\lambda^m,\ldots,\lambda\) gives 
\begin{align}
    \sum_{j=0}^{\ell} t_{\infty,K-2j}\, \nu_{\infty,\ell-j-1} = \frac{2\alpha_{\infty,K-2\ell}}{K-2\ell}, \qquad \ell=0,\ldots,m.
\end{align}
The first three equations, valid for $m\geq0$, $m\geq1$ and $m\geq2$, respectively, are
\begin{align}
t_{\infty,K}\nu_{\infty,-1} &=\frac{2\alpha_{\infty,K}}K, \qquad t_{\infty,K-2}\nu_{\infty,-1} +t_{\infty,K}\nu_{\infty,0}
=\frac{2\alpha_{\infty,K-2}}{K-2}, \nonumber \\
t_{\infty,K-4}\nu_{\infty,-1} &+t_{\infty,K-2}\nu_{\infty,0}
+t_{\infty,K}\nu_{\infty,1}
=\frac{2\alpha_{\infty,K-4}}{K-4}.
\end{align}
Since \(t_{\infty,K}\neq0\), these determine $\nu_{\infty,k}$ for $-1\leq k\leq m-1$. In particular,
\begin{align}
    u:=\nu_{\infty,-1} =\frac{2\alpha_{\infty,K}}{K\,t_{\infty,K}}.
\end{align}
For \(m\geq1\), 
\begin{align}
    v:=\nu_{\infty,0} = \frac1{t_{\infty,K}} \left[ \frac{2\alpha_{\infty,K-2}}{K-2} -t_{\infty,K-2}u \right].
\end{align}
For \(r_\infty=2\), we have \(m=0\), and the expansion says only
\begin{align}
    f(\lambda)=u\lambda+O(1), \qquad u=\frac{2\alpha_{\infty,1}}{t_{\infty,1}}.
\end{align}
The constant term \(v\) is then determined by the finite-pole conditions, rather than by the infinity expansion. We next determine the possible apparent poles of \(f\) and \(h\). In fact, we have 
\begin{align}
    f=\frac{(\widetilde A_{\boldsymbol\alpha})_{1,2}} {\widetilde{L}_{1,2}}, \qquad h=(\widetilde A_{\boldsymbol\alpha})_{1,1}-  {\widetilde{L}_{1,1}}f.
\end{align}
The original auxiliary matrix is holomorphic at the apparent points. Since $ {\widetilde{L}_{1,2}}$ has simple zeros there, \(f\) has at most simple poles. If
\begin{align}
\mu_i=\operatorname*{Res}_{\lambda=q_i}f(\lambda)\,d\lambda,  \qquad \text{then} \qquad \operatorname*{Res}_{\lambda=q_i}h(\lambda)\,d\lambda=-p_i\mu_i. 
\end{align}
This is simply due to the definition of the dual coordinates. Combining this with regularity of \(f\) at every true finite pole and its linear growth at infinity gives
\begin{align}
    f(\lambda)=u\lambda+v+\sum_{i=1}^g\frac{\mu_i}{\lambda-q_i}.
\end{align}
The coefficients \(v,\mu_i\) are determined explicitly by the local conditions. At infinity,
\begin{align}
    \sum_i\mu_iq_i^{k-1}=\nu_{\infty,k}, \qquad k=1,\ldots,m-1,
\end{align}
and at \(X_s\), 
\begin{align}
(uX_s+v)\delta_{j0}+u\delta_{j1} +(-1)^j\sum_i\frac{\mu_i}{(X_s-q_i)^{j+1}} =\nu_{s,j}, \quad j=0,\ldots,r_s-1,    
\end{align}
where \(\nu_{s,0}=-\xi_s\). For \(m\geq1\), \(u,v\) are already known, and there are $(m-1)+d=g$ equations for the \(g\) residues. For \(m=0\), \(u\) is known and the \(d=g+1\) finite conditions determine \(v,\mu_1,\ldots,\mu_g\). Uniqueness follows since the difference of two candidates has the form \(N/Q\). The condition at infinity gives
\[
\deg N\leq g-m=d-1.
\]
The common finite Taylor coefficients imply that \(N\) is divisible by \(\mathcal D\), which has degree \(d\). Thus \(N=0\). 

\medskip

We now compute \(h=(A_{\boldsymbol\alpha})_{1,1}\), using the second identity in \eqref{auxiliaryentries}. At a finite pole, introduce the sums $S_{s,k}=t_{s,1,k}+t_{s,2,k}$ and $E_{s,k}=\alpha_{s,1,k}+\alpha_{s,2,k}$. Then, we have
\begin{align}
    Y_1+Y_2 = \sum_{\ell=0}^{r-1}S_{s,\ell}z^{-\ell-1}+O(1), \qquad  Z_1+Z_2 = -\xi_s\sum_{\ell=0}^{r-1}S_{s,\ell}z^{-\ell-1} -\sum_{k=1}^{r-1}\frac{E_{s,k}}{kz^k} +O(1).
\end{align}
Then, 
\begin{align}
    2h = -\sum_{k=1}^{r-1}\frac{E_{s,k}}{kz^k} -(f+\xi_s)\sum_{\ell=0}^{r-1}S_{s,\ell}z^{-\ell-1} +O(1).
\end{align}
Because \(f+\xi_s=O(z)\), the pole of \(h\) has order at most \(r-1\). For $1\leq k\leq r_s-1$, expansion gives
\begin{align}
h(\lambda) = \sum_{k=1}^{r_s-1} \frac{c_{s,k}}{(\lambda-X_s)^k}+O(1),  \qquad \text{where} \quad c_{s,k} = -\frac{E_{s,k}}{2k} -\frac12\sum_{j=1}^{r_s-k} S_{s,k+j-1}\nu_{s,j}.
\end{align}
Thus \(h\) is regular at a simple true pole. At a double pole, its residue is
\begin{align}
    c_{s,1} = -\frac{\alpha_{s,1,1}+\alpha_{s,2,1}}2 +\frac{t_{s,1,1}+t_{s,2,1}}2 \frac{\Delta\alpha_{s,1}}{\Delta t_{s,1}}, \qquad \text{or} \qquad 
    c_{s,1} = \frac{ t_{s,2,1}\alpha_{s,1,1} -t_{s,1,1}\alpha_{s,2,1}} {t_{s,1,1}-t_{s,2,1}}.
\end{align}
At infinity, the previous computation provides 
\begin{align}
    \frac{Y_++Y_-}{2} = -\frac12\sum_{j=1}^{m+1}t_{\infty,2j}\lambda^{j-1} +\frac{\beta}{\lambda} +O(\lambda^{-2}), \qquad \frac{Z_++Z_-}{2} = -\sum_{j=1}^{m+1} \frac{\alpha_{\infty,2j}}{2j}\lambda^j +\zeta_{\boldsymbol\alpha}+O(\lambda^{-1/2}),
\end{align}
where we have $\zeta_{\boldsymbol\alpha}=\frac12\mathcal L_{\boldsymbol\alpha}\log(c_+c_-)$. Substituting these expressions into the second identity in \eqref{auxiliaryentries} gives 
\begin{align}
h=& -\sum_{j=1}^{m+1} \frac{\alpha_{\infty,2j}}{2j}\lambda^j +\frac f2\sum_{j=1}^{m+1}t_{\infty,2j}\lambda^{j-1} +\zeta_{\boldsymbol\alpha}-\frac{\beta f}{\lambda} +O(\lambda^{-1/2}).
\end{align}
The term \(-\beta f/\lambda\) contributes no positive power of \(\lambda\). In the product involving \(f\), the coefficient of \(\lambda^k\) comes from $\lambda^{j-1}\lambda^{-\ell}$, and thus $\ell=j-k-1$. Hence the positive polynomial coefficients are
\begin{align}
    c_{\infty,k} = -\frac{\alpha_{\infty,2k}}{2k} +\frac12\sum_{j=k}^{m+1} t_{\infty,2j}\nu_{\infty,j-k-1}, \qquad k=1,\ldots,m+1.
\end{align}
Only the already prescribed infinity coefficients \(\nu_{\infty,-1},\ldots,\nu_{\infty,m-1}\) occur here. This explains why \((A_{\boldsymbol\alpha})_{1,1}\) may have degree \(m+1=r_\infty-1\). Combining the polynomial part with the principal parts at the finite true and apparent poles, we obtain
\begin{align}
    h(\lambda) = C_{\boldsymbol\alpha}(\lambda)+c_{\boldsymbol\alpha,0} -\sum_{i=1}^g\frac{\mu_i p_i}{\lambda-q_i},
\end{align}
where
\begin{align}
    C_{\boldsymbol\alpha}(\lambda)= \sum_{k=1}^{m+1}c_{\infty,k}\lambda^k + \sum_s\sum_{k=1}^{r_s-1} \frac{c_{s,k}}{(\lambda-X_s)^k}.
\end{align}
The coefficients of \(C_{\boldsymbol\alpha}\) depend only on the deformation direction and the base parameters. The remaining scalar \(c_{\boldsymbol\alpha,0}\) requires a normalization.
For completeness, we can determine that scalar explicitly by fixing $\det\widetilde\Psi=e^{\Phi_{\det}}$, with
\begin{align}
    \Phi_{\det}(\lambda) =&-\sum_{j=1}^{m+1}
\frac{t_{\infty,2j}}j\lambda^j  -\sum_s\sum_{k=1}^{r_s-1}
\frac{S_{s,k}}{k(\lambda-X_s)^k}
+\sum_sS_{s,0}\log(\lambda-X_s).
\end{align}
By construction, $\Phi_{\det}'(\lambda)=P_1(\lambda)$. In the oper gauge, the Wronskian is $W=\det\Psi=\frac{Q}{\mathcal D}\,e^{\Phi_{\det}}$. At infinity, this gives
\begin{align}
    \frac{Q}{\mathcal D}\sim\lambda^{m-1}, \qquad e^{\Phi_{\det}} \sim \lambda^\tau \exp\left(-\sum_{j=1}^{m+1} \frac{t_{\infty,2j}}j\lambda^j\right).
\end{align}
On the other hand, $W=\psi_+\psi_-(Y_--Y_+)$. Using $Y_--Y_+\sim t_{\infty,K}\lambda^{m-1/2}$ and $2\beta=\tau-\frac12$, we obtain the leading asymptotic
\begin{align}
    W\sim t_{\infty,K}c_+c_-\, \lambda^{\tau+m-1} \exp\left(-\sum_{j=1}^{m+1} \frac{t_{\infty,2j}}j\lambda^j\right).
\end{align}
A direct comparison thus gives $t_{\infty,K}c_+c_-=1$. It follows that  $\zeta_{\boldsymbol\alpha} =-\frac{\alpha_{\infty,K}}{2t_{\infty,K}} =-\frac K4u$. Substitution gives 
\begin{align}
    c_{\boldsymbol\alpha,0} &= \frac12\sum_{j=1}^{m+1} t_{\infty,2j}\nu_{\infty,j-1}
-\left(\beta+\frac K4\right)u \nonumber \\ &= \frac12\sum_{j=1}^{m+1}  t_{\infty,2j}\nu_{\infty,j-1}
-\frac{\tau+m}{2}u.
\end{align}
Thus, with our determinant normalization,
\begin{align}
    c_{\boldsymbol{\alpha},0} = \frac12\sum_{j=1}^{m+1} t_{\infty,2j}\nu_{\infty,j-1} -\frac{\tau+m}{2}\nu_{\infty,-1}.
\end{align}
For this formula, the further coefficients are read from the globally reconstructed \(f\). In particular, \(c_{\boldsymbol\alpha,0}\) can depend on the apparent coordinates. If the fundamental matrix is instead multiplied by a scalar \(\rho\) independent of \(\lambda\), then $A_{\boldsymbol{\alpha}}\longmapsto A_{\boldsymbol{\alpha}} + (\mathcal L_{\boldsymbol\alpha}\log\rho)\,I_2$. This is precisely the remaining scalar-normalization freedom. This completes the proof of the expansion in \autoref{AuxiliaryMatrixProp}.

\section{Proof of \autoref{ThmHam}} \label{AppendixC}

Throughout the proof, a prime denotes differentiation in $\lambda$. In particular, $(\partial_{q_i}J)(q_j)$ means that $J$ is
first differentiated with respect to $q_i$ at fixed $\lambda$ and then
evaluated at $\lambda=q_j$; consequently,
\[
 \partial_{q_i}\bigl[J(q_i)\bigr]
       =(\partial_{q_i}J)(q_i)+J'(q_i).
\]

We first record the phase dependence of the auxiliary coefficients.
The difference of two solutions has denominator $Q$, and its numerator
has degree at most $g-m=\sum_s r_s-1$. The finite-pole conditions imply
that this numerator is divisible by $D$, whose degree is
$\sum_s r_s$. The difference therefore vanishes. Since the interpolation
conditions contain no momenta, their unique solution is independent
of $p$. Moreover, $u$ is prescribed at infinity for every $m$, and $v$
is prescribed there for $m\geq1$. Hence
\begin{equation}
\label{eq:ham-auxiliary-dependence}
 \partial_{p_i}\mu_j=\partial_{p_i}v=0,\qquad
 \partial_{q_i}u=\partial_{p_i}u=0,\qquad
 \partial_{q_i}v=0\qquad(m\geq1).
\end{equation}
Similarly we have $\partial_{q_i}C_\alpha=\partial_{p_i}C_\alpha=0$ at fixed $\lambda$. The two nontrivial scalar compatibility equations are
\begin{equation}
\label{eq:ham-scalar-compatibility}
\begin{aligned}
 \mathcal L_{\boldsymbol\alpha}[L_{2,2}]
   &=
   \partial_\lambda^2(A_{\boldsymbol\alpha})_{1,2}
   +2\partial_\lambda(A_{\boldsymbol\alpha})_{1,1}
   +\partial_\lambda\bigl((A_{\boldsymbol\alpha})_{1,2}L_{2,2}\bigr),\\
 \mathcal L_{\boldsymbol\alpha}[L_{2,1}]
   &=
   \partial_\lambda^2(A_{\boldsymbol\alpha})_{1,1}
   +2L_{2,1}\partial_\lambda(A_{\boldsymbol\alpha})_{1,2}
   +(A_{\boldsymbol\alpha})_{1,2}\partial_\lambda L_{2,1}
   -L_{2,2}\partial_\lambda(A_{\boldsymbol\alpha})_{1,1}.
\end{aligned}
\end{equation}
The coefficient of $(\lambda-q_i)^{-2}$ in the first
equation gives
\begin{equation}
\label{eq:ham-q-evolution}
 \mathcal L_{\boldsymbol\alpha}[q_i]
 =\mu_i\bigl(2p_i-B(q_i)\bigr)-uq_i-v
       -\sum_{j\neq i}\frac{\mu_i+\mu_j}{q_i-q_j}.
\end{equation}
For the second equation, its double-pole coefficient is
\[
\begin{aligned}
 -p_i\mathcal L_{\boldsymbol\alpha}[q_i]
 ={}&p_i\left(uq_i+v+\sum_{j\neq i}\frac{\mu_j}{q_i-q_j}\right)\\
 &-2\mu_i\left(F(q_i)+J(q_i)
                       -\sum_{j\neq i}\frac{p_j}{q_i-q_j}\right)
 -\mu_ip_i\left(B(q_i)+\sum_{j\neq i}\frac1{q_i-q_j}\right).
\end{aligned}
\]
Eliminating $\mathcal L_{\boldsymbol\alpha}[q_i]$ therefore yields
\[
 \mu_i\left[
 J(q_i)-p_i^2+B(q_i)p_i+F(q_i)
       -\sum_{j\neq i}\frac{p_j-p_i}{q_i-q_j}\right]=0.
\]
To remove the factor $\mu_i$ without any restriction,
consider the deformation whose only nonzero component is
$\alpha_{\infty,1}=1$. For this direction, the prescribed finite jets
vanish, and the infinity expansion is
\[
 (A_{\boldsymbol\alpha})_{1,2}(\lambda)
       =\frac{2}{t_{\infty,2m+1}}\lambda^{1-m}
                            +O(\lambda^{-m}).
\]
Thus $Q(A_{\boldsymbol\alpha})_{1,2}$ is a polynomial divisible by $D$,
of degree at most $\deg D$. Matching provides
\[
 (A_{\boldsymbol\alpha})_{1,2}(\lambda)
       =\frac{2D(\lambda)}{t_{\infty,2m+1}Q(\lambda)},
 \qquad
 \mu_i=\frac{2D(q_i)}{t_{\infty,2m+1}Q'(q_i)}\neq0.
\]
The expression in brackets depends only on $L$, not on the deformation
direction. Compatibility in this direction consequently proves
\begin{equation}
\label{eq:ham-accessory-values}
 J(q_i)=p_i^2-B(q_i)p_i-F(q_i)
              +\sum_{j\neq i}\frac{p_j-p_i}{q_i-q_j}.
\end{equation}
For $m\geq1$, these identities determine $J$ uniquely. For $m=0$, one must also use the constraint \eqref{eq:infinity-accessory-constraint}. Polynomial interpolation also shows
that the accessory coefficients are rational functions of the phase
coordinates. Returning to an arbitrary deformation direction, we have 
\begin{equation}
\label{eq:ham-p-evolution}
\begin{aligned}
 \mathcal L_{\boldsymbol\alpha}[p_i]
 ={}&\mu_i\bigl(p_iB'(q_i)+F'(q_i)+J'(q_i)\bigr)
                       +up_i+C_\alpha'(q_i) 
  +\sum_{j\neq i}
       \frac{(\mu_i+\mu_j)(p_j-p_i)}{(q_i-q_j)^2}.
\end{aligned}
\end{equation}
We verify that the Hamiltonian generates
\eqref{eq:ham-q-evolution} and \eqref{eq:ham-p-evolution}. We apply the residue theorem to the differential
$(A_{\boldsymbol\alpha})_{1,2}(\lambda)J(\lambda)\,d\lambda$.
Its residues at $q_i$ and $X_s$ are, respectively,
$\mu_iJ(q_i)$ and $\sum_{k=1}^{r_s}\nu_{s,k-1}H_{s,k}$. At infinity, we use
\[
 J(\lambda)=\sum_{k=0}^{m-2}H_{\infty,k}\lambda^k
       +\frac{\sum_sH_{s,1}}{\lambda}
       +\frac{\sum_s(X_sH_{s,1}+H_{s,2})}{\lambda^2}
       +O(\lambda^{-3}).
\]
The residue at infinity is the negative of the coefficient of
$\lambda^{-1}$ in the product. Consequently,
\begin{equation}
\label{eq:ham-residue-AJ}
\begin{aligned}
 \sum_i\mu_iJ(q_i)
 ={}&\sum_{k=0}^{m-2}\nu_{\infty,k+1}H_{\infty,k}
      -\sum_s\sum_{k=1}^{r_s}\nu_{s,k-1}H_{s,k}\\
 &+u\sum_s(X_sH_{s,1}+H_{s,2})+v\sum_sH_{s,1}.
\end{aligned}
\end{equation}
Using $\nu_{s,0}=-\alpha_{X_s}$, the proposed Hamiltonian can therefore be rewritten as
\begin{equation}
\label{eq:ham-compact}
 \operatorname{Ham}^{(\boldsymbol\alpha)}
   =\sum_j\mu_jJ(q_j)-\sum_j(uq_j+v)p_j
                   -\sum_jC_\alpha(q_j)-\varepsilon\chi v.
\end{equation}
Differentiating \eqref{eq:ham-accessory-values} with respect to $p_i$
gives
\[
 (\partial_{p_i}J)(q_i)
       =2p_i-B(q_i)-\sum_{j\neq i}\frac1{q_i-q_j},
 \qquad
 (\partial_{p_i}J)(q_j)=\frac1{q_j-q_i}\quad(j\neq i).
\]
Since the auxiliary coefficients and $C_\alpha$ are independent of the
momenta, \eqref{eq:ham-compact} implies
\[
 \partial_{p_i}\operatorname{Ham}^{(\boldsymbol\alpha)}
       =\mu_i\bigl(2p_i-B(q_i)\bigr)-uq_i-v
                   -\sum_{j\neq i}\frac{\mu_i+\mu_j}{q_i-q_j}
       =\mathcal L_{\boldsymbol\alpha}[q_i].
\]
For the derivatives with respect to $q_i$, we must also differentiate
$\mu_j$ and, when $m=0$, $v$. Differentiating the prescribed expansions at fixed deformation parameters yields
\[
 \partial_{q_i}(A_{\boldsymbol\alpha})_{1,2}(\lambda)
        =O((\lambda-X_s)^{r_s})\quad(\lambda\longrightarrow X_s),
 \qquad
 \partial_{q_i}(A_{\boldsymbol\alpha})_{1,2}(\lambda)
        =O(\lambda^{-m})\quad(\lambda\longrightarrow\infty).
\]
On the other hand, differentiating the partial-fraction expansion of $(A_{\boldsymbol\alpha})_{1,2}$ gives
\begin{equation}
\label{eq:ham-derivative-A12}
 \partial_{q_i}(A_{\boldsymbol\alpha})_{1,2}(\lambda)
       =\partial_{q_i}v
          +\sum_j\frac{\partial_{q_i}\mu_j}{\lambda-q_j}
          +\frac{\mu_i}{(\lambda-q_i)^2}.
\end{equation}
Consider now
$\bigl(\partial_{q_i}(A_{\boldsymbol\alpha})_{1,2}(\lambda)\bigr)
J(\lambda)\,d\lambda$.
There is no pole at any $X_s$. The sum of its residues at the $q_j$ is
\[
 \sum_j(\partial_{q_i}\mu_j)J(q_j)+\mu_iJ'(q_i),
\]
where the last term comes from the double pole in
\eqref{eq:ham-derivative-A12}. For $m\geq1$, the product is
$O(\lambda^{-2})$ at infinity and therefore has zero residue there.
For $m=0$, we have
\[
 J(\lambda)=\frac{\sum_jp_j+\chi}{\lambda}+O(\lambda^{-2}),
 \qquad
 \partial_{q_i}(A_{\boldsymbol\alpha})_{1,2}(\lambda)
          =\partial_{q_i}v+O(\lambda^{-1}).
\]
In this case, its residue at infinity is
$-(\sum_jp_j+\chi)\partial_{q_i}v$. The residue theorem thus proves,
in both cases,
\begin{equation}
\label{eq:ham-derivative-residue}
 \sum_j(\partial_{q_i}\mu_j)J(q_j)+\mu_iJ'(q_i)
       =\varepsilon\left(\sum_jp_j+\chi\right)\partial_{q_i}v.
\end{equation}

The chain rule applied to \eqref{eq:ham-compact} reads
\[
\begin{aligned}
 \partial_{q_i}\operatorname{Ham}^{(\boldsymbol\alpha)}
 ={}&\sum_j(\partial_{q_i}\mu_j)J(q_j)
        +\sum_j\mu_j(\partial_{q_i}J)(q_j)+\mu_iJ'(q_i)\\
 &-up_i-C_\alpha'(q_i)
        -\left(\sum_jp_j+\varepsilon\chi\right)\partial_{q_i}v.
\end{aligned}
\]
After substitution of \eqref{eq:ham-derivative-residue}, the remaining
coefficient of $\partial_{q_i}v$ is
$(\varepsilon-1)\sum_jp_j$. Its contribution vanishes: for $m=0$
one has $\varepsilon=1$, whereas for $m\geq1$ one has
$\partial_{q_i}v=0$. It follows that
\begin{equation}
\label{eq:ham-q-derivative}
 \partial_{q_i}\operatorname{Ham}^{(\boldsymbol\alpha)}
      =\sum_j\mu_j(\partial_{q_i}J)(q_j)-up_i-C_\alpha'(q_i).
\end{equation}

Finally, differentiating \eqref{eq:ham-accessory-values} with respect
to $q_i$ and retaining the derivative of the evaluation point when
$j=i$ gives
\[
\begin{aligned}
 (\partial_{q_i}J)(q_i)
   &=-J'(q_i)-p_iB'(q_i)-F'(q_i)
                -\sum_{j\neq i}\frac{p_j-p_i}{(q_i-q_j)^2},\\
 (\partial_{q_i}J)(q_j)
   &=-\frac{p_j-p_i}{(q_i-q_j)^2}\qquad(j\neq i).
\end{aligned}
\]
Substituting these identities into \eqref{eq:ham-q-derivative}, we obtain
\[
\begin{aligned}
 -\partial_{q_i}\operatorname{Ham}^{(\boldsymbol\alpha)}
 ={}&\mu_i\bigl(J'(q_i)+p_iB'(q_i)+F'(q_i)\bigr)
                       +up_i+C_\alpha'(q_i)
  +\sum_{j\neq i}
       \frac{(\mu_i+\mu_j)(p_j-p_i)}{(q_i-q_j)^2}
 =\mathcal L_{\boldsymbol\alpha}[p_i],
\end{aligned}
\]
by \eqref{eq:ham-p-evolution}. This proves both Hamilton equations
and hence the asserted formula. The scalar coefficient $c_{\alpha,0}$ does not occur: the scalar compatibility equations contain $(A_{\boldsymbol\alpha})_{1,1}$ only
through its spectral derivatives. Finally, the difference between
two Hamiltonians generating these same equations has zero derivatives
with respect to every $q_i$ and $p_i$, so it depends only on the
deformation parameters and fixed formal exponents on each connected
coordinate chart.

% Replaces old Appendices D and E. Insert after the existing Appendices A--C.
\section{Proofs for the two-ramified-pole extension}
\label{app:d8-proofs}

\subsection{Formal reduction at both poles}
\label{app:d8-formal}
We prove \autoref{prop:d8-formal}. All computations first concern
$\overline L$; the scalar part is restored at the end. The symbol $x$ still
means $\lambda-X_1$, and $\sigma_3=\operatorname{diag}(1,-1)$. At infinity, set $z=\sqrt{x}$ and introduce
\[
 S_\infty(z)=\operatorname{diag}(z,1),\qquad
 E_\infty=\begin{pmatrix}
 1&1\\-t_{\infty,1}/2&t_{\infty,1}/2
 \end{pmatrix}.
\]
The coefficient of $\partial_z$ after the shear is
\begin{equation}
\begin{aligned}
 (\partial_zS_\infty)S_\infty^{-1}
       +2zS_\infty\overline L S_\infty^{-1}\quad=&2\begin{pmatrix}0&1\\\gamma_\infty&0\end{pmatrix}
  +\frac{E_{11}}z
  +\frac2{z^2}\begin{pmatrix}
       0&-(q-X_1)\\
       (q-X_1)^2\overline p^2-\gamma_1/(q-X_1)&0
     \end{pmatrix}
  \\[2pt]
 &\qquad{}+\frac{2(q-X_1)^2\overline p}{z^3}\sigma_3
  +\frac{2(q-X_1)^3\overline p^2}{z^4}E_{21}.
\end{aligned}
\label{eq:d8-infinity-shear}
\end{equation}
Conjugation by $E_\infty^{-1}$ diagonalizes the constant coefficient to
$-t_{\infty,1}\sigma_3$. Denote the resulting coefficient by $B_\infty(z)$.
Its $z^{-1}$ coefficient has diagonal part $I_2/2$ because $
 E_\infty^{-1}E_{11}E_\infty
       =\frac12\begin{pmatrix}1&1\\1&1\end{pmatrix}$.
There is a unique formal matrix
$F_\infty=I_2+\sum_{k\ge1}F_{\infty,k}z^{-k}$ satisfying
\begin{equation}
 \partial_zF_\infty
  =B_\infty F_\infty
    -F_\infty\left(-t_{\infty,1}\sigma_3+\frac{I_2}{2z}\right).
 \label{eq:d8-infinity-recursion}
\end{equation}
Indeed, at each order the off-diagonal part is solved by the invertible
restriction of $\operatorname{ad}_{-t_{\infty,1}\sigma_3}$, whose eigenvalues
are $\pm2t_{\infty,1}$. The diagonal part of $F_{\infty,k}$ is determined
at the next order by its derivative, with nonzero coefficient $-k$.
At the first step, the diagonal solvability condition is exactly the
$z^{-1}$ calculation above. This gives an induction determining all
coefficients. The equality of the traces on the two sides of the gauge
relation also gives $\det F_\infty=1$.
Thus a formal fundamental matrix for the trace-free system is
\begin{equation}
 \overline\Psi_{\infty,\mathrm{form}}
 =S_\infty^{-1}E_\infty F_\infty\,
       z^{1/2}\exp(-t_{\infty,1}z\sigma_3).
 \label{eq:d8-infinity-solution}
\end{equation}
At the finite pole, set $w=\sqrt{x}$ and put
\[
 J_1=\begin{pmatrix}(q-X_1)^2\overline p&-(q-X_1)\\1&0\end{pmatrix},
 \qquad S_1(w)=\operatorname{diag}(w^{-1},1),\qquad
 E_1=\begin{pmatrix}t_{X_1,1}/2&-t_{X_1,1}/2\\1&1\end{pmatrix}.
\]
Here $J_1$ is independent of the spectral variable and invertible because
$q\ne X_1$. Direct multiplication gives
\begin{equation}
 J_1\overline L J_1^{-1}
 =\begin{pmatrix}
 -\dfrac{(q-X_1)\overline p}{x}&
                 \dfrac{\gamma_1}{x}-\gamma_\infty(q-X_1)\\[5pt]
 \dfrac1{x^2}-\dfrac1{(q-X_1)x}&
                  \dfrac{(q-X_1)\overline p}{x}
 \end{pmatrix}.
 \label{eq:d8-finite-jordan}
\end{equation}
The coefficient of $\partial_w$ after the shear is consequently
\begin{equation}
\begin{aligned}
 &(\partial_wS_1)S_1^{-1}
      +2wS_1J_1\overline L J_1^{-1}S_1^{-1}\\
 &\quad=\frac2{w^2}\begin{pmatrix}0&\gamma_1\\1&0\end{pmatrix}
 +\frac1w\begin{pmatrix}
      -2(q-X_1)\overline p-1&0\\0&2(q-X_1)\overline p
     \end{pmatrix}
 +2\begin{pmatrix}0&-\gamma_\infty(q-X_1)\\-1/(q-X_1)&0\end{pmatrix}.
\end{aligned}
\label{eq:d8-finite-shear}
\end{equation}
Conjugate this coefficient by $E_1^{-1}$ and denote it by $B_1(w)$.
The leading term is $t_{X_1,1}\sigma_3/w^2$; the diagonal part of the
residue is $-I_2/2$. There is therefore a unique matrix
$F_1=I_2+\sum_{k\ge1}F_{1,k}w^k$ satisfying
\begin{equation}
 \partial_wF_1=B_1F_1
          -F_1\left(\frac{t_{X_1,1}}{w^2}\sigma_3-\frac{I_2}{2w}\right).
 \label{eq:d8-finite-recursion}
\end{equation}
The induction is the same as above: the leading commutator determines the
off-diagonal coefficients, and the derivative determines each diagonal
coefficient one order later with factor $k\ne0$.
Again, $\det F_1=1$. The formal fundamental matrix for the trace-free system is
\begin{equation}
 \overline\Psi_{1,\mathrm{form}}
 =J_1^{-1}S_1^{-1}E_1F_1\,
        w^{-1/2}\exp(-t_{X_1,1}\sigma_3/w).
 \label{eq:d8-finite-solution}
\end{equation}
The factors $z^{1/2}$ and $w^{-1/2}$ are logarithmic factors in the
fundamental solutions; the gauge matrices themselves are Laurent series
on the double covers. The contributions of the logarithmic factors to the coefficients of
$\partial_\lambda$ are $+I_2/(4x)$ and $-I_2/(4x)$, respectively. Finally, scalar formal gauges remove the regular part of $P_1/2$ at each
pole. Explicit gauges for the full connection are
\begin{equation}
\begin{aligned}
 G_\infty&=e^{t_{X_1,2}/(2x)}F_\infty^{-1}E_\infty^{-1}S_\infty, \qquad
 G_{X_1} =e^{t_{\infty,2}x/2}F_1^{-1}E_1^{-1}S_1J_1.
\end{aligned}
\label{eq:d8-formal-gauges}
\end{equation}
The exponentials here are regular invertible formal series at their
respective poles. These gauges give exactly
\eqref{eq:d8-formal-normal}. In particular, the residue after either shear
has scalar diagonal part. There is no remaining continuous traceless
formal-monodromy parameter. This ends the proof.

\subsection{Auxiliary interpolation and complete compatibility}
\label{app:d8-compatibility}
We work first with $P_1=0$, so that $p=\overline p$ and $L$ is the
oper matrix associated with the trace-free connection. The first components of the two formal
solutions have exponential parts
$\exp(\mp t_{\infty,1}\sqrt{x})$ at infinity and
$\exp(\mp t_{X_1,1}/\sqrt{x})$ at the finite pole.
For each of these two scalar solutions, the first-row time equation reads
\[
 \mathcal L_{\boldsymbol\alpha}\log\psi_\pm
 =(A_{\boldsymbol\alpha})_{1,1}
  +(A_{\boldsymbol\alpha})_{1,2}\partial_\lambda\log\psi_\pm.
\]
Subtracting the equations for the two signs cancels the diagonal entry. The ratio of the
leading time and spatial derivatives at infinity gives
$(A_{\boldsymbol\alpha})_{1,2}
 =(2\alpha_{\infty,1}/t_{\infty,1})x+O(1)$.
At the finite pole it gives
\[
 (A_{\boldsymbol\alpha})_{1,2}
 =-\alpha_{X_1}
   -\frac{2\alpha_{X_1,1}}{t_{X_1,1}}x+O(x^2).
\]
For the moving pole, the term $-\alpha_{X_1}$ follows already from
$\mathcal L_{\boldsymbol\alpha}x=-\alpha_{X_1}$.
More precisely, in the difference of the two logarithms the leading
finite term is $-2t_{X_1,1}x^{-1/2}$ and the remaining nonconstant terms
start at order $x^{1/2}$. At fixed $x$, their time derivatives affect the
ratio only at order $x^2$; the moving-coordinate contribution is exactly
$-\alpha_{X_1}$. The rationality of the auxiliary entry rules out
half-integer powers. These are the ramified counterparts of the local
conditions in \autoref{AuxiliaryMatrixProp}. Interpolating these conditions with a simple pole at $q$ proves
\eqref{eq:d8-auxiliary-coefficients}. In particular,
\begin{equation}
 (A_{\boldsymbol\alpha})_{1,2}
 =\frac{x\bigl(\nu_{\infty,-1}x-\nu_{1,1}(q-X_1)\bigr)}{\lambda-q}
    -\alpha_{X_1}.
 \label{eq:d8-auxiliary-rational}
\end{equation}
The compatible scalar normalization can be checked before passing to the
oper gauge. The trace-free geometric auxiliary matrix is
\begin{equation}
\begin{aligned}
 \widetilde A_{\boldsymbol\alpha}={}&
 \nu_{\infty,-1}
 \begin{pmatrix}
 0&1\\
 \gamma_\infty(x+q-X_1)+(q-X_1)^2\overline p^2
                   -\gamma_1/(q-X_1)&0
 \end{pmatrix}\\ 
 &-\nu_{1,1}\begin{pmatrix}
 -\dfrac{(q-X_1)^2\overline p}{x}&\dfrac{q-X_1}{x}\\[6pt]
 \gamma_\infty(q-X_1)-\dfrac{(q-X_1)^3\overline p^2}{x}&
                     \dfrac{(q-X_1)^2\overline p}{x}
 \end{pmatrix}
 -\alpha_{X_1}\overline L.
\end{aligned}
\label{eq:d8-geometric-auxiliary}
\end{equation}
With the evolutions \eqref{eq:d8-evolutions}, the identity
\[
 A_{\boldsymbol\alpha}
  =(\mathcal L_{\boldsymbol\alpha}G+G\widetilde A_{\boldsymbol\alpha})G^{-1}
\]
gives the first diagonal entry $-\mu\overline p/(\lambda-q)$ and the
remaining entries in \eqref{eq:d8-auxiliary}. Thus no extra
base-dependent scalar term has been left unspecified. For completeness, compatibility is checked as a rational identity, not
only by necessary residue conditions. Define $\mathcal R_q$ and
$\mathcal R_{\overline p}$ as the differences between the left- and
right-hand sides of the two equations \eqref{eq:d8-evolutions}.
Allow these two residuals to be arbitrary when differentiating $L$.
Substitution of \eqref{eq:d8-oper} and \eqref{eq:d8-auxiliary} with $P_1=0$
gives the identity
\begin{equation}
 \mathcal L_{\boldsymbol\alpha}L-\partial_\lambda A_{\boldsymbol\alpha}
             +[L,A_{\boldsymbol\alpha}]
 =\begin{pmatrix}
 0&0\\[2pt]
 (\partial_qL_{2,1})\mathcal R_q
       +(\partial_{\overline p}L_{2,1})\mathcal R_{\overline p}
       &\dfrac{\mathcal R_q}{(\lambda-q)^2}
 \end{pmatrix}.
 \label{eq:d8-residual-identity}
\end{equation}
The partial derivatives on the right hold the spectral argument and base
parameters fixed. The lower-right entry first forces $\mathcal R_q=0$.
Since $\partial_{\overline p}L_{2,1}$ has residue $-1$ at $q$, the remaining
entry forces $\mathcal R_{\overline p}=0$. Conversely, these two equalities
make the full matrix vanish. This proves both necessity and sufficiency.

The scalar extension is also exact. On scalar oper wave matrices it is
implemented by
\begin{equation}
 \Psi=e^{\varphi}
       \begin{pmatrix}1&0\\P_1/2&1\end{pmatrix}
       \left.\Psi\right|_{P_1=0}.
 \label{eq:d8-scalar-oper-gauge}
\end{equation}
Applying the spatial and time gauge formulas yields
\eqref{eq:d8-oper} and \eqref{eq:d8-auxiliary}, respectively. In the
geometric gauge, it adds
$(\mathcal L_{\boldsymbol\alpha}\varphi)I_2$ to
\eqref{eq:d8-geometric-auxiliary}. Curvature transforms by conjugation,
so the equivalence just proved remains valid for the full connection.
This establishes \autoref{prop:d8-auxiliary} and \autoref{thm:d8-unreduced}.
The two irregular evolutions are mutually compatible as well. At fixed
$X_1$, write their Hamiltonians in the existing accessory notation:
\[
 H_{\gamma_\infty}
   =\frac{\overline H_{1,2}-(q-X_1)\overline p}{\gamma_\infty},
 \qquad
 H_{\gamma_1}=\frac{\overline H_{1,2}}{\gamma_1}.
\]
With $\{f,g\}=\partial_qf\,\partial_{\overline p}g
-\partial_{\overline p}f\,\partial_qg$, direct differentiation gives
\begin{equation}
\begin{aligned}
 \{H_{\gamma_\infty},H_{\gamma_1}\}
   &=\frac1{\gamma_\infty(q-X_1)}-\frac{q-X_1}{\gamma_1}, \qquad
 \partial_{\gamma_1}H_{\gamma_\infty}
 -\partial_{\gamma_\infty}H_{\gamma_1}
 +\{H_{\gamma_\infty},H_{\gamma_1}\}=0.
\end{aligned}
\label{eq:d8-hamiltonian-flatness}
\end{equation}
Substitution in the two auxiliary matrices also gives
\[
 \mathcal L_{\partial_{\gamma_\infty}}A_{\partial_{\gamma_1}}
 -\mathcal L_{\partial_{\gamma_1}}A_{\partial_{\gamma_\infty}}
 -[A_{\partial_{\gamma_\infty}},A_{\partial_{\gamma_1}}]=0.
\]
At fixed $\lambda$, the $X_1$ evolution translates $x$ according to $\partial_{X_1}x=-1$. The scalar evolutions are implemented by
the gauge transformation \eqref{eq:d8-scalar-oper-gauge}. Hence these evolutions introduce no
additional compatibility conditions. The formulas therefore define a
flat deformation system on the stated local base.

\subsection[Comparison with the standard D8 pair]{Explicit comparison with the standard $D_8$ pair}
\label{app:d8-comparison}
The pair in \cite[Section~4.7, equations~(4.22)--(4.26)]{AIF_2009__59_7_2611_0} is written as
$(\partial_\zeta+C)\Phi=0$ and $(\partial_t+B)\Phi=0$.
To compare signs as well as entries, set
\begin{equation}
 \Phi=G_{\mathrm{lit}}\check{\widetilde\Psi},\qquad
 G_{\mathrm{lit}}
 =\begin{pmatrix}0&1\\-1&0\end{pmatrix}
  \begin{pmatrix}1&0\\-\check q\check p&1\end{pmatrix}
 =\begin{pmatrix}-\check q\check p&1\\-1&0\end{pmatrix}.
 \label{eq:d8-literature-gauge}
\end{equation}
It is independent of $\zeta$ and has determinant $1$.
Using \eqref{eq:d8-reduced-geometric} and
\eqref{eq:d8-reduced-equations}, direct multiplication gives
\begin{equation}
 \begin{aligned}
 G_{\mathrm{lit}}\check{\widetilde L}G_{\mathrm{lit}}^{-1}&=-C, \qquad
 (\partial_tG_{\mathrm{lit}})G_{\mathrm{lit}}^{-1}
   +G_{\mathrm{lit}}\check{\widetilde A}_{\partial_t}
                                 G_{\mathrm{lit}}^{-1}=-B,
 \end{aligned}
 \label{eq:d8-literature-gauge-identities}
\end{equation}
where $C$ and $B$ are exactly the matrices in \eqref{eq:d8-literature}. Here $\partial_t$ is the
total derivative along the Hamiltonian flow. Thus the wave transformation
matches both differential equations, not only their spectral invariants. The momentum used in \cite{AIF_2009__59_7_2611_0} is $P=\check q^2\check p$. In these
coordinates, the Hamiltonian and symplectic form of \cite{AIF_2009__59_7_2611_0} are
\begin{equation}
 H_{\mathrm{lit}}(P,\check q,t)
  =-\frac{P^2}{\check q^2t}-\frac P{\check q t}
          +\frac1{\check q}+\frac{\check q}{t},\qquad
 \omega_{\mathrm{lit}}
    =\frac{dP\wedge d\check q}{\check q^2}
    =d\check p\wedge d\check q.
 \label{eq:d8-literature-hamiltonian}
\end{equation}
Both signs are opposite to our convention:
$H_{\mathrm{lit}}=-H_t(\check q,P/\check q^2,t)$ and
$\omega_{\mathrm{lit}}=-\omega$. Consequently the vector field is unchanged.
Indeed, their equations read
\[
 \partial_t\check q=-\check q^2\partial_PH_{\mathrm{lit}}
     =\frac{2P+\check q}{t},\qquad
 \partial_tP=\check q^2\partial_{\check q}H_{\mathrm{lit}}
     =\frac{2P^2}{\check q t}+\frac Pt+\frac{\check q^2}{t}-1.
\]
They are exactly \eqref{eq:d8-reduced-equations} after the stated change of
momentum. This completes the identification.

\footnotesize{
\bibliographystyle{plain}
\bibliography{Biblio}}

\end{document}